\documentclass[
  aps,
  prd,
  reprint,
  amsmath,
  amssymb,
  nofootinbib,
  superscriptaddress,
  floatfix,
]{revtex4-2}

\usepackage{graphicx}
\usepackage[normalem]{ulem}
\usepackage{bm}
\usepackage{booktabs}
\usepackage[colorlinks=true,linkcolor=blue,citecolor=blue,urlcolor=blue]{hyperref}

\newcommand{\Gret}{G^{\rm ret}}
\newcommand{\greg}{g^{\rm reg}}
\newcommand{\PhiR}{\Phi_{\rm R}}
\newcommand{\lcut}{\ell_{\rm cut}}
\newcommand{\lmax}{\ell_{\max}}
\newcommand{\Lchar}{D}
\newcommand{\Mtwo}{\mathcal{M}_2}
\newcommand{\dvv}{\hat\Delta_{\Mtwo}^{1/2}}
\newcommand{\rstar}{r_{*}}
\newcommand{\dd}{{\rm d}}
\begin{document}

\title{A precomputed spectral characteristic Green function for the scalar
self-force in Schwarzschild spacetime}

\author{Joseph Balsells}
\affiliation{Cornell Center for Astrophysics and Planetary Science, Cornell
  University, Ithaca, NY 14853, USA}
\affiliation{Laboratory for Elementary Particle Physics, Cornell University,
  Ithaca, NY 14853, USA}
\author{Nils Deppe}
\affiliation{Cornell Center for Astrophysics and Planetary Science, Cornell
  University, Ithaca, NY 14853, USA}
\affiliation{Laboratory for Elementary Particle Physics, Cornell University,
  Ithaca, NY 14853, USA}
\author{Eanna Flanagan}
\affiliation{Cornell Center for Astrophysics and Planetary Science, Cornell
  University, Ithaca, NY 14853, USA}
\affiliation{Laboratory for Elementary Particle Physics, Cornell University,
  Ithaca, NY 14853, USA}

\date{\today}

\begin{abstract}
We construct the spherical-harmonic modes of the retarded scalar Green function in Schwarzschild spacetime using an adaptive spectral-element method in the two null coordinates.
We store the modes and their field-point derivatives so that we can
integrate them along different worldlines of a point scalar charge.
On bound geodesics, orbital symmetry allows us to obtain the dissipative self-force directly from these integrals. We advance several regularization schemes for computing the conservative part of the self-force.
Once the Green function has been computed, evaluating the self-force at individual events is cheaper than the standard frequency-domain calculation on eccentric orbits with the advantage growing as eccentricity increases. For the self-force over a full orbit, the frequency-domain calculation remains cheaper through $e\le 0.6$, with the observed trends suggesting comparable costs near $e=0.9$.
\end{abstract}

\maketitle

\section{Introduction}
\label{sec:intro}

Since the first detection of gravitational waves from a binary black-hole
merger~\cite{LIGOScientific:2016aoc}, the LIGO--Virgo--KAGRA collaboration has observed a
growing population of compact-binary coalescences~\cite{LIGOScientific:2025slb}. These
ground-based detectors are sensitive above roughly ten hertz, which restricts
them to stellar-mass systems. The Laser Interferometer Space Antenna (LISA),
adopted by the European Space Agency in 2024 with launch planned for 2035, will
open the millihertz band populated by massive black holes in galactic
nuclei~\cite{LISA:2024hlh}.

Among LISA's principal sources are extreme-mass-ratio inspirals (EMRIs), in
which a stellar-mass compact object spirals into a massive black hole of
$10^{5}$--$10^{7}$ solar masses~\cite{Amaro-Seoane:2007osp,Amaro-Seoane:2012lgq}. An EMRI
can produce $10^{5}$--$10^{6}$ detectable gravitational-wave cycles, requiring
phase-coherent waveform models with tightly controlled accumulated
errors~\cite{Barack:2018yvs,LISAConsortiumWaveformWorkingGroup:2023arg}. Searching for these
signals and estimating their parameters also requires many evaluations of such models, so they
must be computable at  a predictable cost.

The small mass ratio of the black holes, $\epsilon$, makes EMRIs natural targets for gravitational
self-force theory, which expands the small body's motion and field in powers of
$\epsilon$ about the massive black hole's
spacetime~\cite{Poisson:2011nh,Barack:2018yvs}. At zeroth order the
small body follows a geodesic of that background. At first order its own field
acts back on it~\cite{Mino:1996nk,Quinn:1996am}. The dissipative part of this
self-force drives an inspiral and fixes the leading-order phase evolution.
The conservative part contributes at the next order~\cite{Hinderer:2008dm}.

Mathematically, computing the first-order self-force amounts to solving a
linear wave equation on the black-hole background with the small body acting as a source~\cite{Mino:1996nk,Quinn:1996am} (Section~\ref{sec:formalism}). For such an equation, the retarded Green function
$\Gret(x,x')$ gives the field response at $x$ due to a point source localized at the
single spacetime event $x'$. Integrating $\Gret$ over a particle's past worldline gives its
retarded field, while integrating its field-point derivatives over the
past up to coincidence gives the history-dependent part of the scalar
self-force~\cite{Quinn:2000wa}. Once the Green
function has been computed over a sufficient domain, these integrals
can be evaluated for different trajectories without further field solves. The
construction cost of the Green function can therefore be amortized over many
self-force calculations.

By comparison, conventional frequency-domain mode-sum calculations~\cite{Barack:1999wf,Barack:2002mha}, incorporate the source trajectory into the mode amplitudes, while puncture and effective-source methods~\cite{Barack:2007jh,Vega:2007mc,Wardell:2011gb,Warburton:2013lea} evolve a field driven by a trajectory-dependent source. Both approaches generally require a new field solve for each new trajectory~\cite{Wardell:2015kea}.

For circular orbits, however, frequency-domain calculations are both efficient and accurate. The source has a simple spectrum, and each mode satisfies an independent radial ordinary differential equation. The resulting self-force values provide benchmarks~\cite{Burko:2000xx,Diaz-Rivera:2004nim,Haas:2006ne,Warburton:2013lea} that time-domain Green-function methods have struggled to match~\cite{Casals:2013mpa,Zenginoglu:2012xe,Wardell:2014kea}.

As eccentricity increases, frequency-domain calculations require more harmonics of the radial motion~\cite{Barack:2008ms,Barton:2008eb,Warburton:2011hp,Hopper:2015jxa,Whittall:2025dqn}. The growing cost makes highly eccentric orbits a natural target for time-domain methods~\cite{Haas:2007kz,Thornburg:2016msc}. Inspirals offer a further motivation. Their orbital frequencies evolve, complicating frequency-domain approaches, whereas the Green-function history integral can be evaluated along the evolving worldline itself.

Close to the field point, the Green function has the local Hadamard
form~\cite{Hadamard1923,DeWitt:1960fc,Poisson:2011nh}, which supplies the recent-past
contribution to the history
integral~\cite{Anderson:2003qa,Anderson:2004eg,Anderson:2005ds,Ottewill:2007mz,Ottewill:2008uu}. Matched
expansions~\cite{Anderson:2005gb,Casals:2009zh,Casals:2013mpa} join it to a
representation of the distant past, and analyses of wavefronts passing through
caustics, where null rays from the source refocus, describe the singularities
of the Green function~\cite{Casals:2009zh,Dolan:2011fh,Harte:2012uw,Casals:2012px,Casals:2015oaa,Casals:2016qyj}. Numerical
evolutions in the time domain have resolved these returning
wavefronts~\cite{Zenginoglu:2012xe} and evaluated the scalar self-force
along geodesic and accelerated worldlines~\cite{Wardell:2014kea}. The latter
calculation evolved the spherical-harmonic modes of the Green function from
Gaussian approximations to the distributional initial data. The finite
Gaussian width and the angular-mode cutoff limited the resolution of sharp
wavefront features.

The characteristic formulation of O'Toole, Ottewill, and
Wardell~\cite{OToole:2020ejc}  removes the Gaussian approximation. In null
coordinates the distributional source is imposed exactly, as data on the two
null rays through the field point, and each spherical-harmonic mode satisfies a
homogeneous equation between them~\cite{Barack:1999wf}. Characteristic
schemes of this kind had been used before to compute the scalar Green
function in Schwarzschild spacetime~\cite{Mark:2017dnq,Jonsson:2020npo} and
its tail part in a black-hole toy model~\cite{Aruquipa:2022rwr}. O'Toole
\textit{et al.} used their formulation to evaluate the
scalar self-force on circular and eccentric orbits. Their accuracy was limited
instead by the resolution of their finite-difference implementation, which
computes each mode on a uniform null grid. The modes are smooth away from the
two null rays, so a uniform grid fine enough to resolve the narrow structure
beside those rays holds far more values than the smooth interior needs, and
storing the full two-dimensional solution becomes a substantial problem. Their
self-force calculations used the solution
subsampled to a spacing of $0.1M$, and that sampling was among their leading
error sources. Derivatives with respect to the field point were obtained by
finite differencing between neighboring field points, which introduced noise
into the force components. As a next step toward assessing whether this
approach is practical for generic EMRIs, we replace the finite-difference grid
with an adaptive spectral-element representation of the scalar retarded Green
function in Schwarzschild spacetime (Section~\ref{sec:spectral}). Each element
stores a polynomial whose degree is matched to the local smoothness of the
mode, so the representation is compact enough to be stored in full and reused
across worldlines. The polynomials can be
evaluated anywhere in an element, and the field-point derivatives are evolved
directly instead of differenced. %

We use the stored Green function and its field-point derivatives to
compute the self-force. On
bound geodesics, the retarded modes alone give the dissipative self-force
(Section~\ref{sec:history}). The conservative part requires regularization,
and we advance several schemes for computing it
(Sections~\ref{sec:regularization} and~\ref{sec:summation}). We compare the
results with frequency-domain calculations on circular and eccentric geodesics
(Section~\ref{sec:validation}). Interpolating the stored modes and
their derivatives between field radii
then lets us compare costs with the frequency domain as eccentricity grows,
drive an adiabatic inspiral, and evaluate the field along an accelerated
worldline (Section~\ref{sec:reuse}). We close with what a self-consistent
inspiral would require and which parts of the method could carry over to Kerr
(Section~\ref{sec:discussion}). Table~\ref{tab:notation} in
Appendix~\ref{app:notation} summarizes the notation we use for the
history integral, direct subtraction, and angular summation.

\section{Scalar Green function and self-force formalism}
\label{sec:formalism}

\subsection{Conventions}
\label{sec:conventions}

We use the signature $(-,+,+,+)$ and geometrized units $G=c=1$, and we set
the black hole mass $M=1$.

A spacetime scalar perturbation satisfies $\Box\Phi=-4\pi\varrho$ with
$\Box=g^{\mu\nu}\nabla_{\mu}\nabla_{\nu}$. For a scalar charge $q$ on
a worldline $z^\mu(\tau)$ parametrized by proper time $\tau$, the source is
\begin{equation}
  \varrho(x) = q \int_{-\infty}^{\infty} \delta^{(4)}(x,z(\tau)) \dd \tau\,.
\end{equation}
Here $\delta^{(4)}(x,x')$ is the invariant delta distribution, equal in
coordinates to $\delta^{(4)}_{\rm coord}(x-x')/\sqrt{-g(x)}$.

The retarded Green function of the perturbation equation is normalized by
\begin{equation}
\Box\Gret(x,x')=-4\pi\,\delta^{(4)}(x,x').
\label{eq:Gnorm}
\end{equation}
We write $\Gret(x,x')$ with the current field event first (unprimed) and past source events second (primed).

Scalar reciprocity, $G^{\rm ret}(x,x')=G^{\rm adv}(x',x)$,
implies that the retarded Green function satisfies the wave equation in both
arguments~\cite{Poisson:2011nh}. We use this property to evolve
backward from the fixed field event using the source-point differential
equation,
\begin{equation}
\Box_{x'}\Gret(x,x')=-4\pi\,\delta^{(4)}(x,x').
\label{eq:GnormSource}
\end{equation}

All results are reported charge-normalized, at $q=1$:  the field $\Phi$ is $\PhiR/q$ in units of $M/q$, and the force components are $F_{\alpha}/q^{2}$ in units of $M^{2}/q^{2}$ for $F_{t}$ and $F_{r}$ and $M/q^{2}$ for $F_{\phi}$.  

\begin{figure*}[t]
\includegraphics[width=\textwidth]{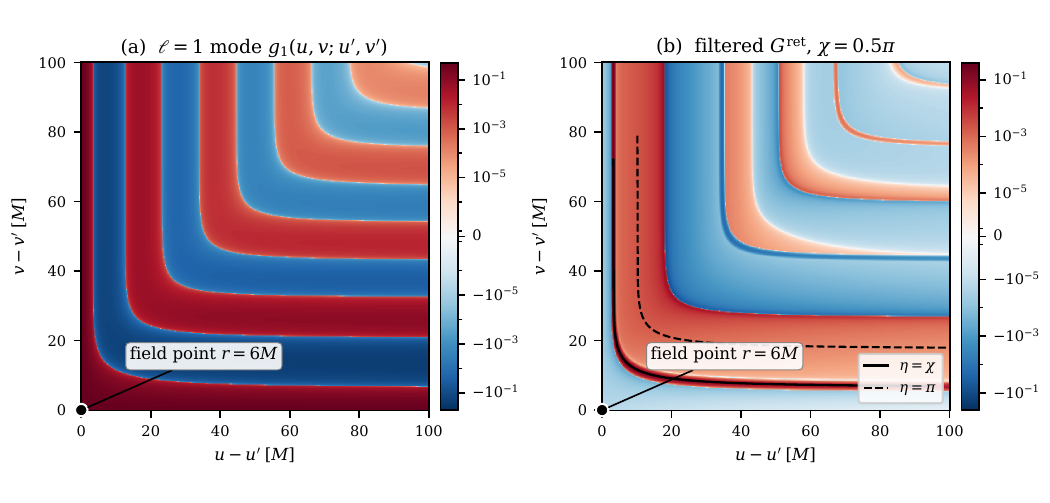}
\caption{The Schwarzschild scalar retarded Green function $\Gret(t-t',r,r',\chi)$ for a field point at $r=6M$
(black dot), on the computational square of Eq.~\eqref{eq:nulldomain}.
Lookback into the past increases away from the field point.
(a) A single $\ell=1$ mode, $g_{1}$, is smooth everywhere: it equals
$1/2$ on both null boundaries and oscillates and decays into the past. This
smoothness is what makes a spectral discretization efficient.
(b) Summing the modes of Eq.~\eqref{eq:ansatz} at fixed angular
separation $\chi=\pi/2$  produces
singular structure that no individual mode has.  The sum concentrates on the
first null wavefront $\eta=\chi$ (solid), and the Hadamard direct part's support
ends at the caustic $\eta=\pi$ (dashed). }
\label{fig:green}
\end{figure*}
\subsection{Mode decomposition and the characteristic problem}
\label{sec:decomposition}

The Schwarzschild metric is
\begin{equation}
\dd s^{2}=-f\,\dd t^{2}+f^{-1}\dd r^{2}+r^{2}\dd \Omega^{2},
\qquad f(r)=1-\frac{2M}{r},
\label{eq:schwarzschild-metric}
\end{equation}
with tortoise coordinate and null coordinates
\begin{align}
  \rstar&=r+2M\ln\!\left(\frac{r}{2M}-1\right), \\
  u&=t-\rstar,\\
  v&=t+\rstar .
\label{eq:tortoise}
\end{align}

Spherical symmetry and the addition theorem reduce the angular
dependence of $\Gret$ to the angle $\chi$ between the field and source
points on the unit sphere, where
$\cos\chi=\sin\theta\sin\theta'\cos(\phi-\phi')+\cos\theta\cos\theta'$.
Summing over the azimuthal index $m$ at each spherical-harmonic
degree $\ell$ gives, with the normalization of Eq.~\eqref{eq:GnormSource},
\begin{align}
\Gret(x,x')={}&\frac{1}{rr'}\sum_{\ell=0}^{\infty}(2\ell+1)\,
P_{\ell}(\cos\chi)\,g_{\ell}(u,v;u',v')
\nonumber\\
&\times\theta(u-u')\,\theta(v-v')\,.
\label{eq:ansatz}
\end{align}
The two Heaviside factors restrict each mode to the region
$t-t'\geq|\rstar-\rstar'|$ in the $(\rstar,t)$ plane~\cite{OToole:2020ejc}.

Each harmonic $\ell$-mode satisfies
\begin{equation}
\left[\partial_{u'}\partial_{v'}+ V_{\ell}(r'(u',v'))\right]g_{\ell}(u,v;u',v')=0
\,,
\label{eq:null}
\end{equation}
with the Regge--Wheeler spin-0 potential
\begin{equation}
V_{\ell}(r') = \frac{f(r')}{4} \left[\frac{\ell(\ell+1)}{r'^{2}}+\frac{2M}{r'^{3}}\right],
\label{eq:potential}
\end{equation}
and the characteristic data
\begin{equation}
g_{\ell}\big|_{u'=u}=g_{\ell}\big|_{v'=v}=\frac{1}{2} ,
\label{eq:chardata}
\end{equation}
on the two past-directed null rays through $(u,v)$. We detail our spectral numerical method for solving this system in Section~\ref{sec:spectral}. The same characteristic solver we describe for this system applies to gravitational perturbations of
Schwarzschild spacetime~\cite{OToole:2020ejc}. For odd-parity perturbations, the spin-2
Regge--Wheeler potential~\cite{Regge:1957td} replaces the scalar
potential in Eq.~\eqref{eq:null}. For even-parity perturbations, the
replacement is the Zerilli potential~\cite{Zerilli:1970wzz}.

 The result is a mode field represented  in the source null coordinates $u'$ and $v'$ over the past-directed square
\begin{equation}
0\le u-u'\le \Lchar,\qquad 0\le v-v'\le \Lchar\,.
\label{eq:nulldomain}
\end{equation}
In the null separations $\Delta u=u-u'$ and $\Delta v=v-v'$, the fixed
field event lies at the origin (Fig.~\ref{fig:green}). These separations
satisfy
\begin{align}
\Delta t\equiv t-t'&=\tfrac12(\Delta u+\Delta v),
\nonumber\\
\rstar'-\rstar&=\tfrac12(\Delta u-\Delta v).
\label{eq:map}
\end{align}
The $u'=u$ edge (vertical in Fig.~\ref{fig:green}) is the null ray
toward the past horizon, and the $v'=v$ edge (horizontal in
Fig.~\ref{fig:green}) is the null ray toward past null infinity.

\subsection{Scalar self-force}

\begin{figure}[tbp]
\centering
\includegraphics[width=\columnwidth]{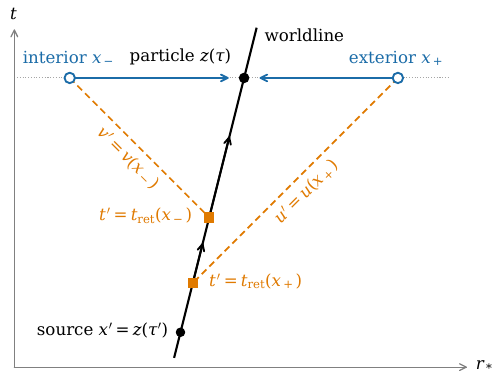}
\caption{The upper limits of the history integrals at two field
points $x_\pm$. The squares mark where the past-directed radial
null rays (dashed) from $x_\pm$ meet the particle's worldline in the
$(\rstar,t)$ plane. Both integrals include the earlier source event
$x'=z(\tau')$, while the integral at the interior point $x_-$ also
includes the segment between the squares.  As $x_\pm$ approach $z(\tau)$ at fixed $t$, both
squares approach $z(\tau)$ along the worldline. Each retarded field
mode is continuous there, but its gradient can jump because
$\partial_r t_{\rm ret}$ changes sign. We average the two radial
limits of the gradient in Eq.~\eqref{eq:retarded-force-average}.}
\label{fig:radial-limits}
\end{figure}

\paragraph*{Off the worldline.}
At a point $x$ off the worldline, the retarded field of the scalar
charge is
\begin{equation}
\Phi_{\rm ret}(x)=q\int_{-\infty}^{\infty}
\Gret\bigl(x,z(\tau')\bigr)\,\dd\tau'.
\label{eq:retarded-field}
\end{equation}
Before differentiating for the self-force, we insert the angular expansion~\eqref{eq:ansatz}
into Eq.~\eqref{eq:retarded-field} and use the source coordinate time
$t'$ as the integration variable. Each field mode is then
\begin{equation}
\Phi^{(\ell)}_{\rm ret}(x)=\int_{-\infty}^{t_{\rm ret}(x)}
\frac{2\ell+1}{r\,r'\,\dot t'}\,P_\ell(\cos\chi)\,g_\ell\,\dd t'.
\label{eq:field-mode-endpoint}
\end{equation}
Here $\dot t'=\dd t'/\dd\tau'$. The Heaviside factors in
Eq.~\eqref{eq:ansatz} set the upper limit $t_{\rm ret}$ to the
time at which a past-directed radial null ray from $x$ meets the
worldline (Fig.~\ref{fig:radial-limits}). Thus
\begin{equation}
  t-t_{\rm ret}=|\rstar-\rstar'(t_{\rm ret})|.
  \label{eq:null-condition}
\end{equation}

Now, for a scalar field, the covariant derivative reduces to a partial
derivative. We differentiate Eq.~\eqref{eq:field-mode-endpoint}
with respect to the field point to obtain
$F^{(\ell)}_{a,\mathrm{ret}}(x)=\partial_a\Phi^{(\ell)}_{\rm ret}(x)$.
Differentiating the integrand gives the history integral
$I^{(\ell)}_a$, while differentiating the upper limit gives the
endpoint term $E^{(\ell)}_a$,
\begin{equation}
\begin{aligned}
F^{(\ell)}_{a,\mathrm{ret}}(x)&=I^{(\ell)}_a(x)+E^{(\ell)}_a(x),\\
I^{(\ell)}_a(x)&=\int_{-\infty}^{t_{\rm ret}}
\frac{2\ell+1}{r\,r'\,\dot t'}\,f^{(\ell)}_a\,\dd t',\\
E^{(\ell)}_a(x)&=\left.\frac{2\ell+1}{2\,r\,r'\,\dot t'}\,P_\ell(\cos\chi)
  \,\partial_a t_{\rm ret}
  \right|_{t'=t_{\rm ret}}.
\end{aligned}
\label{eq:force-mode-endpoint}
\end{equation}
In the endpoint term we used $g_\ell=1/2$ on the null ray
[Eq.~\eqref{eq:chardata}]. The three force kernels $f^{(\ell)}_a$
in the history integral are
\begin{subequations}\label{eq:integrands}
\begin{align}
f^{(\ell)}_t&=P_{\ell}(\cos\chi)\,[ \partial_u g_{\ell} + \partial_v g_{\ell}],
  \label{eq:integrands t}\\
f^{(\ell)}_r&=P_{\ell}(\cos\chi)
              \left[\frac{\partial_v g_{\ell} - \partial_u g_{\ell}}{f(r)}-\frac{g_{\ell}}{r}\right],
  \label{eq:integrands r}\\
  f^{(\ell)}_\phi&=\partial_{\phi}P_{\ell}(\cos\chi)\,g_{\ell}.
                   \label{eq:integrands phi}
\end{align}
We also define the self-field kernel so that we can write the field
and force integrals in the same form,
\begin{equation}
f^{(\ell)}_\Phi=P_{\ell}(\cos\chi)\,g_{\ell}.
\label{eq:integrands Phi}
\end{equation}
\end{subequations}
We label the four observables by $F_{k}$ with  $k\in\{\Phi,t,r,\phi\}$,
and with $F_\Phi=\Phi$.

\paragraph*{On the worldline.}
As the field point approaches the particle at fixed $t$ (Fig.~\ref{fig:radial-limits}), the
history integral $I^{(\ell)}_a$ approaches the same value from
either side. The upper limit of integration now coincides with the
field event. We call the resulting endpoint term the coincidence term
$E^{(\ell)}_{a\pm}$, where the sign labels the branch of the null
condition. The two radial limits of each force mode are
\begin{equation}
F^{(\ell)}_{a,\mathrm{ret}\pm}=I^{(\ell)}_a+E^{(\ell)}_{a\pm},
\label{eq:retarded-force-limits}
\end{equation}
where the upper sign denotes the exterior limit ($r>r'$) and
the lower sign the interior limit ($r<r'$). Differentiating
Eq.~\eqref{eq:null-condition} on each branch gives
\begin{equation}
\partial_t t_{\rm ret}=\frac{1}{1\mp w},\quad
\partial_r t_{\rm ret}=\frac{\mp1}{f\,(1\mp w)},\quad
\partial_\phi t_{\rm ret}=0,
\label{eq:endpoint-rates}
\end{equation}
where $w=\dd\rstar'/\dd t'$ is the particle's radial velocity in
tortoise coordinates at $t'=t_{\rm ret}$.

We average the two radial limits. Since $P_\ell(1)=1$, the
coefficient of $\partial_a t_{\rm ret}$ in
Eq.~\eqref{eq:force-mode-endpoint} approaches
$(2\ell+1)/(2r^2\dot t)$ from both sides. Multiplying by the
average of the derivatives in Eq.~\eqref{eq:endpoint-rates} gives
\begin{equation}
E^{(\ell)}_t=\frac{2\ell+1}{2r^2\dot t}\,\frac{1}{1-w^2},\quad
E^{(\ell)}_r=-\frac{2\ell+1}{2r^2\dot t f}\,\frac{w}{1-w^2},
\label{eq:endpoint-terms}
\end{equation}
with $E^{(\ell)}_\phi=0$. Adding the history integral gives the
averaged retarded force multipole,
\begin{equation}
F^{(\ell)}_{a,\mathrm{ret}}\equiv
\frac{F^{(\ell)}_{a,\mathrm{ret}+}+F^{(\ell)}_{a,\mathrm{ret}-}}{2}
=I^{(\ell)}_a+E^{(\ell)}_a.
\label{eq:retarded-force-average}
\end{equation}
The self-field requires no differentiation, so its mode at the
particle is $F^{(\ell)}_{\Phi,\mathrm{ret}}=\Phi^{(\ell)}_{\rm ret}
=I^{(\ell)}_\Phi$.

\section{Spectral characteristic construction}
\label{sec:spectral}

We describe how we numerically solve for $g_\ell, \partial_u
  g_\ell$, and $\partial_v g_\ell$. For concreteness we focus first on $g_\ell$ since
  solving for the derivatives uses the same scheme.

Finite-difference schemes on double-null grids are standard in
black-hole perturbation
theory~\cite{Gundlach:1993tp,Lousto:1997wf,Lousto:2005ip,Haas:2007kz}.
Discretizations that are spectral in both time and space, rather than
in null coordinates, have been applied to other hyperbolic
problems~\cite{Hennig:2008af,PanossoMacedo:2014dnr,Frauendiener:2013vda},
and pseudospectral and discontinuous Galerkin discretizations in space
to time-domain calculations with a point-particle
source~\cite{Canizares:2009ay,Field:2009kk,Canizares:2010yx}.
The DoNuTS code of Luna \textit{et al.}~\cite{Luna:2019olw} solves the
spherically symmetric Einstein--Maxwell--scalar equations in
double-null coordinates, with a Chebyshev expansion in one null
coordinate and an adaptive integrator for the resulting ordinary
differential equations in the other, so it is spectral in one null
direction only. Wu~\cite{Wu:2026lro} uses Legendre--Gauss--Lobatto spectral
elements in both null coordinates for the vacuum and Einstein--scalar
equations in double-null gauge. That is the same family of
discretizations as ours, applied to a different problem.

\subsection{First-order formulation and nodal discretization}

\begin{figure}[]
\includegraphics[width=\columnwidth]{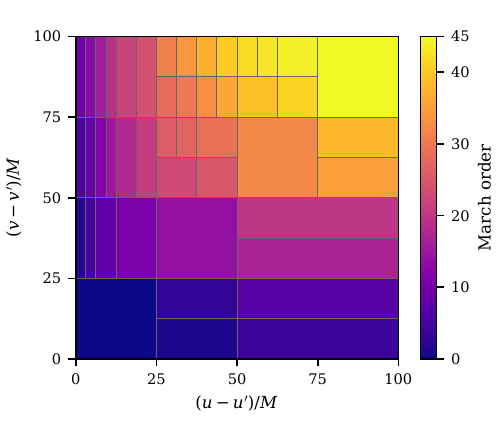}
\caption{An illustration of the order in which we solve the elements.  We start
  with the element with a vertex at $(0,0)$ (of size $[0,25]\times[0,25]$). This
  element only requires the boundary conditions to solve. Next we solve the
  elements $[25,50]\times[0,12.5]$ and $[0,3.125]\times[25,50]$ which both
  require boundary data on one side and the solution from the element at $(0,0)$
  on the other side. We then continue onward to the next elements whose boundary
  data is available. %
}
\label{fig:causal-march}
\end{figure}

Solving first-order differential equations is numerically significantly
  easier than second-order. Thus, 
we rewrite the Green-function mode equation~\eqref{eq:null} as the
equivalent first-order system
\begin{equation}
-\partial_{u'}g_{\ell}=s_{\ell},
\qquad
\partial_{v'}s_{\ell}= V_{\ell}\,g_{\ell}.
\label{eq:firstorder}
\end{equation}
The characteristic boundary data become  $g_\ell=1/2$ on the edge $u'=u$ and $s_\ell=0$ on the edge $v'=v$.

We discretize this system using a continuous Galerkin spectral-element
method~\cite{Patera1984,Canuto2006} in nodal, or collocation,
form~\cite{Hesthaven2008}. We divide the domain into
rectangular elements and solve for the field values at selected points
within each element and on its edges. An element $K$ has widths
$h_{u,K}$ in $u'$ and $h_{v,K}$ in $v'$, which can differ. Thus $K$ covers
\begin{equation}
  \label{eq:10}
  K=[u'_{\mathrm{lo},K},u'_{\mathrm{lo},K}+h_{u,K}]
  \times[v'_{\mathrm{lo},K},v'_{\mathrm{lo},K}+h_{v,K}]\,.
\end{equation}
Suppressing the element index $K$, we map the reference square
$(\xi,\eta)\in[-1,1]^2$ onto the element by
\begin{equation}
  u'=u'_{\rm lo}+\frac{h_u}{2}(1+\xi),
  \qquad
  v'=v'_{\rm lo}+\frac{h_v}{2}(1+\eta).
  \label{eq:element-affine-map}
\end{equation}
On the reference square the collocation grid is the tensor product of
Legendre--Gauss--Lobatto (LGL) nodes $\{\xi_i\}_{i=0}^{p_{u'}}$
in the $u'$ direction and $\{\eta_j\}_{j=0}^{p_{v'}}$ in the $v'$
direction. We choose the polynomial degrees $p_{u'}$ and $p_{v'}$
independently and approximate the field by
\begin{equation}
  \label{eq:nodal-representation}
  g_\ell(\xi,\eta)\approx
  \sum_{i=0}^{p_{u'}}\sum_{j=0}^{p_{v'}}
  g_{ij}\ell_i(\xi)\ell_j(\eta),
\end{equation}
where $g_{ij}$ are the nodal values and $\ell_i$ are the cardinal
Lagrange polynomials satisfying $\ell_i(\xi_k)=\delta_{ik}$.
We represent $s_\ell$ in the same basis with nodal values $s_{ij}$.

Collocating the first order system in Eq.~\eqref{eq:firstorder} at the nodes  gives for the nodal matrices $\mathbf g$ and $\mathbf s$,
\begin{equation}
-\frac{2}{h_u}D^{\xi}\mathbf g=\mathbf s,
\qquad
\frac{2}{h_v}\mathbf s (D^{\eta})^{\top}
=\mathbf V\odot\mathbf g,
\label{eq:collocation}
\end{equation}
where $(D^\xi)_{ik}=\ell_k'(\xi_i)$ and
$(D^\eta)_{jk}=\ell_k'(\eta_j)$ are the reference differentiation matrices,
$V_{ij}=V_\ell(u'_i,v'_j)$,  and $\odot$ denotes
the elementwise product.
That is, in each element we solve
  \begin{align}
    \label{eq:collocation g}
    -\frac{2}{h_u}\sum_{k}D^{\xi}_{ik} \,g_{kj}
    &=s_{ij}, \\
    \frac{2}{h_v} \sum_{k}D^{\eta}_{jk} \,s_{ik}
    &= V_{ij} g_{ij}.
      \label{eq:collocation s}
  \end{align}

\begin{figure*}[!t]
\includegraphics[width=\textwidth]{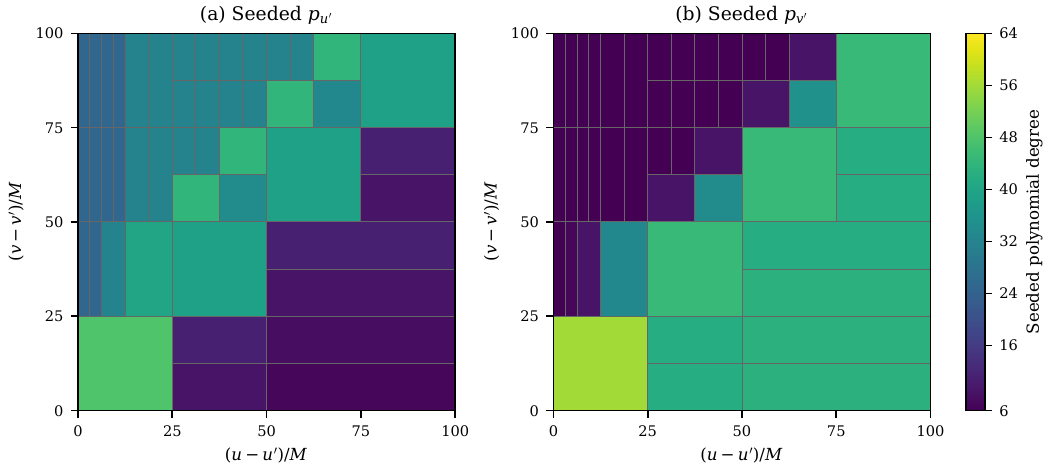}
\caption{The initial mesh for $\ell=20$ at field radius $r=6M$ on a
  domain of depth $D=100M$. The same initial mesh of $46$ nonconforming elements
  is shown in both panels, with element boundaries outlined. The mesh builder
  constructs the initial mesh by estimating the phase accumulated across an
  element and repeated directional bisection until each element accumulates the
  same total phase in each direction, as described in the main text. Here the
  widest elements are $50M$ wide, half the full domain.  Colors give the initial
  degree in the $u'$ direction in panel (a) and the $v'$ direction in panel (b),
  on a common scale. These are the elements and degrees assigned by the phase
  model before convergence-driven refinement. Anisotropic element sizes and
  degrees efficiently represent the anisotropic solution (Fig.~\ref{fig:green}).
}
\label{fig:degree-seeds}
\end{figure*}

\subsection{Boundary conditions and element coupling}
\label{sec:sylvester}

The collocation equation has differentiation matrices that we effectively
  need to invert. However, the differentiation matrices are singular. In
  practice, this means what we are actually doing by solving the collocation
  system is integrating the differential equations, which requires boundary
  conditions supplied by coupling the elements together. That is, the boundary
  conditions come from neighbors whose solution we already have, and from the
  boundary conditions at the computational domain boundary. If two elements
  have different polynomial degrees or physical sizes we use barycentric
  interpolation~\cite{BerrutTrefethen2004} to provide boundary data. In strong form collocation these
  values replace the corresponding equations in
  Eq.~\eqref{eq:collocation}. Together with the remaining equations the
  numerical solution is fully determined.

We encode the boundary conditions and element coupling in row-replaced
differentiation operators $L_u$ and $L_v$. Order the nodes so the inflow nodes
have index zero and let $e_0=(1,0,\ldots,0)^{\top}$. Replace the first rows of $-2D_\xi/h_u$ and
$-2D_\eta/h_v$ by $e_0^{\top}$ to obtain $L_u$ and $L_v$. 

For prescribed coupling vectors $\mathbf g_{\rm in}$ and $\mathbf s_{\rm in}$,
the element system becomes
\begin{align}
L_u\mathbf g&=R\mathbf s+e_0\mathbf g_{\rm in}^{\top},\nonumber\\
\mathbf s L_v^{\top}+\widetilde{\mathbf V}\odot\mathbf g&=\mathbf s_{\rm in} e_0^{\top},
\label{eq:boundary-enforced-collocation}
\end{align}
where $R=I-e_0e_0^{\top}$ zeros the first row of $\mathbf s$, and
$\widetilde{\mathbf V}$ is $\mathbf V$ with its first column zeroed.
The replaced equations are therefore $g_{0j}=(\mathbf g_{\rm in})_j$ and $s_{i0}=(\mathbf s_{\rm in})_i$.
All other entries retain the differential equations.

\begin{figure*}[!t]
\includegraphics[width=\textwidth]{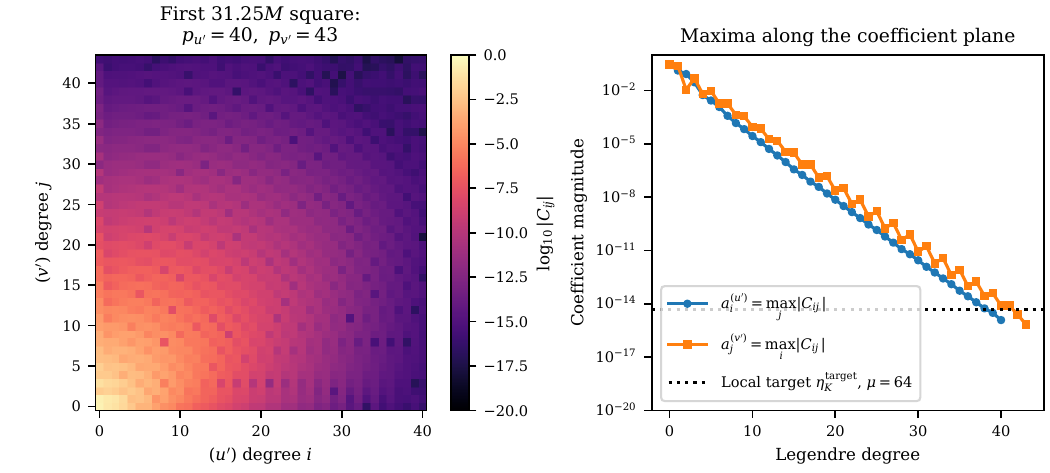}
\caption{Spectral coefficient decay on the first $31.25M$ square element
of the undifferentiated mode $g_0$ at $r=6M$, with degrees $p_{u'}=40$ and
$p_{v'}=43$. Left: tensor Legendre coefficient magnitudes. Right: maxima over the other index give
the two directional profiles. Their approximately geometric decay over
more than fourteen orders of magnitude demonstrates spectral resolution
of the smooth mode. The dotted line is the saved resolution target for
this illustrative solve ($\mu=64$).}
\label{fig:resolution-coefficient-plane}
\end{figure*}

Since the first column of $\mathbf s$ is prescribed, we separate it from the
unknown block $X$,
\begin{equation}
\mathbf s=[\mathbf s_{\rm in}\;X],
\end{equation}
with a similar decomposition of the differentiation matrix
\begin{equation}
L_v=\begin{bmatrix}1&\mathbf 0^{\top}\\\mathbf c&T\end{bmatrix}.
\end{equation}

Here $X$ has size $n_{u'}\times(n_{v'}-1)$, with
$n_{u'}=p_{u'}+1$ and $n_{v'}=p_{v'}+1$.
Solving the first equation in Eq.~\eqref{eq:boundary-enforced-collocation}
for $\mathbf g$ gives
\begin{equation}
\mathbf g=\mathbf g_0+H\mathbf s,
\qquad
\mathbf g_0=L_u^{-1}e_0\mathbf g_{\rm in}^{\top},\quad H=L_u^{-1}R.
\label{eq:element-field-recovery}
\end{equation}
Substituting into the remaining columns of the second equation yields
\begin{align}
X T^{\top}+V_I\odot(HX)&=C_I,\nonumber\\
C_I&=-V_I\odot\mathbf g_{0,I}-\mathbf s_{\rm in}\mathbf c^{\top},
\label{eq:element-reduced-system}
\end{align}
where $V_I$ and $\mathbf g_{0,I}$ omit the first columns of
$\widetilde{\mathbf V}$ and $\mathbf g_0$.

Solving Eq.~\eqref{eq:element-reduced-system} directly is expensive and so we
instead first precondition the system with a rank-one approximation
$V_I\approx\boldsymbol\alpha\boldsymbol\beta^{\top}$. The potential depends
only on $r_*$, and hence on the difference of the two null coordinates. We
take $\boldsymbol{\alpha}$ and $\boldsymbol{\beta}$ to be its values along the
two coordinate lines through the element center, with $\boldsymbol{\beta}$
divided by the central value, so that the approximation is exact on both
lines. On wide elements at low multipoles, where this cross approximation
is poor, we use the
leading singular vectors of $V_I$ instead. Writing
$D_\alpha=\operatorname{diag}(\boldsymbol\alpha)$ and
$D_\beta=\operatorname{diag}(\boldsymbol\beta)$, the approximate potential
term becomes $D_\alpha HXD_\beta$. Multiplying the approximate equation
on the right by $D_\beta^{-1}$ gives the Sylvester equation
\begin{equation}
(D_\alpha H)X+X(T^{\top}D_\beta^{-1})=C_I D_\beta^{-1}.
\label{eq:element-sylvester-preconditioner}
\end{equation}
The Bartels--Stewart algorithm~\cite{BartelsStewart1972} solves this
system using Schur factorizations of the two coefficient matrices.

The Sylvester solve supplies an initial approximation to $X$. Correction sweeps then evaluate the residual of
Eq.~\eqref{eq:element-reduced-system} using the full $V_I$, solve
Eq.~\eqref{eq:element-sylvester-preconditioner} with $C_I$ replaced by that
residual, and adds the resulting correction to $X$. The rank-one
approximation accelerates the solve, while the residual tolerance is
checked against the original collocation system. After convergence,
Eq.~\eqref{eq:element-field-recovery} recovers $\mathbf g$. If the residual
fails to reach the tolerance within the allowed number of sweeps, the linear system in Eq.~\eqref{eq:element-reduced-system} permits a dense solve as a fallback. A dense factorization costs
$O(n_{u'}^3 n_{v'}^3)$, while the Sylvester factorization costs
$O(n_{u'}^3+n_{v'}^3)$.

\subsection{Element solve order}
\label{sec:solve-order}

The order in which we solve the elements is shown in
Fig.~\ref{fig:causal-march}. We start with the element that has a
vertex at the field event, which requires only the characteristic
boundary data. Each later element requires data on its two inflow
edges, from the boundary of the domain or from elements already
solved. This defines a directed graph that gives a (non-unique) order
in which to solve the elements. Elements at the same causal depth may
be solved in parallel. However, boundary communication overhead
typically favors parallelization across independent $\ell$ modes.

\subsection{Choice of initial mesh}
\label{sec:causal-march}

The choice of domain decomposition, i.e., how many elements to have, their
  polynomial degrees, and their size, can have a major impact on the computational
  efficiency of our scheme. We discuss adaptive refinement in \S~\ref{sec:amr} below
  and focus here on our choice of initial mesh.

For each angular degree $\ell$, we choose the initial element widths
by estimating how many oscillations of $g_\ell$ the polynomial must
resolve along each null direction.
For a locally constant potential $ V_{\ell}=V_{0}$ the characteristic system Eq.~\eqref{eq:null} has the closed-form solution~\cite{Barack:1999wf}
\begin{equation}
g_{\ell}(u,v;u',v')=\frac{1}{2}\,
J_{0}\!\left(2\sqrt{V_{0}(u-u')(v-v')}\right),
\label{eq:bessel}
\end{equation}
where $J_0$ is the Bessel function of the first kind of order~0. This expression satisfies both the (constant-potential) equation and the boundary data.
The phase-gradient magnitudes inferred from Eq.~\eqref{eq:bessel} are
\begin{gather}
  \label{eq:4}
  k_{u'}=\sqrt{V_0(v-v')/(u-u')}\,, \\
  k_{v'}=\sqrt{V_0(u-u')/(v-v')}\,.
\end{gather}
At the element center, $k_{u'}$ estimates the phase change per unit
$u'$ at fixed $v'$, and $k_{v'}$ the change per unit $v'$ at fixed
$u'$. One cycle corresponds to a change of $2\pi$ in the Bessel
argument. The estimated phase spans across the element are
\begin{equation}
\Delta\phi_{u'}\simeq k_{u'}h_u,
\qquad
\Delta\phi_{v'}\simeq k_{v'}h_v.
\end{equation}
Within this local model, simultaneous saturation of a common phase budget,
$\Delta\phi_{u'}=\Delta\phi_{v'}=\Delta\phi$, gives
\begin{equation}
\frac{h_u}{h_v}=\frac{u-u'}{v-v'},
\qquad
h_u h_v=\frac{(\Delta\phi)^2}{V_0}.
\label{eq:seed-shape-area}
\end{equation}
Equal phase spans therefore fix the aspect ratio independently of $V_0$,
while the budget sets the coordinate area at fixed $V_0$. The model favors
wide, short elements outward, tall, narrow elements toward the horizon,
and nearly square elements near the diagonal. The budget is tunable.
We use $\Delta\phi=40~\mathrm{rad}$ at every multipole.

Starting from a square covering the domain, the mesh builder recursively
bisects elements in each direction whose estimated phase span exceeds the
budget. Bisection does not generally use the full phase budget, but it produces
repeated element sizes that let us reuse matrix factorizations and
edge-interpolation operators.

We assign starting degrees from the resulting phase spans using empirical
linear fits, calibrated separately for
the two null directions.  This accommodates the phase spans left by
dyadic splitting without imposing the larger degree in both directions.
Figure~\ref{fig:degree-seeds} shows the resulting seeds on a representative
mesh.

\subsection{Adaptive refinement}
\label{sec:amr}

Adaptive refinement increases the mesh resolution until an error estimate
falls below a prescribed tolerance. An efficient refinement strategy reaches
this tolerance with minimal computational cost.
Here we describe our refinement algorithm. We defer a discussion of the cost to Sec.~\ref{sec:spectral-cost}.

We initialize the element layout and polynomial degrees using the Bessel
phase model of Eq.~\eqref{eq:bessel}, as described in
Sec.~\ref{sec:causal-march}. These degrees determine the matrix dimensions
in Eq.~\eqref{eq:element-reduced-system}. For each element whose inflow
boundary data are available, we apply the following steps:
\begin{enumerate}
\item \textbf{Solve.} Solve Eq.~\eqref{eq:element-reduced-system} to the
algebraic solver tolerance.
\item \textbf{Test.} Test the resolution independently in both null
directions using Eq.~\eqref{eq:modal-tail-acceptance} below.
\item \textbf{Accept or refine.} If both directions pass, store the solution
and supply its outgoing boundary values to downstream elements. Otherwise,
increase the polynomial degree in each failing direction or, if its degree
cap has been reached, bisect the element in that direction. Return to
step~1 for the refined element or its children, processing each child once
its inflow boundary data are available.
\end{enumerate}

At fixed angular degree $\ell$, we expand the nodal field in Legendre
polynomials of degrees $i$ and $j$ in the two element coordinates,
\begin{equation}
g_{\ell}(\xi,\eta)\approx
\sum_{i=0}^{p_{u'}}\sum_{j=0}^{p_{v'}}C_{ij}P_i(\xi)P_j(\eta),
\end{equation}
where $P_{i}$ are the Legendre spectral basis functions. Since $|P_i|\le1$ on the reference interval, the sum of the magnitudes of
discarded coefficients bounds the corresponding change in the field.
The unknown coefficients beyond the represented degrees cannot be measured
directly, but an analytic field is expected to exhibit geometric coefficient
decay before arithmetic noise dominates. To track this decay separately in
each direction, we use the profiles
\begin{equation}
a_i^{(u')}=\max_j|C_{ij}|,
\qquad
a_j^{(v')}=\max_i|C_{ij}|.
\end{equation}
Figure~\ref{fig:resolution-coefficient-plane} shows the approximately geometric decay of both profiles. The even and odd coefficients in the $v'$ direction decay at nearly the same rate but have different amplitudes, giving the profile its stepped appearance.

We estimate the contribution of the high-degree Legendre coefficients
separately in each direction. For a geometric profile
$a_k\sim A\rho^{-k}$ with $\rho>1$, summing from the highest represented
polynomial degree $p$ in that direction gives the estimate
\begin{equation}
  \label{eq:5}
  T_p = \sum_{k=p}^{\infty}a_{k} 
  = a_p\frac{\rho}{\rho-1}\,.
\end{equation}
Estimates of this kind, extrapolated from the decay of the highest
Legendre coefficients, are used to adapt spectral-element
meshes~\cite{Mavriplis1994}. An element is accepted only
when both directional estimates satisfy
\begin{equation}
T_{p_{u'}}^{(u')} < \mu\epsilon_{64}\max_{ij}|C_{ij}|,
\qquad
T_{p_{v'}}^{(v')} < \mu\epsilon_{64}\max_{ij}|C_{ij}|.
\label{eq:modal-tail-acceptance}
\end{equation}
The right-hand side of Eq.~\eqref{eq:modal-tail-acceptance} estimates the
smallest contribution from high-degree coefficients we can resolve
for each field. For the undifferentiated mode $g_\ell$,
the characteristic boundary value $1/2$ sets the scale. For the
field-point derivatives $\partial_u g_\ell$ and
$\partial_v g_\ell$, the boundary data can exceed $1/2$.

Here $\epsilon_{64}=2^{-52}$ is the machine epsilon for \texttt{float64}.
We raise the noise floor by a factor $\mu>1$ to account for errors in the
modal transforms and the algebraic solve, as well as errors in the inflow
data from previously solved elements. We find that $\mu\gtrsim64$ prevents
accumulated numerical noise from triggering further refinement.

\begin{figure}[t]
\includegraphics[width=\columnwidth]{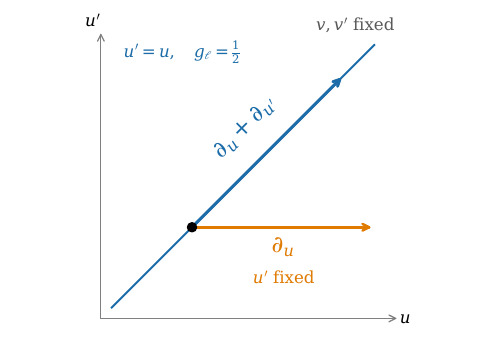}
\caption{Differentiating characteristic data in argument space, with $v,v'$
fixed. The boundary value is constant along $u'=u$, so its derivative in
the tangent direction $\partial_u+\partial_{u'}$ vanishes. The field
partial derivative $\partial_u$ holds $u'$ fixed and leaves this surface so
it need not vanish. }
\label{fig:field-derivative-constraint}
\end{figure}

\subsection{Field-point derivative fields}
\label{sec:derivatives}

\begin{figure*}[t]
\includegraphics[width=\textwidth]{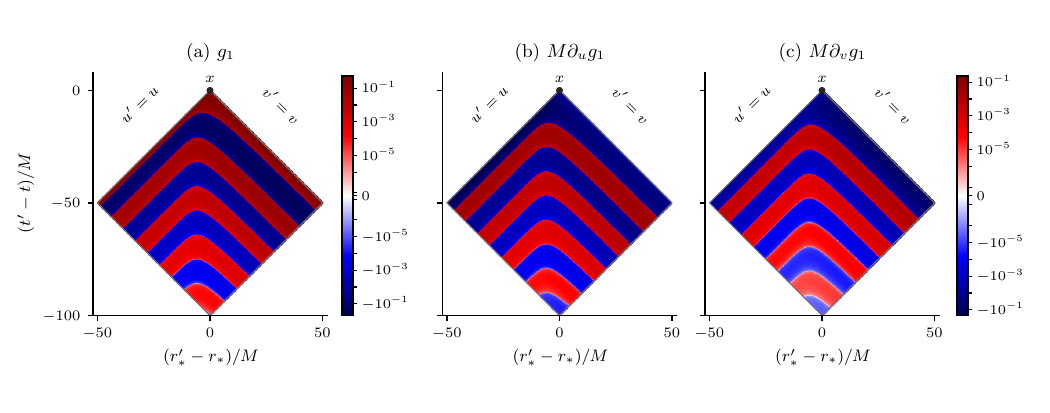}
\caption{The undifferentiated mode and its field-point derivatives for $\ell=1$ and
$r=6M$. The source-null square
$0\le u-u',v-v'\le100M$ is shown as a diamond in
$(r_*'-r_*,t'-t)$, with the field event $x$ at its upper tip.
(a) $g_1$, (b) $M\partial_u g_1$, and (c)
$M\partial_v g_1$.
The colors use symmetric logarithmic scales with a linear core six
decades below the peak. Panels (b) and (c) share the right-hand color bar.
Panel (a) has its own scale. The derivative fields are obtained from
separate characteristic solves with the data in
Eq.~\eqref{eq:field-null-boundary-data}.}
\label{fig:field-derivative-diamonds}
\end{figure*}

\begin{figure}[t]
\includegraphics[width=\columnwidth]{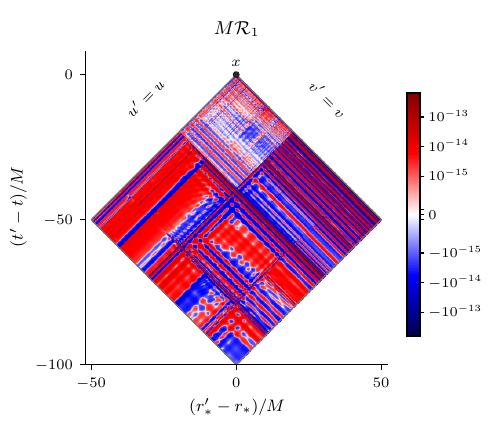}
\caption{Time-translation residual $M\mathcal R_1$ for the three fields
in Fig.~\ref{fig:field-derivative-diamonds}, at $r=6M$.
We compute the source derivatives by differentiating the spectral
interpolant of $g_1$ with respect to the source coordinates.}
\label{fig:field-derivative-identity}
\end{figure}

 The self-force integrands in
Eq.~\eqref{eq:integrands} require the two null derivatives $\partial_u g_\ell$
and $\partial_v g_\ell$, taken with respect to the field point while
holding the source point fixed.
The potential $V_\ell(r')$ is unchanged by field-point differentiation,
so Eq.~\eqref{eq:null} gives
\begin{equation}
\left[\partial_{u'}\partial_{v'}+V_\ell(r')\right]
\begin{pmatrix}
g_\ell \\
\partial_u g_\ell \\
\partial_v g_\ell
\end{pmatrix}=0.
\label{eq:common-field-operator}
\end{equation}
Consequently, the first-order formulation~  and collocation
system, Eqs.~\eqref{eq:firstorder}~\&~\eqref{eq:collocation}, apply to each component with only the boundary data changing.

The boundary data for the derivatives can be determined analytically. The constant characteristic value
\begin{equation}
g_\ell(u,v;u,v')=\frac12
\end{equation}
fixes $g_\ell$ on the constraint surface $u'=u$ in the space of its
arguments (Fig.~\ref{fig:field-derivative-constraint}). To remain on the surface, $u'$ must change with $u$. Differentiating
the constant boundary value therefore gives
\begin{equation}
0=\frac{\dd}{\dd u}g_\ell(u,v;u,v')
=\left.(\partial_u+\partial_{u'})g_\ell\right|_{u'=u}.
\label{eq:moving-characteristic-chain-rule}
\end{equation}
Thus $\partial_u g_\ell=-\partial_{u'}g_\ell$ on this edge.
In contrast, changing $v$ preserves $u'=u$, so $\partial_v g_\ell=0$
there. On the other edge, the same argument gives
$\partial_u g_\ell=0$ and $\partial_v g_\ell=-\partial_{v'}g_\ell$.

On
$u'=u$, taking another derivative and using the PDE~\eqref{eq:null} gives
\begin{equation}
\left.\partial_{v'}\partial_u g_\ell\right|_{u'=u}
=-\left.\partial_{v'}\partial_{u'}g_\ell\right|_{u'=u}
=\frac12 V_\ell(r').
\label{eq:boundaryConstraintIdentity}
\end{equation}
Integrating the leftmost and rightmost terms of  Eq.~\eqref{eq:boundaryConstraintIdentity} equality from the vertex corner
along $u'=u$ yields
\begin{equation}
\left.\partial_u g_\ell\right|_{u'=u}
=\frac12\int_v^{v'}V_\ell\!\left(R(\bar v')\right)\,\dd\bar v',
\label{eq:derivative-edge-integral-u}
\end{equation}
where the argument to the potential  satisfies  $r_*(R)=(\bar v'-u)/2$. The integral is easy to perform in the radial coordinate. Since
$\dd\bar v'=2\,\dd R/f(R)$, the integral \eqref{eq:derivative-edge-integral-u} evaluates to
$A_\ell(r)-A_\ell(r')$, with
\begin{equation}
A_\ell(r)=\frac{\ell(\ell+1)}{4r}+\frac{M}{4r^2}.
\label{eq:derivative-boundary-antiderivative}
\end{equation}
On the other edge,  $v'=v$, the corresponding integral runs from $u$ to $u'$, and
$\dd\bar u'=-2\,\dd R/f(R)$ reverses the radial orientation, giving
$A_\ell(r')-A_\ell(r)$. Thus the derivative fields have characteristic data
\begin{equation}
\begin{aligned}
\left.(\partial_u g_\ell,\partial_v g_\ell)\right|_{u'=u}
&=\bigl(A_\ell(r)-A_\ell(r'),\,0\bigr),\\
\left.(\partial_u g_\ell,\partial_v g_\ell)\right|_{v'=v}
&=\bigl(0,\,A_\ell(r')-A_\ell(r)\bigr).
\end{aligned}
\label{eq:field-null-boundary-data}
\end{equation}

We use the same algorithm for the field-point derivatives as for the
undifferentiated mode, replacing the constant data~\eqref{eq:chardata}
with the characteristic data~\eqref{eq:field-null-boundary-data}.
Figure~\ref{fig:field-derivative-diamonds} compares the three fields on a
common portion of their source domains.

Stationarity of the background metric provides an exact consistency check among the three solutions.  The  Green function depends
on $t$ and $t'$ only through $t-t'$, so $(\partial_t+\partial_{t'})g_\ell=0$.
In null coordinates this becomes
\begin{equation}
\mathcal R_\ell\equiv
\partial_u g_\ell+\partial_v g_\ell
+\partial_{u'}g_\ell+\partial_{v'}g_\ell=0.
\label{eq:field-derivative-time-identity}
\end{equation}
Figure~\ref{fig:field-derivative-identity} shows this residual for $\ell=1$. Its
root-mean-square value is of order $10^{-14}$ on the domain.

\subsection{Late-time tail}
\label{sec:tail}

The history integral in Eq.~\eqref{eq:force-mode-endpoint} extends
over the entire past worldline. However, we solve for each Green-function mode and its
field-point derivatives on finite  null
source coordinate squares. For each mode and observable $k$, let $D$ be the depth
of the square over which we integrate numerically and $s_k$ the
lookback time $s=t-t'$ at which the worldline leaves that square.
The numerical contribution to the history integral is
\begin{equation}
I^{(\ell)}_{k,\mathrm{num}}(D)=\int_0^{s_k}
\frac{2\ell+1}{r\,r'(s)\,\dot t'(s)}\,f^{(\ell)}_k(s)\,\dd s,
\label{eq:Iell}
\end{equation}
where Eq.~\eqref{eq:integrands} gives the self-field and force
kernels $f^{(\ell)}_k$.
For modes with a resolvable late-time tail, we use an analytical model for
the remainder of the integral,
\begin{equation}
  \widehat I^{(\ell)}_k(D)
  =I^{(\ell)}_{k,\mathrm{num}}(D)
  +I^{(\ell)}_{k,\mathrm{tail}}(D)
  \approx I^{(\ell)}_k.
  \label{eq:corrected}
\end{equation}
To determine how far into the past we need to solve numerically,
we first consider the late-time behavior of the Green-function modes.

At fixed source and field radii, each angular mode $g_\ell(s;r,r')$
rings down in a sequence of exponentially damped quasinormal modes
(QNMs), then decays as an inverse power of the lookback time
$s$~\cite{Price:1971fb,Price:1972pw,Leaver:1986gd,Gundlach:1993tp,Andersson:1996cm}.
The ringing comes from the poles of the frequency-domain Green
function and the power law from the branch cut that ends at zero
frequency~\cite{Leaver:1986gd,Ching:1995tj,Su:2026fvj}. Earlier Green-function
calculations of the self-force represented the distant past by a sum
over QNMs and an integral along the branch cut~\cite{Casals:2013mpa},
or by the late-time expansion of the branch-cut
contribution~\cite{Wardell:2014kea}. The QNM overtones decay faster
than the fundamental mode, which therefore supplies the longest-lived
ringing contribution. We model the late time field as the sum of a Price
power law and the fundamental QNM,
\begin{equation}
 g_\ell^{\rm tail}=g_\ell^{\rm P}+g_\ell^{\rm QNM}.
 \label{eq:tail-model}
\end{equation}

\begin{table}[t]
\caption{Constants of the tail model, Eq.~\eqref{eq:tail-model}: the
leading Price coefficient $\alpha_\ell$ of Eq.~\eqref{eq:tail-leading},
the fundamental quasinormal frequency $\omega_\ell$, and the excitation
factor $C_\ell$ for the horizon normalization of $q_\ell$.
Table~\ref{tab:tail-constants-full} gives them to ten digits.}
\label{tab:tail-constants}
\begin{ruledtabular}
\begin{tabular}{crcc}
$\ell$ & $\alpha_\ell$ & $M\omega_\ell$ & $C_\ell$ \\
\colrule
0 & $-4$ & $0.11045-0.10490\,i$ & $0.41241+0.22053\,i$ \\
1 & $4/3$ & $0.29294-0.09766\,i$ & $0.25633-0.03817\,i$ \\
2 & $-8/45$ & $0.48364-0.09676\,i$ & $0.14738-0.13327\,i$ \\
3 & $16/875$ & $0.67537-0.09650\,i$ & $0.04055-0.16245\,i$ \\
4 & $-128/77175$ & $0.86742-0.09639\,i$ & $-0.05042-0.13859\,i$ \\
5 & $128/916839$ & $1.05961-0.09634\,i$ & $-0.10796-0.07821\,i$ \\
\end{tabular}
\end{ruledtabular}

\end{table}

\begin{figure*}[t]
\includegraphics[width=\textwidth]{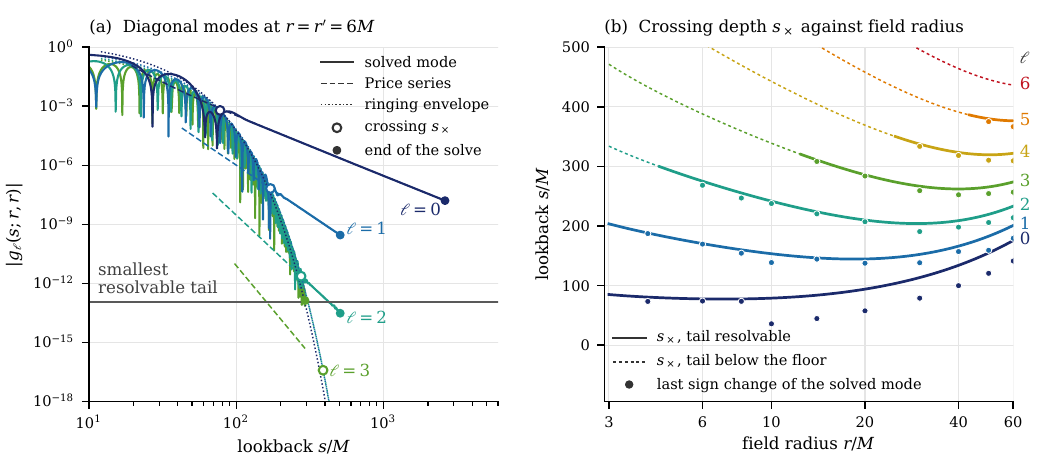}
\caption{The transition from ringing to the power-law tail.
(a)~Magnitudes of the solved modes on the diagonal $r'=r=6M$,
with the two parts of the tail model: the Price series
$g_\ell^{\rm P}$ and the envelope of the ringing $g_\ell^{\rm QNM}$.
Neither is fitted. Open circles mark the predicted crossing depth
$s_\times$ of Eq.~\eqref{eq:tail-crossing}, and filled circles the depth
at which the solver ended each mode. The $\ell=3$ crossing lies below
the smallest resolvable amplitude (horizontal line), and that mode
reaches its arithmetic floor while still ringing.
(b)~Crossing depth against field radius for $\ell\le6$. Curves
are solid where the tail is resolvable in double precision. Points mark the last sign change
on the diagonal of each mode solved in Sec.~\ref{sec:domain-size}, a
measure of the end of the ringing that uses no model.}
\label{fig:tail-ringdown-exit}
\end{figure*}

\paragraph*{Price series.}
The branch-cut contribution has an expansion in inverse powers of lookback time $s$,
with logarithms, whose leading term is Price's law
$g_\ell\sim s^{-(2\ell+3)}$~\cite{Casals:2012tb,Casals:2015nja}.
Following Casals and Ottewill~\cite{Casals:2015nja}, we use the
dimensionless lookback time $\mathcal T=s/(2M)$ and denote the leading
decay exponent by $p=2\ell+3$. We keep terms through second subleading
order in $1/\mathcal T$,
\begin{equation}
 \begin{split}
 g_\ell^{\rm P}(s,r',r)={}&\frac{A_{\ell,0}(r',r)}{\mathcal T^p}
 +\frac{A_{\ell,1}(r',r)}{\mathcal T^{p+1}}\\
 &+\frac{A_{\ell,2}(r',r)+B_{\ell,2}(r',r)\log\mathcal T}
   {\mathcal T^{p+2}} \\
                          &\enspace
+                         O\left[\frac{\log \mathcal{T}}{\mathcal{T}^{p+3}}\right].
 \end{split}
 \label{eq:tail-price}
\end{equation}
The coefficients depend on both radii, so the same series applies along
circular and eccentric histories. With $x=r/(2M)$ and $x'=r'/(2M)$, the
leading one is~\cite{Casals:2015nja}
\begin{equation}
\begin{gathered}
 A_{\ell,0}(r',r)=\alpha_\ell\,xx'\,P_\ell(2x-1)\,P_\ell(2x'-1),\\
 \alpha_\ell=\frac{2\,(-1)^{\ell+1}\,(2\ell+2)!}{[(2\ell+1)!!]^2}
 \binom{2\ell}{\ell}^{-2},
\end{gathered}
 \label{eq:tail-leading}
\end{equation}
in which $xP_\ell(2x-1)$ is the static radial solution that is regular
at the horizon. The series \eqref{eq:tail-price} comes from expanding the horizon-regular
radial solution and the branch-cut discontinuity at low frequency.
Equation~\eqref{eq:tail-leading} is the leading term of that expansion,
and $A_{\ell,1}$, $A_{\ell,2}$, and $B_{\ell,2}$ give the next two terms.
Appendix~\ref{app:tail-integration} gives $A_{\ell,1}$ and $B_{\ell,2}$
in closed form for every $\ell$, and $A_{\ell,2}$ up to one radial
function that we integrate numerically for $\ell\ge1$.
We can reduce the truncation error by retaining more terms in the Price
series or by delaying the transition to the late-time model.
Reference~\cite{Casals:2015nja} gives the prescription for higher orders.

\paragraph*{Quasinormal ringing.}
Near the transition to the power law the ringing is still appreciable.
We include the least-damped (fundamental) mode,
\begin{equation}
 g_\ell^{\rm QNM}(s,r',r)=\operatorname{Re}\!\left[
 C_\ell\,q_\ell(r')\,q_\ell(r)\,e^{-i\omega_\ell s}\right].
 \label{eq:tail-qnm}
\end{equation}
Here $\omega_\ell$ is the fundamental scalar QNM frequency and $q_\ell$
its radial eigenfunction, the solution of the homogeneous radial
equation that is purely ingoing at the horizon and purely outgoing at
infinity~\cite{Leaver:1985ax,Kokkotas:1999bd,Berti:2009kk}. We normalize
it to unit ingoing amplitude, $q_\ell\to e^{-i\omega_\ell r_*}$ as
$r\to2M$, and evaluate both $\omega_\ell$ and $q_\ell$ by Leaver's
continued-fraction method~\cite{Leaver:1985ax}. With this normalization the
complex amplitude $C_\ell$ is the excitation factor of the
mode~\cite{Leaver:1986gd,Andersson:1995zk,Andersson:1996cm,Berti:2006wq}. It is fixed by the residue of the
frequency-domain Green function at $\omega_\ell$ and depends on neither
radius, so the ringing introduces no adjustable parameter.
Table~\ref{tab:tail-constants} lists $\alpha_\ell$, $\omega_\ell$, and
$C_\ell$ for $\ell\le5$, the multipoles whose tail we use
(Sec.~\ref{sec:ringdown-exit}). Appendix~\ref{app:tail-integration}
gives $q_\ell$ and the derivation of $C_\ell$.

\begin{table}[t]
\caption{Ringdown crossing $s_\times$ and stopping depths of $g_\ell$
and its field-point derivatives for all modes with resolvable tails at four radii.
The last column gives the largest absolute difference from the
frequency-domain circular-orbit mode integrals across the four
observables, in units $M=q=1$.}
\label{tab:tail-stop-depths}
\begin{ruledtabular}
\begin{tabular}{rcrrrrc}
$r/M$ & $\ell$ & $s_\times/M$ & $D_g/M$ & $D_{\partial_u g}/M$ & $D_{\partial_v g}/M$ & $\max_k|\Delta F^{(\ell)}_{k,\mathrm{ret}}|$ \\
\colrule
6 & 0 & 77.4 & 2617.2 & 2109.4 & 2617.2 & $2.4\times10^{-13}$ \\
 & 1 & 170.3 & 507.8 & 507.8 & 507.8 & $7.8\times10^{-15}$ \\
 & 2 & 275.1 & 507.8 & 507.8 & 507.8 & $2.3\times10^{-14}$ \\
\colrule
10 & 0 & 78.7 & 2695.3 & 1914.1 & 2695.3 & $2.0\times10^{-13}$ \\
 & 1 & 153.3 & 507.8 & 507.8 & 507.8 & $1.5\times10^{-14}$ \\
 & 2 & 241.6 & 507.8 & 507.8 & 507.8 & $1.1\times10^{-14}$ \\
\colrule
20 & 0 & 93.9 & 3632.8 & 3515.6 & 3632.8 & $2.2\times10^{-14}$ \\
 & 1 & 144.5 & 1054.7 & 859.4 & 1054.7 & $9.6\times10^{-15}$ \\
 & 2 & 209.9 & 507.8 & 507.8 & 507.8 & $9.1\times10^{-15}$ \\
 & 3 & 285.8 & 371.1 & 371.1 & 371.1 & $3.4\times10^{-15}$ \\
\colrule
60 & 0 & 175.6 & 8242.2 & 4414.1 & 8242.2 & $6.1\times10^{-15}$ \\
 & 1 & 200.9 & 2500.0 & 1914.1 & 2500.0 & $5.5\times10^{-15}$ \\
 & 2 & 233.2 & 1289.1 & 976.6 & 1289.1 & $6.2\times10^{-15}$ \\
 & 3 & 273.9 & 820.3 & 644.5 & 781.2 & $4.8\times10^{-15}$ \\
 & 4 & 322.0 & 585.9 & 468.8 & 566.4 & $6.3\times10^{-15}$ \\
 & 5 & 376.5 & 507.8 & 507.8 & 507.8 & $6.7\times10^{-16}$ \\
\end{tabular}
\end{ruledtabular}

\end{table}

\paragraph*{Derivative fields.}
The derivative fields of Sec.~\ref{sec:derivatives} have
corresponding tail models. At a fixed source event $\partial_t s=1$, so
\begin{equation}
\begin{aligned}
 \partial_u g_\ell^{\rm tail}&=\tfrac12\left(\partial_s-f\,\partial_r\right)
 g_\ell^{\rm tail},\\
 \partial_v g_\ell^{\rm tail}&=\tfrac12\left(\partial_s+f\,\partial_r\right)
 g_\ell^{\rm tail},
\end{aligned}
 \label{eq:tail-null-derivatives}
\end{equation}
with $f=1-2M/r$. The lookback derivative raises each power of
$1/\mathcal T$ by one, and the radial derivative acts on the field-point
factor of the radial coefficients and on $q_\ell(r)$.  For the monopole
$A_{0,0}\propto rr'$, so the radial-force operator $\partial_r-1/r$ of
Eq.~\eqref{eq:integrands r} annihilates the leading term.
The radial-force kernel therefore decays as $s^{-4}$. For $\ell\ge1$ the
leading coefficient survives.

\subsection{Leaving the ringdown}
\label{sec:ringdown-exit}

\begin{figure*}[t]
\includegraphics[width=\textwidth]{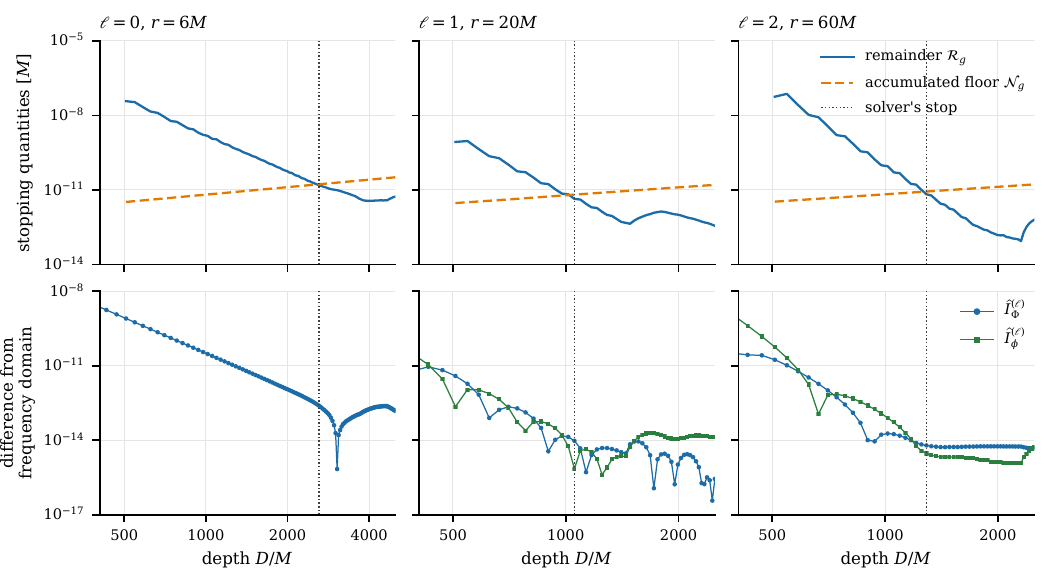}
\caption{Depth dependence of the diagonal quadrature for three
undifferentiated modes, each continued beyond its stopping depth (dotted line).
\textbf{Top:} Estimated remainder $\mathcal R_g$ and accumulated numerical uncertainty
$\mathcal N_g$. \textbf{Bottom:} Differences between the completed
circular-orbit history integrals $\widehat I^{(\ell)}_\Phi$ and
$\widehat I^{(\ell)}_\phi$ and the corresponding frequency-domain
modes as we vary the depth $D$ at which we switch to the late-time
model. Neither mode has a coincidence term. The monopole has no azimuthal force.}
\label{fig:tail-quadrature-knee}
\end{figure*}

On the diagonal $r'=r$, the ringing oscillates under the envelope
$|C_\ell|\,|q_\ell(r)|^2e^{-\gamma_\ell s}$, where
$\gamma_\ell=-\operatorname{Im}\omega_\ell$, while the leading Price
term has magnitude $|A_{\ell,0}(r,r)|(2M/s)^p$. We define the crossing
depth $s_\times(\ell,r)$ as the lookback at which the two are equal,
\begin{equation}
 |C_\ell|\,|q_\ell(r)|^2\,e^{-\gamma_\ell s_\times}
 =|A_{\ell,0}(r,r)|\left(\frac{2M}{s_\times}\right)^{p}
 \equiv a_\times(\ell,r).
 \label{eq:tail-crossing-condition}
\end{equation}
Its solution is
\begin{equation}
\begin{gathered}
 s_\times=-\frac{p}{\gamma_\ell}\,
 W_{-1}\!\left(-\frac{\gamma_\ell\kappa}{p}\right),\\
 \kappa=2M\left[\frac{|A_{\ell,0}(r,r)|}
 {|C_\ell|\,|q_\ell(r)|^2}\right]^{1/p},
\end{gathered}
 \label{eq:tail-crossing}
\end{equation}
where $W_{-1}$ is the lower real branch of the Lambert
function~\cite{Corless:1996zz}. The
principal branch gives a second root that precedes the ringing and has
no meaning.

Figure~\ref{fig:tail-ringdown-exit}(a) compares this prediction with
solved modes at $r=6M$. Before $s_\times$ each mode oscillates under the
ringing envelope. After it, the mode follows the Price series. The
transition occurs at the predicted depth without any adjustment.
Figure~\ref{fig:tail-ringdown-exit}(b) shows $s_\times$ over
$3M\le r\le60M$. It is of order $100M$, grows steadily with $\ell$
at fixed radius, and varies slowly with radius. As a check that
uses no model, the figure also marks the last sign change of each solved
mode on the diagonal: the ringing alternates in sign and the tail does
not. For every mode solved, that last sign change lies within two
ringing periods below $s_\times$.

The amplitude $a_\times$ at the crossing decides whether a mode has a
tail that can be computed in double-precision at all. This amplitude falls steeply with $\ell$, by
about four orders of magnitude per multipole at $r=6M$, and for
$\ell\ge1$ it grows with radius. The solver resolves each
element down to the floor $\mu\epsilon_{64}$ of
Eq.~\eqref{eq:modal-tail-acceptance}, about $10^{-14}$ for $\mu=64$. We
call a tail \emph{resolvable} when $a_\times\ge8\mu\epsilon_{64}$, about
$10^{-13}$. A mode below this threshold reaches its arithmetic floor
while it is still ringing, as $\ell=3$ does in
Fig.~\ref{fig:tail-ringdown-exit}(a), and has no tail to continue. For
$3M\le r\le60M$ the monopole and dipole always have resolvable tails.
The quadrupole does for $r\gtrsim4M$, and $\ell=3$, $4$, and $5$ do
beyond about $12M$, $25M$, and $43M$, respectively. No mode with
$\ell\ge6$ has one inside $60M$. We compute $s_\times$ and $a_\times$
from the leading Price term alone. The integrals in the following
sections use the full model of Eq.~\eqref{eq:tail-model}.

\begin{figure*}[t]
\includegraphics[width=\textwidth]{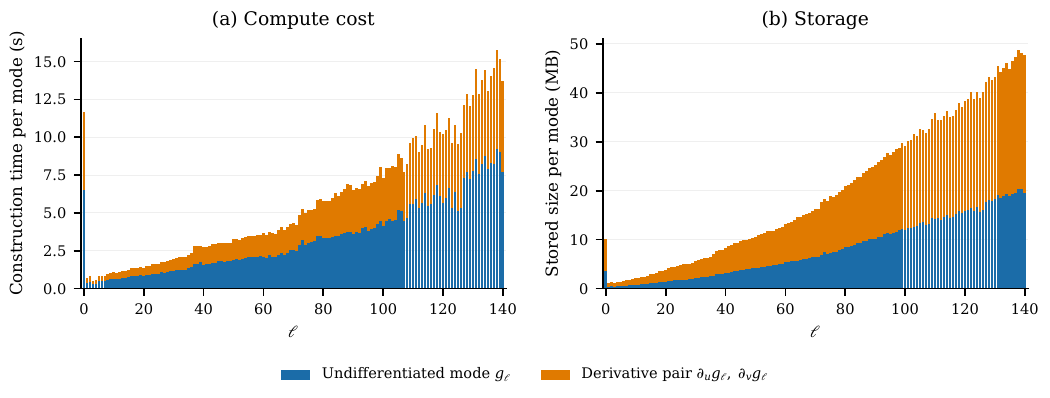}
\caption{Construction work and storage for the $r=6M$ retarded $\ell$-mode catalog
through $\ell=140$. Each bar represents one multipole, with the
undifferentiated mode in blue and both field-point derivatives together in orange.
(a) Elapsed construction time on one single-threaded worker,
including compression and file output. Each derivative pair is timed once. The monopole costs more than
its neighbors because its tail requires a deeper domain
(Sec.~\ref{sec:domain-size}). (b) Measured sizes of the mode files,
including spectral data and metadata, with $1\,\mathrm{MB}=10^6$ bytes.
 The bars sum to $13.39$ worker-minutes and $2.79\,\mathrm{GB}$.}
\label{fig:retarded-catalog-cost}
\end{figure*}

\subsection{Domain depth}
\label{sec:domain-size}

Each field $h\in\{g_\ell,\partial_u g_\ell,\partial_v g_\ell\}$ has its
own null square of side $D$ [Eq.~\eqref{eq:nulldomain}]. For the
modes with resolvable tails, the stopping depth is the first tested element boundary
on the diagonal $r'=r$ at which the estimated tail remainder falls to the
accumulated numerical error,
\begin{equation}
 \mathcal R_h(D)\le\mathcal N_h(D).
 \label{eq:tail-knee}
\end{equation}

For a mode without a resolvable tail, the depth is set when
the largest nodal magnitude of $h$ on an interior element falls to that
element's effective arithmetic floor. 

For the tail criterion, consider the completed diagonal integral
\begin{equation}
 Q_h(D)=\int_0^{D}h(s;r,r)\,\dd s
 +\int_{D}^{\infty}h^{\rm tail}(s;r,r)\,\dd s.
 \label{eq:diagonal-quadrature}
\end{equation}
Moving the transition to the late-time model from $D$ to a greater depth
changes $Q_h$ by the integral of $h-h^{\rm tail}$ over the added interval.
To estimate the remainder beyond $D$, we measure $h-h^{\rm tail}$ over
the final fifth of the computed diagonal, $[D/b,D]$ with $b=5/4$.
(We test Eq.~\eqref{eq:tail-knee} only when $D/b\ge s_\times$, so this
whole interval lies in the tail regime.)
The first omitted Price term falls as $s^{-(2\ell+6)}$ up to
logarithms~\cite{Casals:2015nja}.
For this power law, the integral beyond $D$ is $1/(b^{2\ell+5}-1)$
times its integral over $[D/b,D]$, giving the remainder estimate
\begin{equation}
 \mathcal R_h(D)\simeq\frac{1}{b^{2\ell+5}-1}
 \int_{D/b}^{D}\left|h-h^{\rm tail}\right|\dd s.
 \label{eq:tail-remainder}
\end{equation}

The numerical uncertainty accumulated along the diagonal is
\begin{equation}
 \mathcal N_h(D)=\sum_{K\,\subset\,[0,D]}\varepsilon_K\,w_K,
 \label{eq:tail-floor}
\end{equation}
where $w_K$ is the lookback interval within diagonal element $K$ and
$\varepsilon_K$ is its acceptance floor [Eq.~\eqref{eq:modal-tail-acceptance}],
including any larger floor inherited from its inflow data.

Figure~\ref{fig:tail-quadrature-knee} checks the depth criterion.
As we increase the depth $D$ at which we switch to the late-time model,
the differences between the circular-orbit mode integrals and the
independent frequency-domain results level off where $\mathcal R_g$
meets $\mathcal N_g$.

Table~\ref{tab:tail-stop-depths} shows how the depths vary with radius
and multipole. The monopole requires the deepest square, from about
$2600M$ at $r=6M$ to $8200M$ at $r=60M$. At each radius the higher
multipoles need less depth. The field $\partial_u g_\ell$ often ends
before the undifferentiated mode $g_\ell$, while $\partial_v g_\ell$
usually reaches the same depth as $g_\ell$.

\subsection{Construction cost and storage}
\label{sec:spectral-cost}

The output of the solver for one field radius $r$ is a \emph{catalog}.
It holds the modes $g_\ell$ and their two field-point derivatives, each
stored as a function of the source radius and the time separation.
Every worldline integral in the following sections reads from a catalog
without further field solves, so the cost of building one is the fixed
cost of the method. Figure~\ref{fig:retarded-catalog-cost} shows that
cost and the stored size of each mode $0\le\ell\le140$ at $r=6M$.
These modes were computed using the resolution floor $\mu=64$ and the mode-dependent
stopping depths described above. Timings are means of three builds on
an Intel Core i7-11800H with four workers.

Building the $r=6M$ catalog takes about three and a half minutes on
four workers. The undifferentiated modes account for a little over half
of the $13$ core-minutes of work and $1.1\,\mathrm{GB}$ of the
$2.8\,\mathrm{GB}$ of storage.

At fixed phase budget Eq.~\eqref{eq:seed-shape-area} gives an element area proportional
to $1/V_\ell$, which decreases as $1/[\ell(\ell+1)]$ at large $\ell$, so the
element count would grow quadratically if the phase budget limited every element
in both directions. Between $\ell=60$ and $\ell=140$, the measured construction time
and stored size grow approximately as $\ell^{1.65}$ and $\ell^{1.55}$,
respectively.

\begin{figure*}[!t]
\includegraphics[width=\textwidth]{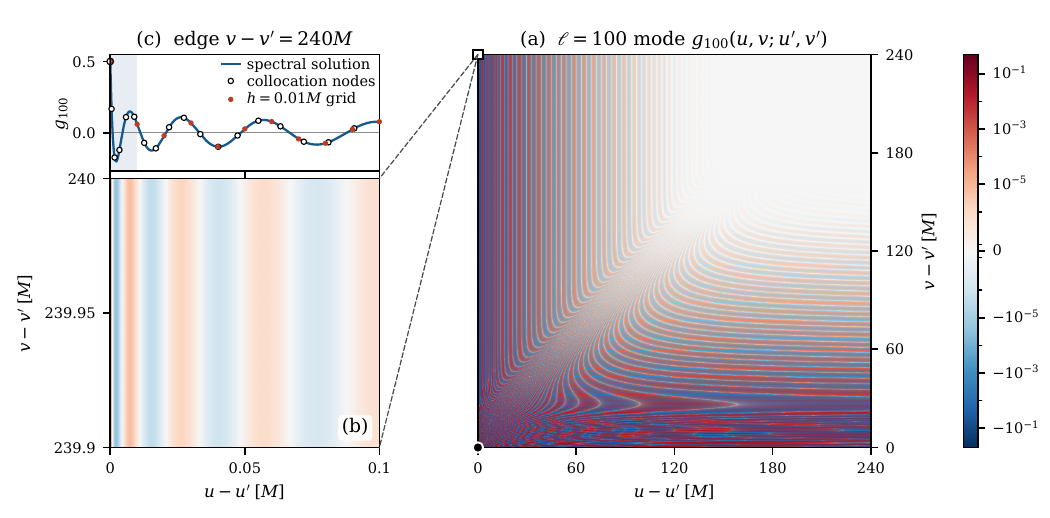}
\caption{Resolution of the boundary layer of the undifferentiated mode
$g_{100}$ for a field point at $r=6M$ (black dot).
(a)~The complete mode, drawn as in Fig.~\ref{fig:green}(a). Near
the two null boundaries its fringes are far narrower than a pixel, producing
banding through image sampling.
(b)~The interpolated spectral solution on the square of side
$0.1M$ at the corner marked in~(a), where the far edge $v-v'=240M$ meets the
light cone $u=u'$, on a linear color scale from $-1/2$ to $1/2$.
(c)~The profile along the top edge of~(b), on the same horizontal
axis. The mode leaves its boundary value $1/2$, crosses zero at
$u-u'=8.59\times10^{-4}M$ and again at $4.52\times10^{-3}M$, both inside the
first interval (shaded) of a uniform grid of spacing $h=10^{-2}M$, whose
samples (red points) miss the entire first negative lobe. Open circles
mark the collocation nodes of the degree-$59$ element that carries the
profile.}
\label{fig:boundary-resolution}
\end{figure*}

For comparison with the finite-difference implementation of
O'Toole, Ottewill, and Wardell~\cite{OToole:2020ejc}, we also construct a
separate catalog of $101$ modes through $\ell=100$, with  every field solved  to  the common depth $D=240M$. Their fourth-order calculation at spacing $h=10^{-2}M$ took
$217\,\mathrm{s}$ on five threads of a Ryzen~7 processor. Computing
the undifferentiated modes alone takes $41\,\mathrm{s}$ on five physical
cores of the i7-11800H. The elapsed times differ by a factor of $5$,
though the two calculations use different numerical resolutions.

The difference in resolution is significant near the characteristic
boundaries. On both  boundaries of the $D=240M$ square, the spectral
$\ell=100$ mode first crosses zero only ${\sim}10^{-3}M$ inward from the
light cone (Fig.~\ref{fig:boundary-resolution}), about an order of magnitude below the finite-difference
spacing $h=10^{-2}M$. Two zero crossings and the first negative lobe
lie before that grid's first interior sample. The spectral mesh resolves
this structure with Gauss--Lobatto nodes clustered toward the light cone (Fig.~\ref{fig:boundary-resolution}).

Measured in allocated core time, a spectral node is roughly $150$
times more expensive than a finite-difference node, but the
calculation uses about $800$ times fewer nodes, which gives the
fivefold reduction in runtime. Sampling the boundary layer on a
uniform grid would increase the finite-difference cost substantially.
Placing roughly ten grid intervals before the first zero requires
$h\sim10^{-4}M$, about $100$ times finer in each direction and $10^4$
times as many nodes. At the same per-node cost and parallel
efficiency, this would take roughly a month on five threads, compared
with less than a minute for the spectral calculation. Adaptive mesh
refinement on a double-null
grid~\cite{Pretorius:2003wc,Thornburg:2010ick} would lower the
finite-difference cost. We have not compared with such a scheme.

Our spectral representation of the $101$ undifferentiated modes over
the full domain occupies
$437\,\mathrm{MB}$. Retaining every value of a uniform grid at O'Toole's quoted spacing would instead require approximately
\begin{equation}
8\times101\left(\frac{240}{0.01}\right)^2
\ \mathrm{bytes}\approx465\,\mathrm{GB},
\end{equation}
about $1000\times$ as much storage.
O'Toole's finite-difference implementation kept only a few rays in working
memory and saves selected rays~\cite{OToole:2020ejc}.
The spectral
catalog makes the complete two-dimensional solution available for later
worldline integrations at modest storage cost.

\section{Worldline integrals of the retarded modes}
\label{sec:history}

We integrate the retarded modes along the worldline and add the
coincidence terms to obtain the retarded force multipoles
(Sec.~\ref{sec:retarded-modes}). We test the calculation on a circular
orbit (Sec.~\ref{sec:retarded-validation}) and show how to obtain the
dissipative self-force on bound geodesics (Sec.~\ref{sec:dissipative}).

\subsection{Integrating the mode fields}
\label{sec:retarded-modes}

\begin{figure*}[t]
\includegraphics[width=\textwidth]{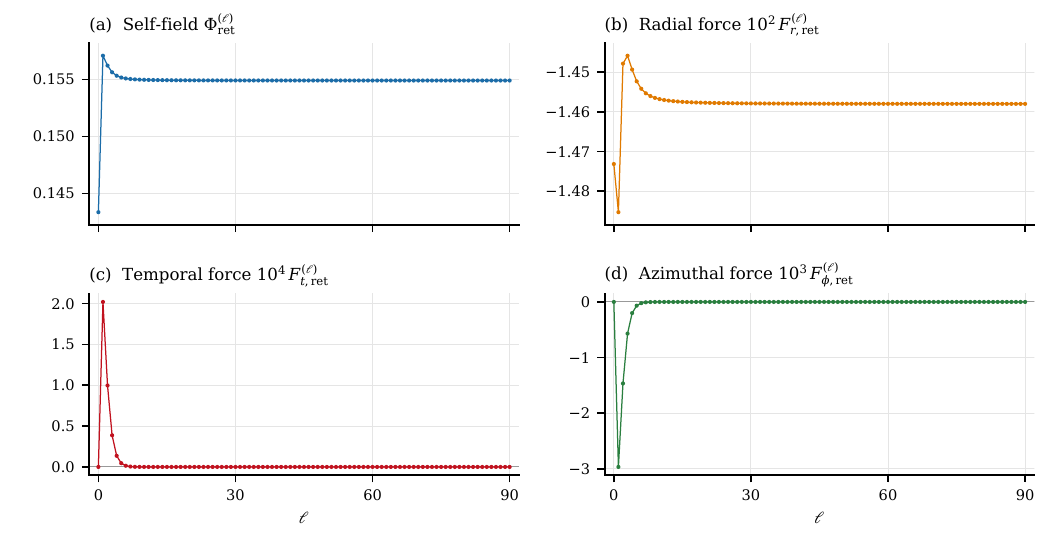}
\caption{Retarded multipoles on the circular orbit at $r=6M$ before
regularization. (a) Self-field, (b) radial force, (c) temporal force,
and (d) azimuthal force. The force multipoles include the averaged
coincidence terms of Eq.~\eqref{eq:retarded-force-average}.
The dissipative components in (c) and
(d) fall off exponentially with $\ell$ and can be summed directly.
The conservative components in (a) and (b) approach nonzero constants,
so their sums diverge linearly. This is the coincidence singularity of
the retarded field as it appears mode by mode.}
\label{fig:retarded-mode-integrals}
\end{figure*}

We evaluate the finite history integral in Eq.~\eqref{eq:Iell} by
adaptive Gauss--Legendre quadrature. For each $\ell$, we split the source
worldline wherever it crosses an element boundary of $g_\ell$,
$\partial_u g_\ell$, or $\partial_v g_\ell$. Between successive crossings,
each field is represented by a single polynomial in $u'$ and $v'$.

Even within one element the angular factor $P_\ell(\cos\chi)$ can
oscillate rapidly. At fixed $\ell$ and field event, we estimate one
cycle for every $2\pi$ change in $(\ell+\tfrac12)\chi$ along the source
worldline. We divide each interval into equal subintervals so that
the estimated phase change averages at most $4$ radians per subinterval. We choose this limit
empirically to balance the cost of using more subintervals against
the cost of repeating the quadrature with more nodes on longer ones.

On each subinterval we independently choose the number $n$ of
Gauss--Legendre nodes in lookback time $s$. All four observables
share these nodes. At fixed $\ell$, let $p_{\max}$ be
the largest polynomial degree in either null direction among all
spectral elements of the three fields.
For $\ell\le5$, the phase varies slowly and gives few subdivisions,
so we start with $p_{\max}+4$ Gauss--Legendre nodes per subinterval.
For $\ell>5$ we start with half as many nodes, rounded to the nearest
integer. On the short interval
adjacent to coincidence we start with $32$ nodes for all $\ell$.

For each mode and observable, let $I(s)$ denote the integrand in
Eq.~\eqref{eq:Iell}. We use the same absolute tolerance on every subinterval,
\[
  10^{-12}\int_0^{s_k} |I(s)|\,\dd s,
\]
where we evaluate the integral with the starting nodes and weights.
Taking the absolute value before integrating prevents cancellations
between positive and negative contributions from making the tolerance
too small. We choose the factor $10^{-12}$ to keep the quadrature error
small compared with the error in the stored fields.

On a subinterval with $n$ quadrature nodes, we expand the sampled
integrand in Legendre polynomials through degree $n-1$. We estimate
the quadrature error by
multiplying the subinterval length by the sum of the magnitudes of the last
three coefficients. If the estimate exceeds the tolerance for any of
the four observables, we use the coefficient decay to choose a larger
$n$ and repeat the test on that subinterval. Deep in the history, where
$I(s)$ is small, a subinterval can meet the tolerance even if its relative
error is large.

The three fields can have different depths
(Sec.~\ref{sec:domain-size}). For modes with a resolvable late-time tail,
we integrate each observable up to the first time $s_k$ at which
the worldline leaves the square of any field it requires.
By Eq.~\eqref{eq:integrands}, $\Phi$ and $F_\phi$ require only
$g_\ell$, $F_t$ requires both field-point derivatives, and $F_r$
requires all three fields. From $s_k$ onward we use the model of
Sec.~\ref{sec:tail}, so the tail contribution in
Eq.~\eqref{eq:corrected} is
\begin{equation}
I^{(\ell)}_{k,\mathrm{tail}}=\int_{s_k}^\infty
\frac{2\ell+1}{r\,r'(s)\,\dot t'(s)}
f^{(\ell)}_{k,\mathrm{tail}}(s)\,\dd s,
\label{eq:tail-mode-integral}
\end{equation}
where $f^{(\ell)}_{k,\mathrm{tail}}$ are the self-field and force kernels of
Eq.~\eqref{eq:integrands} evaluated on $g_\ell^{\rm tail}$ and its
derivatives, Eq.~\eqref{eq:tail-null-derivatives}.
Appendix~\ref{app:tail-integration} evaluates this integral to infinite
lookback without truncation. For modes with an unresolved late-time
tail, we multiply each integrand by a weight that decreases smoothly
from one to zero over the final $40M$ of the history common to the
three fields.

For the retarded force multipoles in
Fig.~\ref{fig:retarded-mode-integrals} we use the full expression
$\widehat I^{(\ell)}_a+E^{(\ell)}_a$ [Eq.~\eqref{eq:retarded-force-average}].
On this circular orbit at $r=6M$, $w=0$, so only the temporal
component receives a coincidence contribution,
$E^{(\ell)}_t=(2\ell+1)/(2r^2\dot t)$.
The dissipative components $F_t$ and
$F_\phi$ give the rates of energy and angular momentum loss to the
horizon and to infinity. Their modes decay exponentially with $\ell$,
so both sums converge. The self-field and radial-force modes approach
nonzero constants at large $\ell$, so their partial sums grow linearly.
We regularize these sums in Sec.~\ref{sec:regularization}.

\subsection{Validation of the retarded modes}
\label{sec:retarded-validation}

\begin{figure}[t]
\includegraphics[width=\columnwidth]{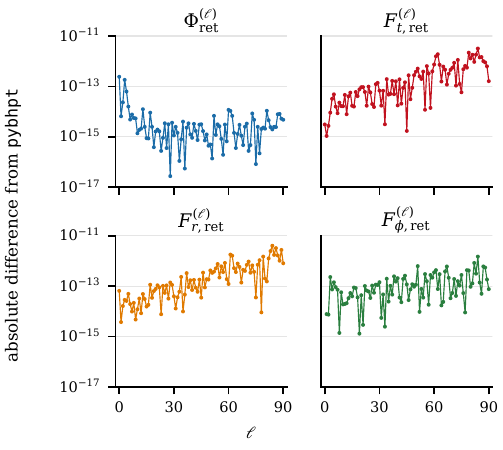}
\caption{Absolute differences between the Green-function and frequency-domain
retarded multipoles on the circular orbit at $r=6M$.
Each point compares one $\ell$ mode before regularization. For the
temporal force we add the coincidence term $E^{(\ell)}_t$ to the history
integral [Eq.~\eqref{eq:endpoint-terms}]. The averaged radial and
azimuthal coincidence terms vanish on this orbit.}
\label{fig:retarded-mode-comparison}
\end{figure}

On a circular orbit the retarded field has helical symmetry,
$(\partial_t+\Omega\partial_\phi)\Phi=0$, where $\Omega=(M/r^3)^{1/2}$.
Each angular mode has the same symmetry, so the temporal and azimuthal
force multipoles satisfy
\begin{equation}
F^{(\ell)}_{t,\mathrm{ret}}+\Omega F^{(\ell)}_{\phi,\mathrm{ret}}=0.
\label{eq:modal-circular-balance}
\end{equation}
This relation gives the ratio $\Omega$ of the energy and angular
momentum loss rates mode by mode. It also checks the field-point
derivatives. We compute $F^{(\ell)}_{t,\mathrm{ret}}$ from $\partial_u g_\ell$,
$\partial_v g_\ell$, and the coincidence term in Eq.~\eqref{eq:endpoint-terms},
and $F^{(\ell)}_{\phi,\mathrm{ret}}$ from $g_\ell$ and $\partial_\phi P_\ell(\cos\chi)$.
On the circular orbit at $r=6M$, these two calculations give the
balance required by helical symmetry for every mode tested, within
numerical error.

As an additional check, we compare all four retarded multipoles with an independent
frequency-domain calculation on the same orbit. For each $(\ell,m)$ we match
the ingoing and outgoing scalar radial solutions at the particle at frequency
$m\Omega$, using
\texttt{pybhpt}~\cite{NasipakPybhpt,Nasipak:2019hxh,Nasipak:2022xjh}
for $m\ne0$ and the
static Legendre solutions for $m=0$.
We average the two radial limits in both calculations
[Eq.~\eqref{eq:retarded-force-average}]. The two calculations agree
close to the double-precision limit for the self-field and all three
force components (Fig.~\ref{fig:retarded-mode-comparison}).
Table~\ref{tab:tail-stop-depths} gives differences
for modes with resolvable tails at radii out to $60M$.

\subsection{Dissipative self-force}
\label{sec:dissipative}

The orbit-averaged rates of energy and angular momentum loss determine
the adiabatic inspiral~\cite{Mino:2003yg,Drasco:2005is,Hinderer:2008dm}. We obtain
these rates from the dissipative self-force, defined as half the
difference between the retarded and advanced forces. The two fields
have the same singular part, so their difference is smooth on the
worldline. We can therefore sum the dissipative modes without
regularization. On bound geodesics, orbital symmetry allows us to
compute these modes from the retarded field alone.

On a circular orbit, $F_t$ and $F_\phi$ are purely dissipative and the
dissipative radial force vanishes. At $r=6M$, summing the retarded modes
of $F_t$ and $F_\phi$ through $\ell=19$ gives the energy and angular
momentum loss rates to a relative accuracy of $10^{-9}$
(Table~\ref{tab:circular-dissipative-cost}).

On an eccentric geodesic, reversing $t$ and $\phi$ about periastron
interchanges the retarded and advanced fields and pairs the ingoing and
outgoing crossings of each
radius~\cite{Hinderer:2008dm,Barack:2010tm}. Under this transformation, the $t$
and $\phi$ components of the force change sign, while the radial
component retains its sign. The dissipative parts of $F_t$ and $F_\phi$
are therefore the averages of their retarded values at the two
crossings. At the outgoing crossing, the dissipative part of $F_r$ is
half the difference between the outgoing and ingoing retarded values.
At the ingoing crossing it has the same magnitude and opposite sign.

On the eccentric orbit $(p,e)=(7.2,0.5)$ of Ref.~\cite{Haas:2007kz}, we
again sum through $\ell=19$.
At $r=6M$, the dissipative parts of $F_t$ and $F_\phi$ agree with the
frequency-domain values to within $10^{-8}$ in relative terms.

\section{Regularization}
\label{sec:regularization}

We regularize the self-force in two ways. In Sec.~\ref{sec:mode-sum}
we regularize the retarded force multipoles after integrating along
the worldline, as in frequency-domain
calculations~\cite{Detweiler:2002gi,Warburton:2011hp}. The
regularization parameters depend on the motion of the charge.
In Sec.~\ref{sec:hadamard-background} we regularize the coincidence
singularity of the Green function itself before integrating.

For a scalar charge on a Schwarzschild geodesic, Quinn's
prescription expresses the self-force as a tail integral over the
entire past worldline up to, but excluding, coincidence~\cite{Quinn:2000wa}.
Barack and Ori~\cite{Barack:1999wf,Barack:2002mha} derived the mode-sum
formula from this integral. We show below that regularizing the
Green function leaves the same integral unchanged
[Eq.~\eqref{eq:nondirect-history}].

In Sec.~\ref{sec:validation} we compare the self-field and self-force
obtained by summing the modes of the regularized Green function
with independent mode-sum results. This comparison tests our
numerical summation, in particular for the conservative self-force,
which shifts the orbital frequencies and contributes to the inspiral
phase at the next order in the mass ratio.

\subsection{Regularization after integration}
\label{sec:mode-sum}

Recall that we defined $F^{(\ell)}_{a,\mathrm{ret}\pm}$ in
Eq.~\eqref{eq:retarded-force-limits} as the two radial limits of
the retarded force multipole. We evaluate the coincidence term in
Eq.~\eqref{eq:force-mode-endpoint} where the source worldline meets
the $u'=u$ ray for the $+$ limit and the $v'=v$ ray for the $-$ limit.

Subtracting the Detweiler--Whiting singular field from the retarded
field leaves a regular field that is smooth on the
worldline~\cite{Detweiler:2002mi}. In mode-sum regularization we perform
this subtraction on the force multipoles before summing over $\ell$.
Denoting the modes of the singular field gradient by
$F^{(\ell)}_{a,\mathrm{S}\pm}$, we have~\cite{Linz:2014pka}
\begin{equation*}
F_a=\sum_{\ell=0}^{\infty}
\left[F^{(\ell)}_{a,\mathrm{ret}\pm}-F^{(\ell)}_{a,\mathrm{S}\pm}\right].
\end{equation*}
Either radial limit gives the same self-force provided we take
both modes from the same side of the worldline.

In practice we need only the leading terms in the large-$\ell$
expansion of the singular modes. With $L=\ell+1/2$, this expansion
is~\cite{Barack:2002mha,Barack:2001gx,Haas:2006ne,Heffernan:2012su}
\begin{equation}
F^{(\ell)}_{a,\mathrm{S}\pm}
=\pm A_a L+B_a+\frac{C_a}{L}+O(L^{-2}),
\label{eq:mode-sum-parameters}
\end{equation}
where the regularization parameters $A_a$, $B_a$, and $C_a$ depend
on the particle's position and velocity. The retarded multipoles
share these leading terms because the regular field is smooth.
For a scalar charge on a Schwarzschild geodesic, $C_a=0$ and the
$O(L^{-2})$ remainder sums to zero over all $\ell$~\cite{Barack:2002mha}.
Subtracting the displayed terms therefore gives the same
self-force~\cite{Barack:1999wf,Barack:2002mha},
\begin{equation}
F_a=\sum_{\ell=0}^{\infty}
\left[F^{(\ell)}_{a,\mathrm{ret}\pm}\mp A_a L-B_a-\frac{C_a}{L}\right].
\label{eq:mode-sum}
\end{equation}
Averaging the two limits as in Eq.~\eqref{eq:retarded-force-average}
cancels the $\pm A_a L$ term, so we need only subtract $B_a$.
For the self-field we subtract the single parameter $B_\Phi$. In both
cases the regularized modes fall as $L^{-2}$. Higher-order
regularization parameters accelerate convergence by subtracting terms
proportional to $[(2\ell-1)(2\ell+3)]^{-1}$ and its higher-order
counterparts. Each of these terms sums to zero over all $\ell$~\cite{Detweiler:2002gi,Heffernan:2012su}.

On a circular orbit the self-field modes approach $B_\Phi$ and the
radial-force modes approach $B_r$ [Fig.~\ref{fig:retarded-mode-integrals}(a,b)].
The regularization parameters for $F_t$ and $F_\phi$ vanish on this
orbit, which is why we could sum those modes directly.

Both the history integral and the frequency-domain calculation can use the same
regularization parameters if we regularize after integrating. At a given $\lmax$, the difference
between their regularized partial sums is therefore the sum of the
differences between the retarded modes. On the circular orbit at $r=6M$, the close agreement between
individual modes in Fig.~\ref{fig:retarded-mode-comparison} persists
after summation for all four observables.

We can also compute retarded modes when the motion is nongeodesic or
aperiodic by integrating the stored Green function along the worldline.
For a scalar charge on an arbitrary planar trajectory in Schwarzschild
spacetime, Heffernan et al.~\cite{Heffernan:2017cad} give the
regularization parameters for accelerated motion. Combining those
parameters with the retarded multipoles gives the self-force through
Eq.~\eqref{eq:mode-sum}.

\subsection{Regularization before integration}
\label{sec:hadamard-background}

At a given field point we can subtract the same singular term from
$\Gret$ for different source worldlines because the background
geometry determines its local singularity.

\paragraph*{The coincidence singularity.}
Let $x=z(\tau)$ be the field point on the worldline. In a causally convex normal
neighborhood of $x$, the retarded Green function has the Hadamard
form~\cite{Hadamard1923,DeWitt:1960fc,Poisson:2011nh}
\begin{equation}
\Gret(x,x')=\theta(\Delta t)
\left[U\delta(\sigma)+V\theta(-\sigma)\right].
\label{eq:hadamard}
\end{equation}
Here $\sigma$ is half the signed squared geodesic distance between
$x$ and $x'$. The biscalars $U(x,x')$ and $V(x,x')$ are smooth,
with $U(x,x)=1$.
The first term, called the direct part, is supported on the past
light cone of $x$. Inside the cone only the Hadamard tail $V$
contributes. This local tail includes arbitrarily short lookbacks.

The light-cone delta function defines a distribution in spacetime.
In local inertial coordinates centered on $x$, let $R$ be the
spatial distance from the origin and $T'$ the source time.
To leading order $\sigma=(R^2-T'^2)/2$, so integrating the
delta function over $T'<0$ gives a factor $1/R$. The spatial
volume element supplies a factor $R^2\dd R\,\dd\Omega$, so the
integral is finite at the vertex. This volume factor is absent
when we integrate along the worldline.

On a geodesic,
$\sigma(z(\tau),z(\tau'))=-(\tau-\tau')^2/2$ for nearby events, so
$\sigma$ has a double zero at $\tau'=\tau$. This singularity is
not integrable along the worldline~\cite{Poisson:2011nh}.

For a unit charge on a geodesic in Schwarzschild spacetime with no
incident field, Quinn's prescription excludes coincidence from the
history integrals for the regular field and self-force~\cite{Quinn:2000wa}.
We write $F_k(\tau)=F_k[\Gret](\tau)$, where
\begin{equation}
F_k[G](\tau)=\lim_{\epsilon\to0^+}
\int_{-\infty}^{\tau-\epsilon}
\mathcal D_k G\bigl(z(\tau),z(\tau')\bigr)\,\dd\tau'.
\label{eq:observables}
\end{equation}
Here $\mathcal D_\Phi$ is the identity and $\mathcal D_a=\nabla_a$
for $a\in\{t,r,\phi\}$. We differentiate $G(x,x')$ with respect to $x$
at fixed $x'$ before evaluating on the worldline. The Green function
$G$ must be defined in a neighborhood of the entire integration path.

Consider first the upper limit of Eq.~\eqref{eq:observables} for
$G=\Gret$. For every $\epsilon>0$, the integral stops short of
coincidence. Since the worldline is timelike, all sufficiently
nearby source events with $\tau'<\tau$ lie strictly inside the
past light cone of $x$. The direct part therefore contributes
nothing on this segment, and Eq.~\eqref{eq:hadamard} gives
$\mathcal D_k\Gret=\mathcal D_k V$. Since $V$ is smooth, the
integral over this segment has a finite limit as $\epsilon\to0^+$.

Farther into the past, returning wavefronts cross the worldline
at interior points of the integration interval. We include these
contributions in the distributional
sense~\cite{Casals:2009zh,Dolan:2011fh,Harte:2012uw,Casals:2012px,Casals:2016qyj}.

At the lower limit, $\tau'\to-\infty$ and the lookback time
$s=t-t'\to\infty$. For each fixed $\ell$ the late-time decay in
Sec.~\ref{sec:tail} ensures convergence. For the full Green function
we group the distant history into smooth pulses. On the bound orbits
considered here, the pulses from $n$ periods ago contribute
$O(n^{-3})$ to each observable (Appendix~\ref{app:gaussian-summation}),
so their sum converges.

\paragraph*{The order of integration and summation.}
Let $G^{\rm ret}_{\lmax}$ denote the angular sum in
Eq.~\eqref{eq:ansatz} truncated at $\ell=\lmax$. At fixed $\lmax$
we can integrate this finite sum one mode at a time. We would like
to take $\epsilon\to0^+$ in each integral and then let
$\lmax\to\infty$, but this order of limits fails to converge. 

\begin{figure}[!t]
\includegraphics[width=\columnwidth]{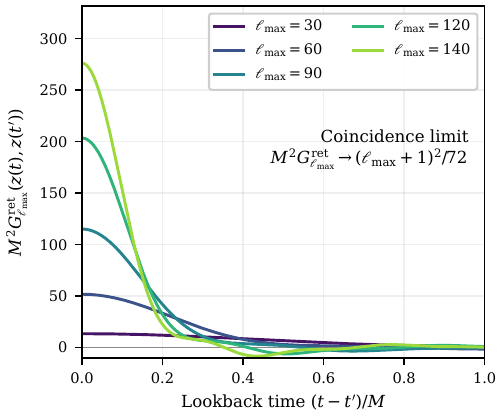}
\caption{Retarded Green function along the circular orbit at $r=r'=6M$
for several angular cutoffs $\lmax$. The peak at zero lookback comes
from the Hadamard direct term $U\delta(\sigma)$. Its height is
$(\lmax+1)^2/(72M^2)$ and its width scales as $M/(\lmax+1)$.}
\label{fig:unfiltered-circular-cuts}
\end{figure}

Angular projection samples all angles at fixed times and radii.
For nearby events this includes
the angle at which the past light cone intersects the source sphere,
even though the particle lies inside the cone. At finite $\lmax$
the direct part therefore contributes a narrow peak that extends
into the integration interval as $\epsilon\to0^+$~\cite{Anderson:2005gb,Wardell:2014kea}.
Since $g_\ell\to1/2$ and
$P_\ell(\cos\chi)\to1$ as $x'=z(\tau')$ approaches $x$, the peak
has height
\begin{equation}
\lim_{\tau'\to\tau^-}G^{\rm ret}_{\lmax}(x,x')
=\frac{1}{2r^2}\sum_{\ell=0}^{\lmax}(2\ell+1)
=\frac{(\lmax+1)^2}{2r^2}.
\label{eq:coincidence-peak}
\end{equation}
Figure~\ref{fig:unfiltered-circular-cuts} shows this peak on the
circular orbit at $r=6M$. Its width decreases as $1/(\lmax+1)$, so
its area grows linearly with $\lmax$. We see this growth directly in
the integrated modes of Fig.~\ref{fig:retarded-mode-integrals}.
Both the self-field modes and the averaged radial-force modes approach
nonzero constants, so their partial sums diverge linearly.

\paragraph*{Regularizing the Green function.}
To remove the peak before integration, we subtract a bidistribution
$\mathcal H_W(x,x')$ from $\Gret(x,x')$. We require it to agree
with the Hadamard direct part near coincidence and to give
$F_k[\mathcal H_W]=0$ for all four observables. Matching the
singularity removes the light-cone delta function near coincidence.
These conditions leave us free to choose $\mathcal H_W$ away from
coincidence.

Following Refs.~\cite{Casals:2019heg,OToole:2020ejc}, we use the first
branch of the past light cone, up to the first caustic. Let
$\mathcal N(x)$ denote the domain of the single-branch Hadamard
form specified in Eq.~\eqref{eq:direct-normal-domain}. We define
the regularization bidistribution by
\begin{equation}
\mathcal H_W(x,x')=
\begin{cases}
\theta(\Delta t)U\delta(\sigma)W,
    & x'\in\mathcal N(x),\\
0,  & \text{otherwise}.
\end{cases}
\label{eq:windowed-direct-definition}
\end{equation}
The window $W(x,x')$ multiplies the direct term before subtraction
and equals one near coincidence. In
Secs.~\ref{sec:direct-conformal}--\ref{sec:direct-support-quadrature}
we use the full first branch, $W=\mathbf 1_{\mathcal N(x)}$.
In Sec.~\ref{sec:windowed-summation} we taper the window smoothly
to zero before the caustic and show how this affects the individual
modes and the convergence of their sum.

The freedom to vary $W$  follows from
causality. The first branch lies on the boundary of the causal
past of $x$, while every earlier point on the timelike worldline
lies in its interior. Differentiating $\mathcal H_W$ with respect
to $x$ does not enlarge its support. Thus for every $\epsilon>0$
both $\mathcal H_W$ and its field-point derivatives vanish along
the integration path. By linearity,
\begin{equation}
F_k[\Gret-\mathcal H_W]=F_k[\Gret].
\label{eq:nondirect-history}
\end{equation}

Let $\mathcal H$ denote the regularization
bidistribution with unit weight on the first branch. Following
Ref.~\cite{Casals:2019heg}, we define the regularized Green function by
\begin{equation}
G^{\rm reg}=\Gret-\mathcal H.
\label{eq:nondirect}
\end{equation}
Here regularization removes the coincidence singularity of the
two-point function. Singularities associated with later null arrivals
remain in $G^{\rm reg}$.
We call the angular modes $g_\ell^{\rm d}$ of $\mathcal H$ the
direct modes. With the normalization of Eq.~\eqref{eq:ansatz},
the modes of $G^{\rm reg}$ are
$\greg_\ell=g_\ell-g_\ell^{\rm d}$.

\begin{figure*}[!t]
\includegraphics[width=\textwidth]{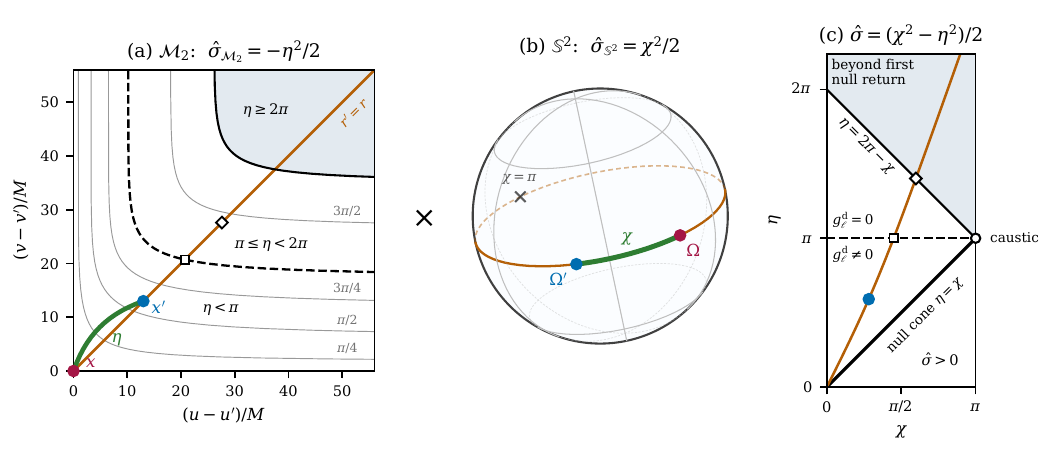}
\caption{Geodesic separation in the two factors of the conformal geometry
$\Mtwo\times\mathbb S^2$, for a field event $x$ on the circular orbit at
$r=6M$ and a source event $x'=z(\tau')$ on the same history.
(a)~The $\Mtwo$ factor. The green curve is the timelike geodesic
of length $\eta$ joining the projections of $x$ and $x'$ onto $\Mtwo$. Gray curves are level sets of $\eta$ obtained by
integrating the geodesic Eqs.~\eqref{eq:direct-geodesic-equations}.
(b)~The $\mathbb S^2$ factor, where $\chi$ is the great-circle arc from
$\Omega$ to $\Omega'$,  along the orbital plane (orange). The cross marks
the antipode $\chi=\pi$. The conformal world function is the sum of the two
factors' world functions, $\hat\sigma=(-\eta^2+\chi^2)/2$.
(c)~The orbit history in the $(\chi,\eta)$ plane. The direct term is supported on
the null cone $\eta=\chi$ (thick line), which ends at the antipodal caustic
$(\pi,\pi)$. The domain of the single-branch Hadamard representation,
Eq.~\eqref{eq:direct-normal-domain}~\cite{Casals:2019heg}, lies below the first
complementary null arrival, $\eta=2\pi-\chi$. As $\chi$ decreases from $\pi$
to $0$, this boundary sweeps the band
$\pi\le\eta<2\pi$ of (a). Shading marks
pairs at or beyond arrival of this second geodesic. In (a) these are the pairs with
$\eta\ge2\pi$, for which the arrival has occurred at every $\chi$.
The angular coefficients $g_\ell^{\rm d}$ of $\mathcal H$ can be
nonzero below the dashed line $\eta=\pi$ and
vanish above it [Eq.~\eqref{eq:gdirect}].
Along the circular history (orange, the diagonal $r'=r$ in (a)) the square marks
the crossing of $\eta=\pi$ at $t-t'=20.721M$ and the diamond the first
returning-null intersection, $\eta+\chi=2\pi$, at $t-t'=27.62M$.
}
\label{fig:conformal-product-geometry}
\end{figure*}

The conformal construction of Ref.~\cite{Casals:2019heg} expresses
every direct mode in terms of a geodesic distance and a van Vleck
amplitude. At a fixed field event we
compute these quantities and their field-point derivatives by solving
the geodesic and Jacobi equations
(Secs.~\ref{sec:direct-geodesic-map} and~\ref{sec:direct-transport}).
This avoids finite differencing between field events~\cite{OToole:2020ejc}.
We store the smooth geometric data spectrally
(Sec.~\ref{sec:direct-spectral-construction}). From this representation
we can evaluate any direct mode and its derivatives at the quadrature
points of any source worldline within the computed domain
(Sec.~\ref{sec:direct-spectral-evaluation}). Near coincidence this
representation is ill conditioned, and we replace it there by a local
expansion of the same quantities
(Sec.~\ref{sec:direct-coincidence-handoff}). The end of direct support
and its quadrature are described in
Sec.~\ref{sec:direct-support-quadrature}.

\subsection{Angular modes of the regularization bidistribution}
\label{sec:direct-conformal}

We expand $\mathcal H$ in angular modes with the same normalization
as in Eq.~\eqref{eq:ansatz},
\begin{align}
rr'\mathcal H(x,x')={}&\sum_{\ell=0}^{\infty}(2\ell+1)\,
P_\ell(\cos\chi)\,g_\ell^{\rm d}(u,v;u',v')
\nonumber\\
&\times\theta(u-u')\,\theta(v-v')\,.
\label{eq:direct-angular-expansion}
\end{align}
By Legendre orthogonality, we obtain $g_\ell^{\rm d}$ by integrating
$rr'\mathcal H$ against $\tfrac12 P_\ell(\cos\chi)\sin\chi\,\dd\chi$
from $\chi=0$ to $\chi=\pi$.

To evaluate this integral, we need the dependence of the direct
term on $\chi$. We write each event as $x=(X,\Omega)$, where
$X=(t,\rstar)$ lies in the two-dimensional manifold $\Mtwo$ and
$\Omega=(\theta,\phi)$ lies on the unit sphere $\mathbb S^2$.
The angular dependence becomes explicit when we rescale the
Schwarzschild metric to obtain the product metric~\cite{Casals:2015oaa,Casals:2019heg}
\begin{equation}
  \dd\hat s^2=r^{-2}\dd s^2=\dd s^2_{\Mtwo}+\dd\Omega^2.
  \label{eq:conformal-metric}
\end{equation}
We use hats to denote quantities associated with the conformal
metric~\eqref{eq:conformal-metric}. On the first branch of the
light cone, the Hadamard direct term transforms as
\begin{equation}
U\delta(\sigma)=\frac{1}{rr'}\hat U\delta(\hat\sigma),
\label{eq:direct-conformal-distribution}
\end{equation}
where $U=\Delta^{1/2}$ and $\hat U=\hat\Delta^{1/2}$ are the
square roots of the respective van Vleck determinants~\cite{Visser:1992pz,Poisson:2011nh}.
The product structure of the conformal metric allows us to
compute the geodesic focusing in each factor separately,
\begin{equation}
  \hat\Delta=\hat\Delta_{\Mtwo}\,\hat\Delta_{\mathbb S^2}.
  \label{eq:direct-vanvleck-product}
\end{equation}

For $X'$ in the timelike past of $X$, let $\eta$ be the proper time
along the geodesic joining them in $\Mtwo$. On $\mathbb S^2$,
$\chi\in[0,\pi]$ is the length of the shortest great-circle arc
from $\Omega$ to $\Omega'$ [Fig.~\ref{fig:conformal-product-geometry}(a)
and (b)]. The product metric gives
\begin{equation}
  \hat\sigma(x,x')=\tfrac12(\chi^2-\eta^2).
  \label{eq:7}
\end{equation}

To compute $\hat\Delta_{\mathbb S^2}$, we fix $\Omega$ and use
$\chi$ and the initial direction $\varphi$ of the great circle
as geodesic polar coordinates for $\Omega'$. The unit-sphere metric is
$\dd\Omega^2=\dd\chi^2+\sin^2\chi\,\dd\varphi^2$.
At distance $\chi$, neighboring great circles have transverse separation
$\sin\chi\,\dd\varphi$, compared with $\chi\,\dd\varphi$ in flat space.
The ratio of flat to spherical spreading therefore gives
\begin{equation}
\hat\Delta_{\mathbb S^2}=\frac{\chi}{\sin\chi}.
\end{equation}

We now project the direct part of the Green function onto
$P_\ell(\cos\chi)$ to obtain the coefficient $g_\ell^{\rm d}$ in
Eq.~\eqref{eq:direct-angular-expansion}.  Noting that 
$\eta$ and $\dvv$ are independent of $\chi$, the projection gives
\begin{equation}
\begin{aligned}
g_\ell^{\rm d}={}&\frac{1}{2}\dvv
\int_0^\pi P_\ell(\cos\chi)
\left(\frac{\chi}{\sin\chi}\right)^{1/2}\\
&\times\delta\!\left(\frac{\chi^2-\eta^2}{2}\right)
\sin\chi\,\dd\chi.
\end{aligned}
\label{eq:direct-angular-projection}
\end{equation}
For $\eta>0$ the argument of the delta function has two simple roots,
\begin{equation}
\delta\!\left(\frac{\chi^2-\eta^2}{2}\right)
=\frac{\delta(\chi-\eta)+\delta(\chi+\eta)}{\eta}.
\label{eq:direct-angular-delta-roots}
\end{equation}
Since $\chi$ is the length of the shorter arc, $0\leq\chi\leq\pi$.
The negative root lies outside this interval. The positive root
$\chi=\eta$ reaches the upper limit at the first caustic,
$\eta=\pi$, so the direct mode has support only up to this caustic.

At $\chi=\eta$ the three factors in the projection combine to give
\begin{equation}
\underbrace{\left(\frac{\eta}{\sin\eta}\right)^{1/2}}_{\text{spherical focusing}}
\underbrace{\sin\eta}_{\text{angular measure}}
\underbrace{\frac{1}{\eta}}_{\substack{\text{delta-function}\\\text{Jacobian}}}
=\left(\frac{\sin\eta}{\eta}\right)^{1/2}.
\label{eq:direct-projected-amplitude}
\end{equation}
We thus obtain the direct mode~\cite{Casals:2019heg}
\begin{equation}
g^{\rm d}_{\ell}=\frac{1}{2}\,\theta(\pi-\eta)\,
\dvv\,P_{\ell}(\cos\eta)
\left(\frac{\sin\eta}{\eta}\right)^{1/2}.
\label{eq:gdirect}
\end{equation}

The single-branch Hadamard form extends to the arrival
of the ray traveling the longer arc of length $2\pi-\chi$. For
timelike-separated $X$ and $X'$, its domain is~\cite{Casals:2019heg}
\begin{equation}
\mathcal N(x)=\left\{x' : \chi<\pi,\quad \eta<2\pi-\chi\right\}.
\label{eq:direct-normal-domain}
\end{equation}
Figure~\ref{fig:conformal-product-geometry}(c) shows both boundaries.

Equation~\eqref{eq:gdirect} shows that $\eta$ and $\dvv$ are the
only quantities we need from $\Mtwo$ to evaluate every direct mode.
At $X$, let $e_t$ and $e_{\rstar}$ be the unit vectors along
$\partial_t$ and $\partial_{\rstar}$, respectively, normalized with
the $\Mtwo$ metric. We use hyperbolic coordinates $(\eta,\psi)$
for past-directed timelike vectors in the tangent plane at $X$.
Here $\eta$ is the proper time along the geodesic and $\psi$ is
the signed rapidity of its initial tangent relative to $-e_t$. The
exponential map gives the source event
\begin{equation}
X'=\exp_X\!\left[\eta\left(-\cosh\psi\,e_t
                         +\sinh\psi\,e_{\rstar}\right)\right].
\label{eq:direct-exponential-map}
\end{equation}
Thus $\psi=0$ gives the past-directed static tangent, and
$\psi>0$ gives an initially outward geodesic. Both $\eta(X,X')$
and $\psi(X,X')$ depend on the two endpoints. With $X$ fixed,
they serve as coordinates for $X'$ in the timelike past of $X$.

In these coordinates the $\Mtwo$ metric is
\begin{equation}
\dd s_{\Mtwo}^2=-\dd\eta^2+J(\eta,\psi)^2\dd\psi^2.
\label{eq:direct-geodesic-polar-metric}
\end{equation}
At fixed $\eta$, geodesics whose initial rapidities differ by $\dd\psi$
have transverse separation $J(\eta,\psi)\,\dd\psi$, compared with
$\eta\,\dd\psi$ in flat spacetime. As on the sphere, the ratio of
flat to curved spreading gives
\begin{equation}
 \hat\Delta_{\Mtwo}=\frac{\eta}{J(\eta,\psi)}.
  \label{DeltaFromJ}
\end{equation}
We compute the Jacobi scalar $J$ by integrating the geodesic
deviation equation along each ray (Sec.~\ref{sec:direct-transport}).
When taking field-point derivatives of $\eta$ and $\dvv$, we vary
$X$ at fixed $X'=(t',\rstar')$, so both the geodesic length and
the initial rapidity can change.

\subsection{Computing the direct mode data}
\label{sec:direct-spectral-construction}

In this section we explain how we compute the quantities
$\eta(X,X')$ and $\hat\Delta_{\mathcal{M}_{2}}(X,X')$ that enter into the direct
modes~\eqref{eq:gdirect} from two points $X=(t,\rstar)$,
$X'=(t',\rstar')$ in the manifold $\Mtwo$, as well as their
derivatives that are needed to compute the
integrands~\eqref{eq:integrands} of the self-force integral.
Reference~\cite{Casals:2015oaa} showed that the world function is
defined globally on $\Mtwo$ and computed it and the van Vleck
determinant numerically.

\begin{figure*}[t]
\includegraphics[width=\textwidth]{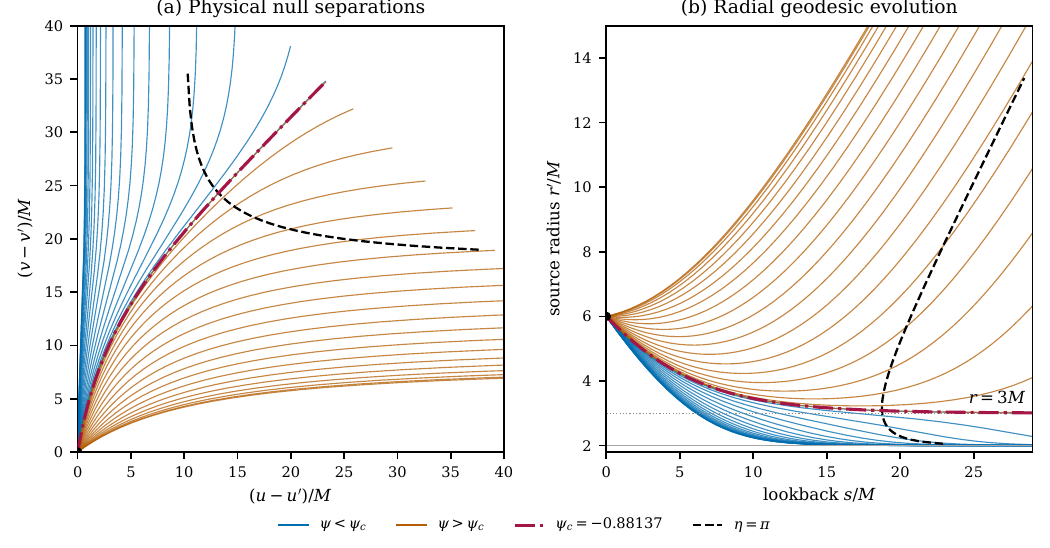}
\caption{Timelike $\Mtwo$ geodesics launched at $r=6M$, shown in
(a) physical null separations and (b) source radius versus lookback.
We sample the rapidity $\psi$ at 20 Legendre--Gauss--Lobatto nodes
in each of the intervals $[-2,\psi_c-10^{-4}]$ and
$[\psi_c+10^{-4},0.15]$. Geodesics with $\psi<\psi_c$ (blue) approach the
horizon. Those with $\psi>\psi_c$ (orange) either turn outward or launch outward.
The critical geodesic (red dash-dotted) approaches $r=3M$ (gray dotted line in (b)).
The black dashed curve marks the affine  distance  $\eta=\pi$ which is the support boundary of the retarded Green function's first-branch Hadamard direct part, Eq.~\eqref{eq:gdirect}. 
}
\label{fig:geodesic-separatrix}
\end{figure*}

In Sec.~\ref{sec:direct-geodesic-map} we integrate timelike
geodesics from a fixed field event $X$ in $\Mtwo$
(Fig.~\ref{fig:geodesic-separatrix}). Varying the proper time
$\eta$ and initial rapidity $\psi$ gives the endpoint map
\begin{equation}
(\eta,\psi)\longmapsto X'=(t',\rstar').
\label{eq:direct-geodesic-coordinate-map}
\end{equation}
At each worldline quadrature point we know the source event $X'$.
We invert this map to find the initial rapidity $\psi$ and conformal
proper time $\eta$ of the geodesic connecting $X$ to $X'$.

Section~\ref{sec:direct-distance-fields} gives the field-point
derivatives of $\eta$ in terms of the initial rapidity.
Section~\ref{sec:direct-transport} integrates the Jacobi system along
the same geodesics to compute $\dvv$ and its derivatives.

\subsubsection{The endpoint map and its interpolation mesh}
\label{sec:direct-geodesic-map}

\begin{figure*}[t]
\includegraphics[width=\textwidth]{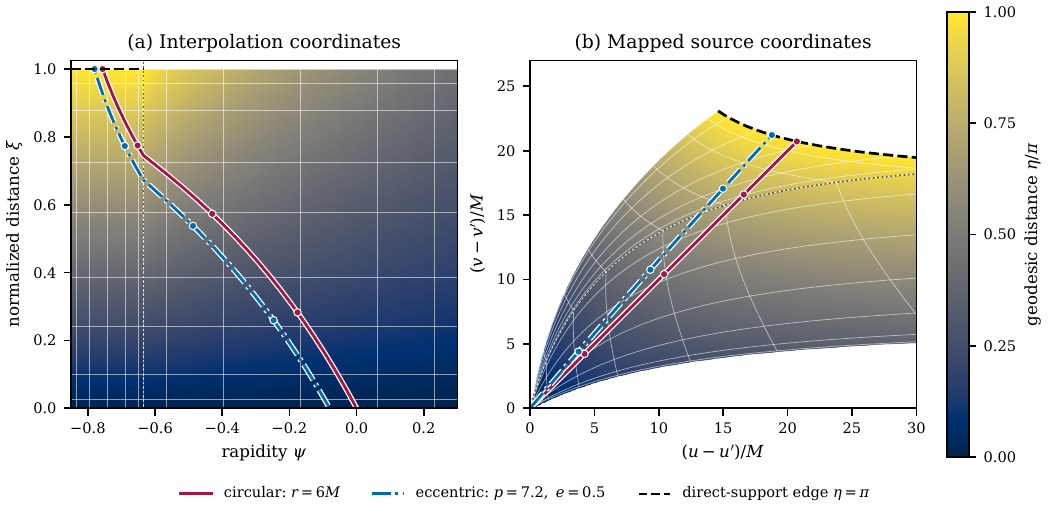}
\caption{The endpoint map $\mathcal E_{X,h}$ at $r=6M$:
(a) interpolation coordinates $(\psi,\xi)$ and (b) the
corresponding source events, displayed in null separations using
Eq.~\eqref{eq:map}. Both panels are
colored by geodesic distance $\eta/\pi$. Thin white lines show selected
rows and columns of the coordinate mesh. Constant-$\psi$ lines map
to geodesic rays. The rapidity interval $[-0.85,0.30]$ is split at
$\psi\simeq-0.63457$ (dotted), with $25\times41$ nodes per element.
The whole $\xi=0$ edge maps to the field event at the origin of (b).
The dashed $\eta=\pi$ edge coincides with $\xi=1$ on the left element.
Rays in the right element reach the coordinate limit first.
The circular history and an eccentric history with $p=7.2$, $e=0.5$
at an outgoing crossing of $r=6M$ use the same map. Matching markers
identify the same source events in both panels, illustrating the
inversion needed for worldline evaluation. Panel (b) crops the mapped
domain to show these histories.}
\label{fig:direct-geometry}
\end{figure*}

To construct the map in Eq.~\eqref{eq:direct-geodesic-coordinate-map},
we integrate geodesics in $(t,\rstar)$ coordinates, where the
$\Mtwo$ metric takes the form
\begin{equation}
\dd s_{\Mtwo}^{2}=A(r)(-\dd t^{2}+\dd\rstar^{2}),
\qquad A(r)=\frac{f(r)}{r^{2}}.
\label{eq:direct-m2-metric}
\end{equation}
We write the coordinates along each geodesic as $t^{\rm geo}(\eta,\psi)$
and $\rstar^{\rm geo}(\eta,\psi)$ to distinguish them from the
coordinates of the endpoints $X$ and $X'$.

The $\Mtwo$ geodesic equations, parametrized by  conformal proper time, are
\begin{subequations}\label{eq:direct-geodesic-equations}
\begin{align}
\frac{\dd^2 t^{\rm geo}}{\dd\eta^2}
&=-\frac{2(3M-r^{\rm geo})}{(r^{\rm geo})^2}
\frac{\dd t^{\rm geo}}{\dd\eta}
\frac{\dd\rstar^{\rm geo}}{\dd\eta},\\
\frac{\dd^2\rstar^{\rm geo}}{\dd\eta^2}
&=-\frac{3M-r^{\rm geo}}{(r^{\rm geo})^2}\left[
\left(\frac{\dd t^{\rm geo}}{\dd\eta}\right)^2+
\left(\frac{\dd\rstar^{\rm geo}}{\dd\eta}\right)^2\right].
\end{align}
\end{subequations}
The initial unit tangent in Eq.~\eqref{eq:direct-exponential-map}
has coordinate components
\begin{equation}
\left.\frac{\dd t^{\rm geo}}{\dd\eta}\right|_{\eta=0}
=-\frac{\cosh\psi}{\sqrt{A(r)}},
\qquad
\left.\frac{\dd\rstar^{\rm geo}}{\dd\eta}\right|_{\eta=0}
=\frac{\sinh\psi}{\sqrt{A(r)}},
\label{eq:direct-ray-data}
\end{equation}
where $(t^{\rm geo}(0,\psi),\rstar^{\rm geo}(0,\psi))=(t,\rstar)$
and $A(r)$ is evaluated at the field event.
The endpoints of these geodesics define the map 
\begin{equation}
X' = \mathcal E_X(\eta,\psi)=
\begin{pmatrix}
t^{\rm geo}(\eta,\psi)\\
\rstar^{\rm geo}(\eta,\psi)
\end{pmatrix}.
\label{eq:direct-endpoint-map}
\end{equation}

For $\psi<0$, the geodesic initially moves toward the horizon
[Eq.~\eqref{eq:direct-ray-data}]. The critical rapidity
\begin{equation}
\psi_c(r)=-\operatorname{arccosh}\sqrt{\frac{A(3M)}{A(r)}}
\label{eq:direct-critical-boost}
\end{equation}
separates initially inward geodesics that approach the horizon
from those that turn outward. At $\psi=\psi_c$ the geodesic approaches $r=3M$
asymptotically [Fig.~\ref{fig:geodesic-separatrix}(b)].

The projection of a physical geodesic onto $\Mtwo$ is generally not
itself a $\Mtwo$ geodesic. Even for a single physical worldline,
connecting a field event to earlier source events therefore
requires a range of initial rapidities.
Figure~\ref{fig:direct-geometry} shows the endpoint map at $r=6M$
for $[\psi_-,\psi_+]=[-0.85,0.30]$. This interval lies entirely above
$\psi_c\simeq-0.88$ and is wider than needed for the circular and
eccentric worldlines shown, allowing the same map to serve a broader
range of physical worldlines.

To cover the region  $0<\eta<\pi$ where \eqref{eq:gdirect} in nonzero, we follow each geodesic to
$\eta=\pi$ where possible. Some launch directions, however, reach
infinity at a finite distance $\eta<\pi$
(e.g. the orange rays which asymptote without intersecting the black dashed $\eta = \pi$ curve in Fig.~\ref{fig:geodesic-separatrix}). We therefore denote the endpoint
of each numerical integration by $\eta_{\max}(\psi)\leq\pi$,
stopping earlier if the geodesic leaves the numerical coordinate
domain. 

The normalized distance
\begin{equation}
\xi=\frac{\eta}{\eta_{\max}(\psi)},\qquad
(\psi,\xi)\in[\psi_-,\psi_+]\times[0,1]
\label{eq:direct-logical-coordinates}
\end{equation}
places geodesics of different lengths on a common interval (Fig.~\ref{fig:direct-geometry}(a)). The
$\xi=1$ edge corresponds to $\eta=\pi$ on full-length rays and to
the numerical coordinate boundary on shorter rays. Figure~\ref{fig:direct-geometry}(b) displays its
endpoints in null separations, related to $(t',\rstar')$ by the
affine transformation in Eq.~\eqref{eq:map}.

The endpoint map \eqref{eq:direct-endpoint-map} is smooth in $\eta$ and $\psi$, and
source events on the worldlines of interest can lie throughout the
solved domain. We therefore represent the map \eqref{eq:direct-endpoint-map} by spectral interpolation.
We divide the rapidity interval into elements, placing a boundary where
the ray endpoint changes from $\eta=\pi$ to the coordinate limit (thin vertical dashed line in Fig.~\ref{fig:direct-geometry}(a)).
If the interval extended across the critical rapidity $\psi_c$,
we would place another element boundary there.

Within each element we choose Legendre--Gauss--Lobatto nodes
$\psi_i$ in launch rapidity and $\xi_j$ in normalized distance.
We integrate one geodesic for each $\psi_i$. Dense output supplies the
source coordinates $(t^{\rm geo}_{ij},{\rstar}^{\rm geo}_{ij})$ at
$\eta_{ij}=\xi_j\eta_{\max}(\psi_i)$. These endpoints,
\begin{equation}
\mathcal E_{X,ij}=
\begin{pmatrix}t^{\rm geo}_{ij}\\{\rstar}^{\rm geo}_{ij}\end{pmatrix},
\label{eq:direct-map-nodal-values}
\end{equation}
are the nodal values of the tensor-product interpolant
\begin{equation}
\mathcal E_{X,h}(\psi,\xi)
=\sum_{i,j}\ell_i(\psi)\ell_j(\xi)\mathcal E_{X,ij}.
\label{eq:direct-map-interpolant}
\end{equation}

This interpolant provides the map needed to locate source events
sampled along geodesics. In Fig.~\ref{fig:direct-geometry},
matching markers show the same worldline events in geodesic and null
coordinates.

\subsubsection{$\eta$ and its field-point derivatives}
\label{sec:direct-distance-fields}

Inverting the endpoint map gives the proper time and initial
rapidity for a given source event $X'$,
\begin{equation}
(\eta,\psi)=\mathcal E_X^{-1}(X').
\label{eq:direct-inverse-endpoint-map}
\end{equation}
Numerically, we invert the spectral endpoint map
$\mathcal E_{X,h}$ of Eq.~\eqref{eq:direct-map-interpolant} by Newton
iteration in $(\psi,\xi)$, then recover
$\eta=\xi\eta_{\max}(\psi)$.

The rapidity fixes the initial tangent of the connecting geodesic
through Eq.~\eqref{eq:direct-ray-data}. This tangent also determines
how the distance changes when the field event moves while the source
event is held fixed (Appendix~\ref{app:direct-transport}).
For the past-directed unit tangent
$T^a=(\partial_\eta t^{\rm geo},\partial_\eta\rstar^{\rm geo})$,
varying the length at fixed source event $X'$ gives
\begin{equation}
\partial_a\eta=T_a(0).
\label{eq:direct-distance-gradient}
\end{equation}
Using the initial tangent and
$\partial_r=f(r)^{-1}\partial_{\rstar}$ gives
\begin{equation}
\partial_t\eta=\sqrt{A(r)}\cosh\psi,\qquad
\partial_r\eta=\frac{\sqrt{A(r)}}{f(r)}\sinh\psi,
\label{eq:direct-radial-derivative-conversion}
\end{equation}
where $r$ is the fixed field radius. Once the inverse map has supplied
$\psi$, both derivatives follow from these expressions.

\subsubsection{The amplitude \texorpdfstring{$\dvv$}{on M2} and its transported derivatives}
\label{sec:direct-transport}

With $\eta$ supplied by the inverse endpoint map, we reconstruct the
amplitude from the transverse spreading $J$ of the connecting geodesic (Eq.~\eqref{DeltaFromJ}),
\begin{equation}
\dvv=\sqrt{\eta/J(\eta)}.
\label{eq:direct-jacobi-amplitude}
\end{equation}
The transverse spreading scalar $J$ obeys the Jacobi equation (Appendix~\ref{app:direct-transport}),
\begin{equation}
J''=KJ,\qquad J(0)=0,\qquad J'(0)=1,
\label{eq:direct-jacobi-transport}
\end{equation}
where primes denote $\eta$ derivatives and
\begin{equation}
K(r^{\rm geo})=\frac{6M}{r^{\rm geo}(\eta)}-1
\label{eq:direct-m2-curvature}
\end{equation}
is the Gaussian curvature along the geodesic.

\begin{figure*}[t]
\includegraphics[width=\textwidth]{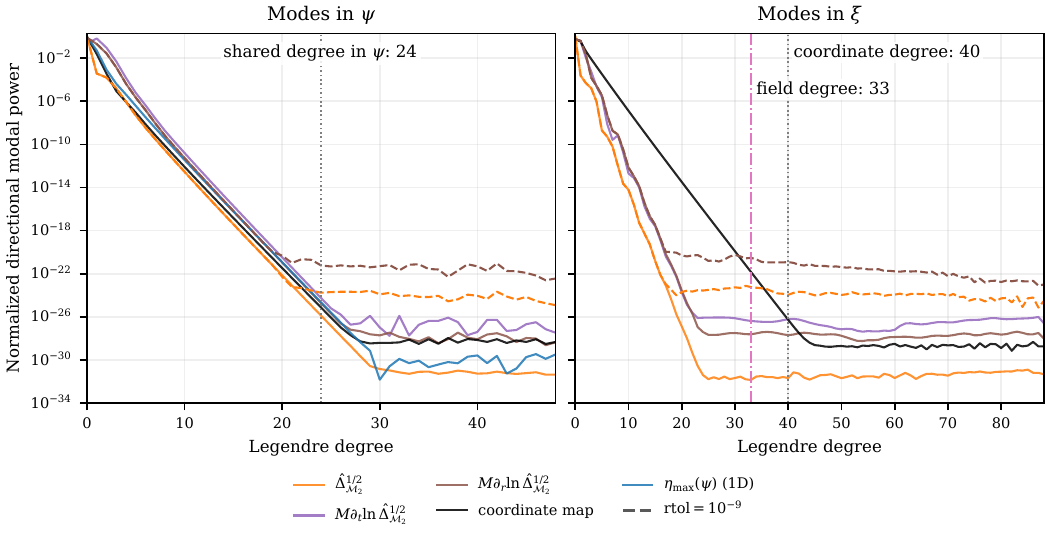}
\caption{Spectral resolution on the right-hand element of
Fig.~\ref{fig:direct-geometry}. The panels show the Legendre modal
power in rapidity $\psi$ (left) and normalized distance $\xi$
(right), summed over the other direction and normalized by the total
power of each quantity. 
We display the power curves using DOP853 with relative tolerance $10^{-13}$ (solid) and $10^{-9}$ (dashed). Tighter solver tolerance permits increasing the spectral degree to resolve more of the fields above the roundoff floor.
The coordinate map and the van Vleck fields require the same
polynomial degree in $\psi$ (dotted line, left) but different
degrees in $\xi$ (dotted and pink dash-dotted lines, right).
 }
\label{fig:direct-modal-spectrum}
\end{figure*}

In addition, the field-point derivatives require the change in $J$ when the launch
point moves and the connecting geodesic adjusts to keep the source
fixed. This dependence is encoded in  three additional scalars $J_{c}, w$, and $w_{c}$.  Their transport equations are (Appendix~\ref{app:direct-transport}),
\begin{subequations}\label{eq:direct-transport-system}
\begin{align}
J_c''&=KJ_c,\\
w''&=Kw-\frac{\dd K}{\dd r}f(r^{\rm geo})
(t^{\rm geo})'J^2,\\
w_c''&=Kw_c-\frac{\dd K}{\dd r}f(r^{\rm geo})
(t^{\rm geo})'JJ_c,
\end{align}
\end{subequations}
with $\dd K/\dd r=-6M/(r^{\rm geo})^2$ and initial data
\begin{equation}
\begin{gathered}
J_c(0)=1,\qquad J_c'(0)=0,\\
w(0)=w'(0)=w_c(0)=w_c'(0)=0.
\end{gathered}
\label{eq:direct-transport-initial-data}
\end{equation}

At the source endpoint, they give the fixed-source derivatives
\begin{equation}
\begin{aligned}
\partial_a\ln\dvv
={}&\left(\frac{1}{2\eta}-\frac{J_c}{2J}\right)T_a(0)\\
&+\frac{1}{2J}\left(\frac{wJ_c}{J}-w_c\right)N_a(0).
\end{aligned}
\label{eq:direct-vertex-gradients}
\end{equation}
Here $T_a(0)$ is the initial tangent covector from Eq.~\eqref{eq:direct-distance-gradient} and $N_a(0)$ is the covector of the transverse unit vector
\begin{equation}
N^a(0)=\frac{1}{\sqrt{A(r)}}(-\sinh\psi,\cosh\psi),
\label{eq:11}
\end{equation}
with indices lowered using the $\Mtwo$ metric at the field event.
Appendix~\ref{app:direct-transport} derives the auxiliary fields and
their combination in Eq.~\eqref{eq:direct-vertex-gradients}.
Multiplying by $\dvv$ gives the amplitude derivatives. The radial
component is converted to $\partial_r$ using
$\partial_r=f(r)^{-1}\partial_{\rstar}$ at the field radius.

\subsection{Integration and spectral convergence}
\label{sec:direct-spectral-evaluation}

For each initial rapidity we solve the geodesic equations and the
four transport equations together. Writing
$X^{a,{\rm geo}}=(t^{\rm geo},\rstar^{\rm geo})$, the joint system is
\begin{subequations}\label{eq:direct-joint-system}
\begin{align}
(X^{a,{\rm geo}})''
&=-\Gamma^a{}_{bc}(X^{\rm geo})
(X^{b,{\rm geo}})'(X^{c,{\rm geo}})',\\
\left(\frac{\dd^2}{\dd\eta^2}-K\right)
\begin{pmatrix}J\\J_c\\w\\w_c\end{pmatrix}
&=-\frac{\dd K}{\dd r}f(r^{\rm geo})(t^{\rm geo})'
\begin{pmatrix}0\\0\\J^2\\JJ_c\end{pmatrix}.
\end{align}
\end{subequations}
Here $\Gamma^a{}_{bc}$ is the connection of $\Mtwo$, and primes
again denote $\eta$ derivatives. As in
Eq.~\eqref{eq:common-field-operator}, the field and the data needed
for its derivatives are advanced together.
The six second-order equations form a twelve-component first-order
system whose variables share the adaptive integration steps and dense
output. No separate integrations from displaced field events are
needed to obtain the derivatives, avoiding the finite-difference
noise identified in Ref.~\cite{OToole:2020ejc}.

We integrate this system with DOP853, an adaptive eighth-order
Runge--Kutta method~\cite{HairerNorsettWanner1993}, using relative and
absolute tolerances of $10^{-13}$ and $10^{-15}$, in units $M=1$.
The initial data are given in Eqs.~\eqref{eq:direct-ray-data},
\eqref{eq:direct-jacobi-transport}, and
\eqref{eq:direct-transport-initial-data}. Dense output supplies both
the endpoint coordinates and the three fields $\dvv$,
$\partial_t\ln\dvv$, and $\partial_r\ln\dvv$ at the spectral nodes.

We increase the polynomial degrees in $\psi$ and $\xi$ until the
estimated contribution of the omitted Legendre coefficients in each
direction falls below $5\times10^{-10}$. Increasing the degree in
$\xi$ lets us resample the stored geodesic solutions. Changing the
rapidity nodes $\psi_i$ requires integrating the newly selected geodesics.

At the same tolerance the endpoint coordinates typically require a
higher polynomial degree in $\xi$ than the transported fields, so we
determine their resolutions separately. Integration and dense-output
errors set the spectral floors in
Fig.~\ref{fig:direct-modal-spectrum}. Tighter tolerances can lower
these floors until roundoff.

The complete Hadamard direct mode construction for the example window
at $r=6M$ takes about one second on one CPU core, and the stored arrays
occupy less than $100\,\mathrm{kB}$. These geometric
data are independent of $\ell$ and serve every worldline
through the same field event.

For a specified worldline quadrature event $x'=(X',\Omega')$, we
first invert the endpoint map to obtain
$(\eta,\psi)=\mathcal E_X^{-1}(X')$. We then evaluate the field
interpolants at $(\psi,\xi)$, where $\xi=\eta/\eta_{\max}(\psi)$.
For example, the amplitude is reconstructed as
\begin{equation}
\dvv(X,X')\simeq
\sum_{i,j}\ell_i(\psi)\ell_j(\xi)
\bigl(\dvv\bigr)_{ij}.
\label{eq:direct-amplitude-interpolant}
\end{equation}
Here $(\dvv)_{ij}$ are the stored nodal amplitudes. 

Together with $\eta$ and its derivatives from
Sec.~\ref{sec:direct-distance-fields}, these values determine the
direct mode and its field-point derivatives. Writing
$B_\ell(\eta)=P_\ell(\cos\eta)\sqrt{\sin\eta/\eta}$,
\begin{align}
g_\ell^{\rm d}&=\frac12\dvv B_\ell,\nonumber\\
\partial_a g_\ell^{\rm d}&=\frac12\dvv
[B_\ell\partial_a\ln\dvv+B_\ell'\partial_a\eta].
\label{eq:direct-mode-gradients}
\end{align}
Here $B_\ell'=\dd B_\ell/\dd\eta$, and $\partial_a$ differentiates
with respect to $X^a=(t,\rstar)$ at fixed source event. The physical
radial derivative follows from $\partial_r=f(r)^{-1}\partial_{\rstar}$.

Applying the subtraction in Eq.~\eqref{eq:nondirect} mode by mode gives
\begin{equation}
\greg_\ell=g_\ell-g_\ell^{\rm d},\qquad
\partial_a\greg_\ell=\partial_a g_\ell-\partial_a g_\ell^{\rm d}.
\label{eq:direct-mode-subtraction}
\end{equation}

The self-field and self-force kernels in
Eq.~\eqref{eq:integrands}, including the azimuthal force kernel
\eqref{eq:integrands phi}, use these regularized modes and derivatives
in place of the retarded ones. The angular factors, radial
normalization, and worldline measure remain as in Eq.~\eqref{eq:Iell}.

\begin{figure}[t]
\includegraphics[width=\columnwidth]{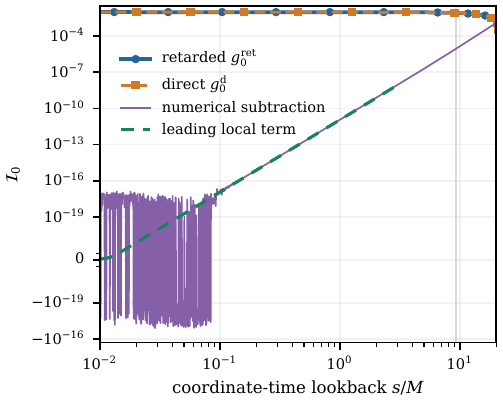}
\caption{The $\ell=0$ self-field integrand along the circular $r=6M$
history, $\mathcal I_0=\sqrt{1-3M/r}(M/r)^2g_0$, with
$M\Phi_0/q=\int\mathcal I_0\,\dd (s/M)$. The retarded and direct
contributions overlap at the displayed scale, and their difference
(purple) is many orders smaller. The difference follows the leading
term of its local expansion, Eq.~\eqref{eq:leading-residual} (green
dashed), down to $s\simeq0.1M$. There it reaches the rounding level of
the stored retarded mode, and at shorter lookbacks it is rounding noise
of magnitude $10^{-17}$. The shaded band at $9M<s<9.5M$ marks where we
blend the local expansions of $\eta$ and $\dvv$ with the values obtained
by integrating the geodesic and Jacobi equations. The force integrands
behave in the same way.}
\label{fig:coincidence-monopole}
\end{figure}

\subsection{Subtraction near coincidence}
\label{sec:direct-coincidence-handoff}

Near coincidence both $g^{\rm ret}_{\ell}$ and $g^{\rm d}_{\ell}$
approach $1/2$, and their difference is small. We form the difference
numerically at every quadrature node, down to zero lookback. No
interval near coincidence is excluded, and none is replaced by an
analytic expression. The regularized integrand is finite and smooth at
$s=0$, where it vanishes together with its field-point derivatives, so
the quadrature of Sec.~\ref{sec:retarded-modes} is applied from $s=0$. Subtracting the
two modes accurately in this region places two requirements on the
calculation.

\begin{figure*}[t]
\includegraphics[width=\textwidth]{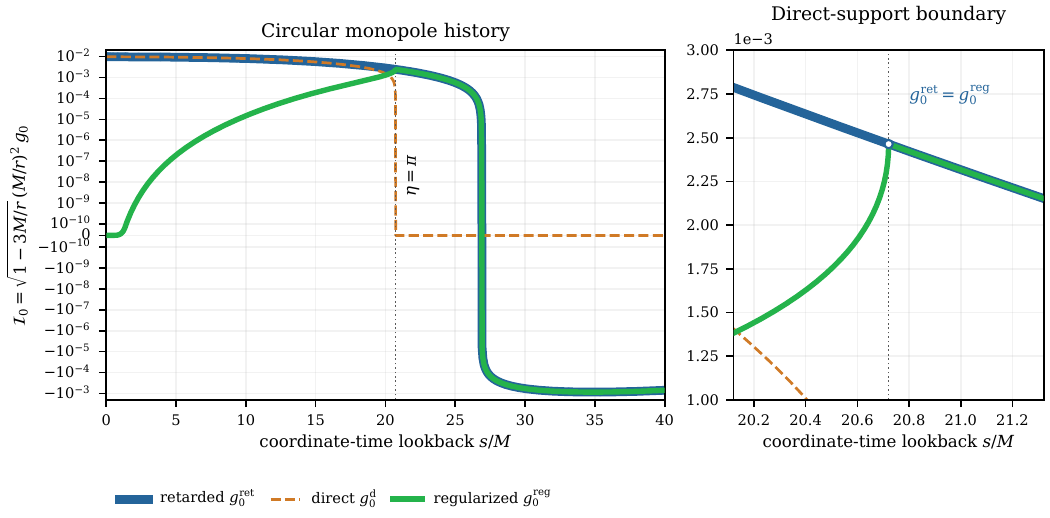}
\caption{The regularized self-field integrand (green) is obtained by
subtracting the direct contribution (orange dashed) from the retarded
contribution (blue), shown here for $\ell=0$ along the circular $r=6M$
history. The direct mode is the contribution of the local
light-cone term. Subtracting it removes the coincidence singularity
from the reconstructed Green function. Each curve uses the
normalization $\mathcal I_0=\sqrt{1-3M/r}(M/r)^2g_0$, with
$M\Phi_0/q=\int\mathcal I_0\,\dd (s/M)$ for the regularized integrand.
Inside direct support the two modes are subtracted numerically at
every lookback, and Fig.~\ref{fig:coincidence-monopole} resolves their
cancellation near coincidence.
The direct mode vanishes continuously at the first angular caustic,
$\eta=\pi$ (dotted line, $s\simeq20.721M$), and is zero beyond it.
The regularized curve therefore joins the retarded curve at this boundary
and lies on top of it throughout the remaining history.
The right panel magnifies the join, with the open circle marking the
common boundary value. The subtraction introduces a square-root cusp
on the direct-support side (first field-point derivatives instead have
inverse-square-root behavior). Both are integrable at a transverse
history crossing.
}
\label{fig:nondirect-trajectory}
\end{figure*}

First, we need accurate values of $\eta$, $\dvv$, and their field-point
derivatives at small separations. The representation of
Sec.~\ref{sec:direct-spectral-construction} is built
from geodesics launched from the field point, and it labels a source
event by the initial rapidity and length of the geodesic that reaches it.
At $\eta=0$ every rapidity maps to the field point, so inverting
the map for a nearby source event loses accuracy. Near coincidence we
therefore use a local expansion for these six quantities. The world function and
the van Vleck determinant of $\Mtwo$ are expanded in the offsets
$\Delta t$ and $\Delta\rstar$ about the field point, with coefficients
generated by recurrence from their defining
equations~\cite{Poisson:2011nh,Ottewill:2009uj}
(Appendix~\ref{app:coincidence}). The offsets are independent, so the
expansion serves any worldline through the field point. At $r=6M$ it is
used out to a lookback of $9M$, and over the following $0.5M$ the local
and transported representations are blended smoothly. In that interval
the two agree to $10^{-12}$ or better in $\eta$, $\dvv$, and their
derivatives, on the circular orbit and on
the eccentric orbit of Sec.~\ref{sec:frequency-benchmarks}. Each
representation therefore checks the other.

The second requirement is that the subtraction adds no rounding error
of its own. We evaluate the direct mode and its derivatives from
Eq.~\eqref{eq:direct-mode-gradients} in extended precision and subtract
them from the stored retarded mode at each quadrature node. The
difference then carries the absolute error of the stored retarded mode
and nothing more. Its relative error grows toward coincidence, where
the difference itself vanishes, but the history integral depends on the
absolute error.

The known local form of the difference tests the result. Expanding
the two modes in the temporal and radial offsets $\Delta t=t-t'$ and
$\Delta\rstar=\rstar-\rstar'$, every coefficient below total degree
six cancels~\cite{Casals:2019heg}, leaving
\begin{equation}
\begin{aligned}
\greg_{\ell}={}&\frac{3f^{4}M^{2}}{1792r^{8}}\bigl[3(\Delta t)^{6}
-7(\Delta t)^{4}(\Delta\rstar)^{2}\\
&\qquad+5(\Delta t)^{2}(\Delta\rstar)^{4}-(\Delta\rstar)^{6}\bigr]\\
&+O\!\left[\left(\frac{|\Delta t|+|\Delta\rstar|}{M}\right)^7\right].
\end{aligned}
\label{eq:leading-residual}
\end{equation}
The first $\ell$ dependence enters at total degree eight.
Figure~\ref{fig:coincidence-monopole} compares this leading term with
the numerical difference for the circular monopole. Between $s=0.3M$
and $s=M$ the two agree to sub-percent levels. Below $s\simeq0.1M$
the difference reaches the rounding level of the stored retarded mode,
and the first $0.1M$ contributes less than $10^{-17}$ to the monopole
self-field.

Reference~\cite{Casals:2019heg} uses the expansion differently. It
replaces the numerical difference near coincidence by a series for the
difference itself. Such a series restores relative accuracy where the
difference is small, but the history integral needs only absolute
accuracy, which the numerical difference already has. A series must
also be matched to the numerical difference at some lookback,
separately for each derivative, and its range shrinks as $\ell$ grows.
Evaluating the difference itself needs no matching point and holds for
any worldline. Near coincidence we need only the local expansions of
$\eta$, $\dvv$, and their field-point derivatives. Expanding the regularized
Green function itself would require a separate derivation for each field
and background.

\subsection{Direct-support boundary}
\label{sec:direct-support-quadrature}

The retarded mode satisfies a $(1+1)$-dimensional equation with
smooth coefficients and characteristic data, so it remains smooth
through the caustic. The square-root cusp in the regularized modes at the direct-support
boundary (Fig.~\ref{fig:nondirect-trajectory}) comes from the factor
$\sqrt{\sin\eta/\eta}$ in the direct mode
[Eq.~\eqref{eq:gdirect}]. As $\eta$ approaches $\pi$ from below,
the spherical focusing amplitude diverges, but the angular measure
vanishes faster [Eq.~\eqref{eq:direct-projected-amplitude}]. Their
product with the delta-function Jacobian therefore vanishes as
$\sqrt{(\pi-\eta)/\pi}$. Since $P_\ell(-1)=(-1)^\ell$ and $\dvv$
is regular at the crossing, for each fixed $\ell$ we have
\begin{equation}
g_\ell^{\rm d}=O\!\left((\pi-\eta)^{1/2}\right),\qquad
\partial_a g_\ell^{\rm d}
=O\!\left((\pi-\eta)^{-1/2}\right).
\label{eq:support-boundary-behavior}
\end{equation}

If $\dd\eta/\dd s>0$ at the crossing, $\pi-\eta$ vanishes linearly
in the lookback time $s=t-t'$, so even the inverse square root in
the force integrand is integrable. Nonetheless, Gauss--Legendre
quadrature in $s$ converges slowly near the crossing. We therefore
modify the quadrature of Sec.~\ref{sec:retarded-modes} on the last
interval of direct support, where we integrate the direct contribution
in the variable $y=\sqrt{\pi-\eta}$.
The factor of $y$ in $\dd\eta=-2y\,\dd y$ cancels the inverse
square root, leaving both integrands smooth.

\begin{figure*}[t]
\includegraphics[width=\textwidth]{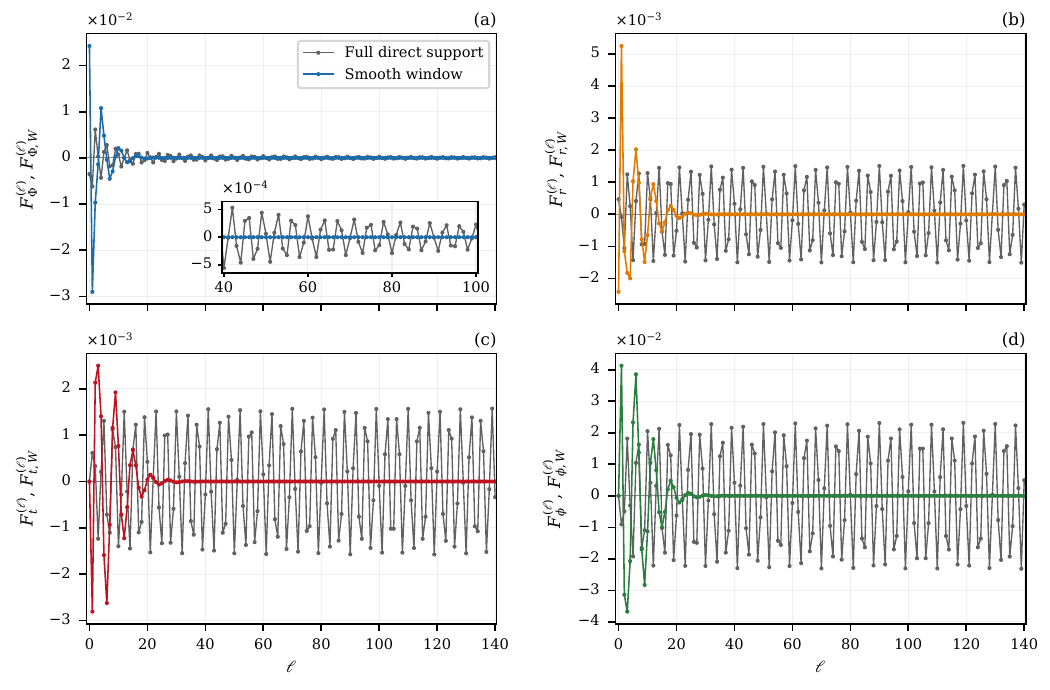}
\caption{Self-field and force multipoles obtained by integrating the
regularized Green function modes and their field-point derivatives
along the circular orbit at $r=6M$ in units $M=q=1$. For the gray curves we subtract
the direct modes up to the first caustic, $\eta=\pi$
[Eq.~\eqref{eq:gdirect}]. For the colored curves we first multiply
the direct modes by the smooth window of Eq.~\eqref{eq:modal-direct-window},
which vanishes before the caustic. Points show every mode through
$\ell=140$ for (a) the self-field, (b) the radial force, (c) the
temporal force, and (d) the azimuthal force. The inset in (a) shows
the self-field modes on an expanded vertical scale for
$40\leq\ell\leq100$.}
\label{fig:windowed-mode-integrals}
\end{figure*}

The gray curves in Fig.~\ref{fig:windowed-mode-integrals} show the
self-field and force multipoles computed with this quadrature on the
circular orbit at $r=6M$. Before discussing these results, we show how the window
function $W$ allows us to smooth the cusp.

\subsection{Tapered window function}
\label{sec:windowed-summation}

\begin{figure*}[t]
\includegraphics[width=\textwidth]{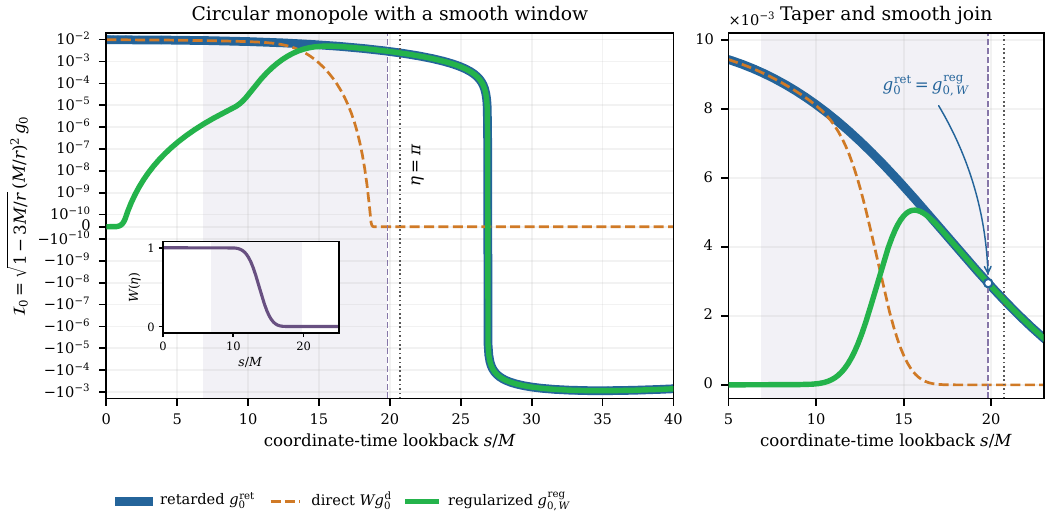}
\caption{The $\ell=0$ self-field integrand on the circular orbit at
$r=6M$, with the same normalization as in Fig.~\ref{fig:nondirect-trajectory}.
We multiply the direct contribution by $W(\eta)$ (inset) before
subtracting it (orange dashed) from the retarded integrand (blue).
The shaded interval marks the taper. The right panel shows how the
regularized integrand (green) joins the retarded integrand at the end
of the taper (dashed vertical line), before the first caustic (dotted
line).}
\label{fig:windowed-nondirect-trajectory}
\end{figure*}

We multiply each direct mode by $W(\eta)$ before subtracting it from
the retarded mode. Subtracting over the full first branch
[Eq.~\eqref{eq:direct-mode-subtraction}] corresponds to the sharp
window $W=\theta(\pi-\eta)$. To see how the cusp affects the sum
over $\ell$, we repeat the calculation with a window that tapers
smoothly to zero before the first caustic at $\eta=\pi$
[Eq.~\eqref{eq:windowed-direct-definition}]. We choose
\begin{equation}
\begin{aligned}
W(\eta)&=\frac{h(1-\xi)^2}{h(\xi)^2+h(1-\xi)^2},
\qquad \xi=\frac{\eta-0.30\pi}{0.65\pi},\\
h(y)&=\begin{cases}
e^{-1/y},&y>0,\\
0,&y\leq0.
\end{cases}
\end{aligned}
\label{eq:modal-direct-window}
\end{equation}
This $C^\infty$ window equals one for $\eta\leq0.30\pi$ and zero
for $\eta\geq0.95\pi$. 
Figure~\ref{fig:windowed-nondirect-trajectory} shows how the
regularized monopole joins the retarded monopole smoothly before
the first caustic.

Since $\eta$ is independent of the angular separation, $W(\eta)$
factors out of the angular projection. Differentiating with respect
to the field point gives a term proportional to $W'(\eta)$,
\begin{align}
g^{\rm reg}_{\ell,W}&=g^{\rm ret}_\ell-Wg^{\rm d}_\ell,\nonumber\\
\partial_a g^{\rm reg}_{\ell,W}
&=\partial_a g^{\rm ret}_\ell-W\partial_a g^{\rm d}_\ell
  -W'(\eta)(\partial_a\eta)g^{\rm d}_\ell.
\label{eq:windowed-mode-derivatives}
\end{align}
For each observable $k$ and angular degree $\ell$, we integrate along
the worldline and add the late-time tail. We denote the resulting
multipole by $F^{(\ell)}_k$ for the sharp window and by
$F^{(\ell)}_{k,W}$ for the smooth window.

The window determines how far along the worldline we need to evaluate
$\eta$, $\dvv$, and their field-point derivatives, much as the window in
effective-source calculations determines the extent of the puncture
function~\cite{Vega:2007mc,Wardell:2011gb}.
If the window went to zero within the range of the local expansion
of Appendix~\ref{app:coincidence}, we could compute the direct modes
from that expansion alone and still integrate the retarded modes over
the entire history. A narrower taper, however, requires more angular
modes to resolve it.

\section{Summing the modes of the regularized Green function}
\label{sec:summation}

Figure~\ref{fig:windowed-mode-integrals} shows how the choice of
window affects the self-field and force multipoles on the circular
orbit at $r=6M$.
Consider first the gray curves, for which we subtract the direct
modes up to the first caustic. The subtraction removes the constant
terms in the retarded self-field and radial force modes
(Fig.~\ref{fig:retarded-mode-integrals}) and hence the linear
divergence of their sums. The multipoles of all four observables now
oscillate with $\ell$, even for the two dissipative components whose
retarded modes we could sum directly. With $L=\ell+\tfrac12$, we find at
large $\ell$ that
\begin{align}
F^{(\ell)}_\Phi&\simeq
\frac{A_\Phi}{L}\cos(L\vartheta+\delta_\Phi),\nonumber\\
F^{(\ell)}_a&\simeq
\mathcal B_a\cos(L\vartheta+\delta_a),\qquad a\in\{t,r,\phi\},
\label{eq:modal-asymptotic-model}
\end{align}
where the phase advances by the same angle $\vartheta$ from one
multipole to the next for all four observables. Here $A_\Phi$ and
$\mathcal B_a$ are the leading real amplitudes and $\delta_k$ are the
phase offsets.

The $1/L$ envelope makes the leading self-field series conditionally
convergent by Dirichlet's test, with an oscillatory truncation error
of order $1/\lmax$. The force modes oscillate with nonzero
limiting amplitudes, so their ordinary partial sums cannot converge. For $F_r$ the amplitude
is  about nine times the force itself. The
partial sums oscillate about the answer by several times its size
even at large cutoffs.

When we multiply the direct modes by a smooth window that vanishes
before the first caustic, the oscillations die away in all four
quantities (colored curves in Fig.~\ref{fig:windowed-mode-integrals}).
This points to the cusp at $\eta=\pi$ as the source of the
oscillations. The window also changes the low modes. The differences
between the colored and gray curves are the contributions of
$(1-W)\mathcal H$ and its field-point
derivatives. These cancel in the reconstructed field and force
because the direct light cone never meets the coincidence-excluded
history [Eq.~\eqref{eq:nondirect-history}].

With the smooth window the modes decay rapidly enough that we can
compute all four observables from the ordinary partial sums,
\begin{equation}
S_{k,\lmax,W}=\sum_{\ell=0}^{\lmax}F^{(\ell)}_{k,W}.
\label{eq:windowed-partial-sums}
\end{equation}
These sums give us an independent check on the filtered sums for
the sharp window. On the circular orbit at $r=6M$, however, they
still take about a hundred modes to settle,
considerably more than we need with mode-sum regularization
(Table~\ref{tab:regularization-choices}).

We therefore consider two other methods, both of which sum the
multipoles $F^{(\ell)}_k$ computed with the sharp window ending at
$\eta=\pi$. The first damps the high multipoles with the Gaussian
filter of Casals, Dolan, Ottewill, and
Wardell~\cite{Casals:2009zh,Casals:2013mpa}. A finite Gaussian width $\lcut$
leaves a bias even after the filtered sum has converged. In
Sec.~\ref{sec:gaussian-summation} we remove this bias by extrapolating
the converged sums to infinite Gaussian width.

For the second method, we determine the phase advance per multipole
$\vartheta$ from the angular separation at the end of direct-mode
support, $\eta=\pi$ (Sec.~\ref{sec:support-boundary-summation}).
We use $\vartheta$ to weight the partial sums so that the leading
oscillations cancel. We call this weighted average the
\emph{phase-advance filter} (Sec.~\ref{sec:phase-filter}). A related method of cancelling
oscillations of known frequency was developed by Levi and
Ori~\cite{Levi:2015eea} for frequency integrals and applied to angular
mode sums by Zilberman \textit{et al.}~\cite{Zilberman:2024jns}.

Of the three methods, the phase-advance filter requires the fewest modes.
On the circular orbit at $r=6M$ we obtain all four observables
using modes through $\ell=63$, compared with $\ell=220$ for Gaussian
extrapolation (Table~\ref{tab:gaussian-phase}).

\subsection{The role of the direct-support boundary}
\label{sec:support-boundary-summation}

With the sharp window we subtract the direct modes in the history
integral [Eq.~\eqref{eq:Iell}] up to the first caustic, $\eta=\pi$,
where they vanish with a square-root cusp
[Eq.~\eqref{eq:support-boundary-behavior}]. We show how the
contribution from this support edge produces the large-$\ell$
oscillations of the multipoles $F^{(\ell)}_k$ in
Eq.~\eqref{eq:modal-asymptotic-model}.

Let $s_\pi$ be the lookback time $s=t-t'$ at which the worldline
crosses the direct-support boundary, so $\eta(s_\pi)=\pi$. On the
circular $r=6M$ history, $s_\pi\simeq20.7M$
(Fig.~\ref{fig:nondirect-trajectory}). %

Inside direct support, Eq.~\eqref{eq:gdirect} gives
\begin{equation}
g_\ell^{\rm d}=\frac{U_0}{2}P_\ell(\cos\eta)
\sqrt{\frac{\sin\eta}{\eta}},\qquad U_0=\dvv.
\end{equation}
The history integral multiplies $g_\ell^{\rm d}$ by a second Legendre
factor, $P_\ell(\cos\chi)$ [Eq.~\eqref{eq:direct-angular-expansion}].
With $L=\ell+\tfrac12$ and $\alpha$ bounded away from $0$ and $\pi$,
we use the large-degree expansion~\cite[Eq.~18.15.12]{DLMF}
\begin{equation}
P_\ell(\cos\alpha)=\sqrt{\frac{2}{\pi L\sin\alpha}}
\cos\!\left(L\alpha-\frac{\pi}{4}\right)+O(L^{-3/2})
\label{eq:legendre-large-ell}
\end{equation}
on both Legendre factors. Then using the product-to-sum
identity gives the direct contribution to the self-field integrand as
\begin{equation}
\begin{split}
f^{(\ell)}_{\rm d}(s)
&=\frac{2\ell+1}{rr'\dot t'}P_\ell(\cos\chi)g_\ell^{\rm d}\\
&=A(s)\left[\cos L(\eta-\chi)+\sin L(\eta+\chi)\right]\\
&\quad+O(L^{-1}),\\
A(s)&=\frac{U_0}{\pi rr'\dot t'\sqrt{\eta\sin\chi}}.
\end{split}
\label{eq:direct-integrand-interior}
\end{equation}
The angular weight $2L$ cancels the
two factors of $L^{-1/2}$, leaving an order-unity integrand amplitude.

The asymptotic form of the integral of $f^{(\ell)}_{\rm d}$ depends on whether the phases $\varphi_\pm(s)=\eta(s)\pm\chi(s)$ are stationary along the history. For the circular $r=6M$ history these phases are not stationary, i.e., $\varphi_{\pm}'(s) \ne 0$ anywhere in the integration interval.
Therefore, rewriting the $L$-dependent oscillatory integrands as the generic exponential phase $\exp(iL\varphi)$ where $\varphi$ is either of $\varphi_{\pm}$, on any fixed interior
interval $0<s_1<s_2<s_\pi$, integration by parts gives
\begin{equation}
\begin{split}
\int_{s_1}^{s_2} A e^{iL\varphi}\,\dd s
={}&\left[\frac{A e^{iL\varphi}}{iL\varphi'}\right]_{s_1}^{s_2}\\
&-\frac{1}{iL}\int_{s_1}^{s_2}
\left(\frac{A}{\varphi'}\right)'e^{iL\varphi}\,\dd s.
\end{split}
\label{eq:oscillatory-ibp}
\end{equation}
Taking the real part for $\varphi_-=\eta-\chi$ and the imaginary part
for $\varphi_+=\eta+\chi$ gives the leading boundary terms for the
direct self-field integrand in Eq.~\eqref{eq:direct-integrand-interior}.
On the same fixed interior interval,
\begin{equation}
\begin{split}
\int_{s_1}^{s_2} f^{(\ell)}_{\rm d}(s)\,\dd s
={}&\frac{1}{L}\left[
 A(s)\left(
 \frac{\sin(L\varphi_-)}{\varphi_-'}
 -\frac{\cos(L\varphi_+)}{\varphi_+'}
 \right)\right]_{s_1}^{s_2}\\
&+O(L^{-2}).
\end{split}
\label{eq:oscillatory-ibp-edge}
\end{equation}
The remainder follows by a second integration by parts. The
subleading terms in the interior Legendre expansion also oscillate
with the same nonstationary phases and contribute at $O(L^{-2})$.

The direct mode contributes
$-\int_{s_\epsilon}^{s_\pi} f^{(\ell)}_{\rm d}(s)\,\dd s$ to the
regularized self-field mode. 
If we split the integral at interior points, the boundary terms
there cancel between adjacent intervals but  the direct mode vanishes
for $s>s_\pi$, so no adjacent interval contributes a term to cancel
the one at $s_\pi$.

To estimate this boundary term, extend the interior oscillation \eqref{eq:direct-integrand-interior} to $s_\pi$
and cut it off there. (The exact mode vanishes at the edge.
Appendix~\ref{app:endpoint-expansion} resolves this region and verifies
the predicted scaling and phase advance per multipole.) In this approximation the upper bracket in
Eq.~\eqref{eq:oscillatory-ibp-edge} gives an oscillation of order $1/L$ with phases
$L(\pi\pm\chi_\pi)$, where $\chi_\pi=\chi(s_\pi)$. 

For integer $\ell$ these two phases give a single oscillation because
\begin{equation}
e^{iL(\pi+\chi_\pi)}=-e^{-iL(\pi-\chi_\pi)}.
\end{equation}
At a fixed field event, increasing $\ell$ by one therefore advances
the phase of the support-edge oscillation by
\begin{equation}
\vartheta_{\rm edge}=\pi-\chi_\pi.
\label{eq:support-edge-frequency}
\end{equation}
One cycle spans $2\pi/\vartheta_{\rm edge}$ in $\ell$.
Combining this phase advance with the $1/L$ scaling in
Eq.~\eqref{eq:oscillatory-ibp-edge} gives the scalar edge contribution,
\begin{equation}
F^{(\ell)}_{\Phi,\mathrm{edge}}
\sim\frac{A_\Phi}{L}
\cos(L\vartheta_{\rm edge}+\delta_\Phi).
\label{eq:scalar-edge-asymptotic}
\end{equation}
A field-point derivative acting on the phase supplies an additional power of $L$.
Writing $\Theta_\ell=L\vartheta_{\rm edge}+\delta_\Phi$, a component
with $\partial_a\vartheta_{\rm edge}\ne0$ has
\begin{equation}
\begin{split}
\partial_a\!\left[\frac{A_\Phi}{L}\cos\Theta_\ell\right]
={}&-A_\Phi(\partial_a\vartheta_{\rm edge})\sin\Theta_\ell\\
&+O(L^{-1}).
\end{split}
\label{eq:modal-phase-derivative}
\end{equation}

 We can now see why tapering the direct mode subtraction damps the oscillations in
Fig.~\ref{fig:windowed-mode-integrals}. The window replaces $A$ by
$WA$ in Eq.~\eqref{eq:oscillatory-ibp-edge}. Since $W$ goes smoothly
to zero before $s_\pi$, the upper boundary term vanishes.

We can check the prediction \eqref{eq:support-edge-frequency}  by fitting the gray curves in
Fig.~\ref{fig:windowed-mode-integrals}. On the circular orbit at
$r=6M$, $\chi_\pi=\Omega s_\pi$ with $\Omega M=6^{-3/2}$, so
$\vartheta_{\rm edge}\simeq1.73170$. We fit $L F^{(\ell)}_\Phi$
and each $F^{(\ell)}_a$ separately over $30\le\ell\le140$, allowing
the phase advance per multipole, amplitude, and phase offset to vary.
We include a correction of order $1/L$ with the same phase advance.
For all four observables the fits agree with the predictions to within
$10^{-5}$~rad in phase advance per multipole, one part in $10^3$ in
amplitude, and $10^{-3}$~rad in phase offset. Appendix~\ref{app:endpoint-expansion}
derives the amplitude and phase offset.

\subsection{Gaussian summation}
\label{sec:gaussian-summation}

After integrating along the worldline, we multiply each multipole by
a Gaussian weight of width $\lcut$ and sum through angular degree $\lmax$,
\begin{equation}
F_{k,\mathrm{G}}(\lcut,\lmax)=\sum_{\ell=0}^{\lmax}
e^{-(\ell/\lcut)^2}\,F^{(\ell)}_k.
\label{eq:filter}
\end{equation}
Casals \textit{et al.}~\cite{Casals:2019heg} and O'Toole, Ottewill, and
Wardell~\cite{OToole:2020ejc} summed the regularized Green-function
modes at fixed $\lcut$. At each Gaussian width the series converges
absolutely as $\lmax\to\infty$. We denote its limit by
$F_{k,\mathrm{G}}(\lcut)$.

To see why this sum approaches the physical force as $\lcut$
increases, we evaluate the Green function slightly off the worldline
while keeping the source worldline fixed. Let $z(\tau)=(t,r,\Omega_0)$
and displace the field point to $x_\Omega=(t,r,\Omega)$ through a
small angle $\alpha$ at fixed $t$ and $r$. We write the history
integral as a function of the field angle,
\begin{equation}
B_{k,\epsilon}(\Omega)=\int_{-\infty}^{\tau-\epsilon}
\mathcal D_k G^{\rm reg}\bigl(x_\Omega,z(\tau')\bigr)\,\dd\tau'.
\label{eq:angular-history}
\end{equation}

\begin{figure}[t]
\includegraphics[width=\columnwidth]{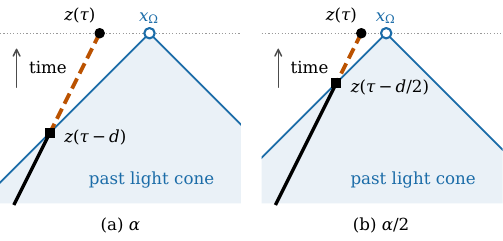}
\caption{As the field point $x_\Omega$ (open circle) approaches the
particle $z(\tau)$ (black dot) at fixed $t$ and $r$, its past light
cone intersects the worldline (square) ever closer to $z(\tau)$.
In the local static frame shown here, halving the angular offset
from (a) to (b) halves the proper duration $d$ of the dashed segment
outside the cone to leading order. After direct subtraction, the
integral of the smooth tail $V$ over this segment tends to zero.
The boundary term in the force also tends to zero because $V$
vanishes at coincidence. Thus we obtain the same local field and
force whether we first take $\Omega\to\Omega_0$ or
$\epsilon\to0^+$.}
\label{fig:angular-light-cone}
\end{figure}

The past light cone of $x_\Omega$ meets the worldline at
$z(\tau-d)$, where $d=d(\Omega)$ is the proper time from the
intersection to $z(\tau)$ (Fig.~\ref{fig:angular-light-cone}).
The events on the intervening segment are spacelike separated
from $x_\Omega$. After subtracting the Hadamard direct term,
the local Green function is $V\theta(-\sigma)$. Thus, on a short
interval of proper duration $\Delta\tau>d$, the local contribution
to the field as $\epsilon\to0^+$ is
\begin{equation}
\begin{aligned}
B_{\Phi,0}^{\rm loc}(\Omega)
&=\int_{\tau-\Delta\tau}^{\tau}
V\bigl(x_\Omega,z(\tau')\bigr)\theta(-\sigma)\,\dd\tau'\\
&=\int_{\tau-\Delta\tau}^{\tau-d(\Omega)}
V\bigl(x_\Omega,z(\tau')\bigr)\,\dd\tau'.
\end{aligned}
\label{eq:angular-local-field}
\end{equation}

The cutoff $d(\Omega)$ is set by the geometry. The regulator
$\epsilon$ in Eq.~\eqref{eq:angular-history} independently excludes
the last $\epsilon$ of proper time. With both cutoffs the upper
limit is
\begin{equation}
\tau-\max\{\epsilon,d(\Omega)\}.
\label{eq:angular-upper-limit}
\end{equation}
As $\Omega\to\Omega_0$, $d(\Omega)\to0$. Since $V$ is smooth,
the integral of $V$ over the excluded segment tends to zero whether
we take $\Omega\to\Omega_0$ or $\epsilon\to0^+$ first.
For the force, differentiating the step
function also gives a term on the moving light cone. This term
vanishes as the field point approaches the particle because $V$
vanishes at coincidence (Appendix~\ref{app:gaussian-summation}).
Thus the limiting history $B_{k,0}$ is continuous at $\Omega_0$,
where its value is $F_k$ by Eq.~\eqref{eq:nondirect-history}.

The Gaussian sum is a weighted angular average of $B_{k,0}$.
As $\lcut$ increases, the weight concentrates within an angle of
order $1/\lcut$ about $\Omega_0$, so the average tends to $F_k$.
Appendix~\ref{app:gaussian-summation} proves this for the circular
and eccentric bound geodesics considered here.
We can take $\epsilon\to0^+$ in each mode before summing or
after removing the filter. In both cases we sum at fixed $\lcut$
before taking $\lcut\to\infty$. Thus our prescription is
\begin{equation}
F_k=\lim_{\lcut\to\infty}
\left[\lim_{\lmax\to\infty}
F_{k,\mathrm{G}}(\lcut,\lmax)\right].
\label{eq:gaussian-summation-prescription}
\end{equation}
Removing the filter at fixed $\lmax$ would give the ordinary
partial sums, which fail to converge for the force components.

\begin{figure*}[t]
\includegraphics[width=\textwidth]{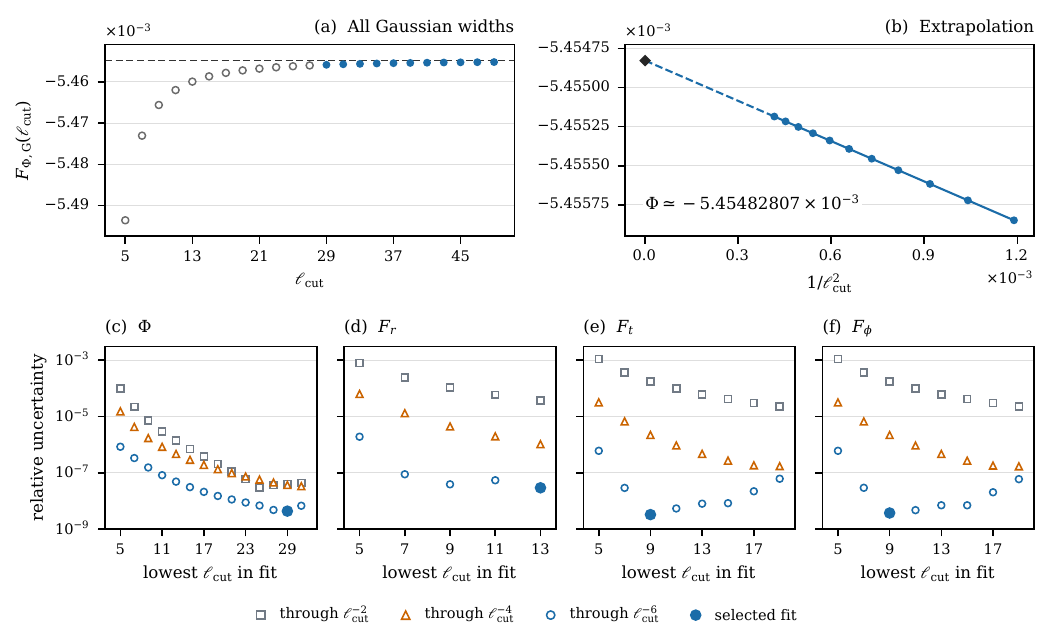}
\caption{Gaussian extrapolation on the circular orbit at $r=6M$
in units $M=q=1$. (a)~Self-field sums at $23$ Gaussian widths. Filled
circles mark the $11$ sums used in the selected fit. The horizontal
dashed line shows the extrapolated self-field. (b)~The same $11$
sums plotted against $1/\lcut^2$ on an expanded vertical scale.
The solid curve shows the fit through $\lcut^{-6}$ and the dashed
curve extends it to the intercept (diamond). (c)--(f)~Estimated
uncertainty in the intercept for each fit order [Eq.~\eqref{eq:extrap}]
and minimum Gaussian width $\lcut$, relative to the absolute value of
the selected intercept. The filled circle in each panel marks the fit
with the smallest uncertainty.}
\label{fig:gaussian-cutoff-dependence}
\end{figure*}

For $\lcut=5,7,9,\ldots$, we increase $\lmax$ until the sum
stabilizes. Each marker in Fig.~\ref{fig:gaussian-cutoff-dependence}(a)
gives one such sum for the self-field on the circular orbit at $r=6M$.
The remaining bias falls approximately as $\lcut^{-2}$.

The expansion of $e^{-(\ell/\lcut)^2}$ at fixed $\ell$ is not
uniform in $\ell$, so we cannot sum it term by term.
Expanding the angular average instead gives the bias through
order $\lcut^{-4}$ [Eq.~\eqref{eq:gaussian-bias}]. We fit the sums
to the form
\begin{equation}
F_{k,\mathrm{G}}(\lcut)\simeq F_k+\frac{a_2}{\lcut^2}
                      +\frac{a_4}{\lcut^4}+\cdots.
\label{eq:extrap}
\end{equation}
We include higher even powers empirically.
The intercept at $1/\lcut^2=0$ gives our estimate of $F_k$
[Fig.~\ref{fig:gaussian-cutoff-dependence}(b)]. For fixed fit order
and fixed ratios of the widths, the intercept is a fixed linear
combination of the sums whose weights add to one. It therefore
converges to $F_k$ as all the widths increase.

In an earlier worldline calculation,
Wardell \textit{et al.}~\cite{Wardell:2014kea} kept $\lcut$ proportional
to $\lmax$, so their Richardson extrapolation based on the leading term in \eqref{eq:extrap} to $1/\lmax=0$ also
took $1/\lcut$ to zero. We vary the two cutoffs independently and
apply a higher-order, adaptive Richardson extrapolation to the
converged sums $F_{k,\mathrm{G}}(\lcut)$.

A higher-order polynomial can fit the data more closely but give
a less reliable intercept. We therefore check how the intercept
varies with the order of the fit and the range of cutoffs.
For each observable we fit through $\lcut^{-2}$, $\lcut^{-4}$,
and $\lcut^{-6}$. At each fit order we start with all the available
points and repeat the fit as we raise the minimum Gaussian width from
$\lcut=5$ to $7$, then to $9$, and so on.

At larger $\lcut$ we expect the terms omitted from Eq.~\eqref{eq:extrap}
to contribute less, so excluding the smallest widths can improve the
extrapolation. The tradeoff is that fewer points remain to constrain
the intercept, and they span a narrower range of $1/\lcut^2$.

For each fit we check how much the intercept shifts when we
include higher powers through $\lcut^{-8}$ or omit the smallest or
largest Gaussian width in the fit. We take twice the largest shift as our estimate
of the uncertainty. We adaptively raise $\lcut$ and select the fit with the smallest estimated
uncertainty which falls under a set tolerance.
On the
circular orbit at $r=6M$ all four observables favor a fit through $\lcut^{-6}$
[Fig.~\ref{fig:gaussian-cutoff-dependence}(c)--(f)].  Table~\ref{tab:gaussian-phase}
gives the selected fitting ranges and the highest multipole used for each
observable.

With mode-sum regularization and higher-order parameters
(Sec.~\ref{sec:frequency-benchmarks}), the frequency-domain partial
sums stay within these tolerances of their final values from
$\ell=27$ for $\Phi$ and $\ell=32$ for $F_r$. Gaussian summation
requires modes through $\ell=220$ for $\Phi$ and $\ell=140$ for
$F_r$, about eight and four times as many modes.

The high modes are also the expensive ones. Construction time and
storage per mode grow faster than linearly with $\ell$
(Sec.~\ref{sec:spectral-cost}). In the $r=6M$ mode catalog through
$\ell=140$, the modes above $\ell=64$ account for more than $80\%$ of
the construction time and of the storage, and the modes from $141$
to $220$ that the self-field needs would, by the same scaling, roughly
triple both again. This cost persists however accurately the retarded
modes are computed. It is set by the summation method.

The Gaussian weights depend only on $\ell$ and $\lcut$, so they require
no knowledge of the phase advance per multipole. We can reduce the
number of modes needed by using the predicted advance
$\vartheta_{\rm edge}=\pi-\chi_\pi$ at the first caustic
[Eq.~\eqref{eq:support-edge-frequency}].

\subsection{The phase-advance filter}
\label{sec:phase-filter}

Once the partial sums resolve a few periods (Fig.~\ref{fig:windowed-mode-integrals}), we can use
$\vartheta_{\rm edge}$ to cancel the leading oscillation without
fitting its amplitude or phase.

We construct the filter in three steps. First, we derive the dependence
of the ordinary partial sums on the last angular degree $n$ included
in each sum. This dependence consists
of an oscillation with phase advance $\vartheta_{\rm edge}$ per multipole
and a smooth remainder, with only a few unknown constant coefficients.
Second, we choose weights on the partial sums to cancel the leading
oscillatory and smooth terms. Finally, we choose the angular cutoff
$\lmax$ at which the estimates from neighboring cutoffs and two
filter widths agree best.

\begin{figure*}[t]
\includegraphics[width=\textwidth]{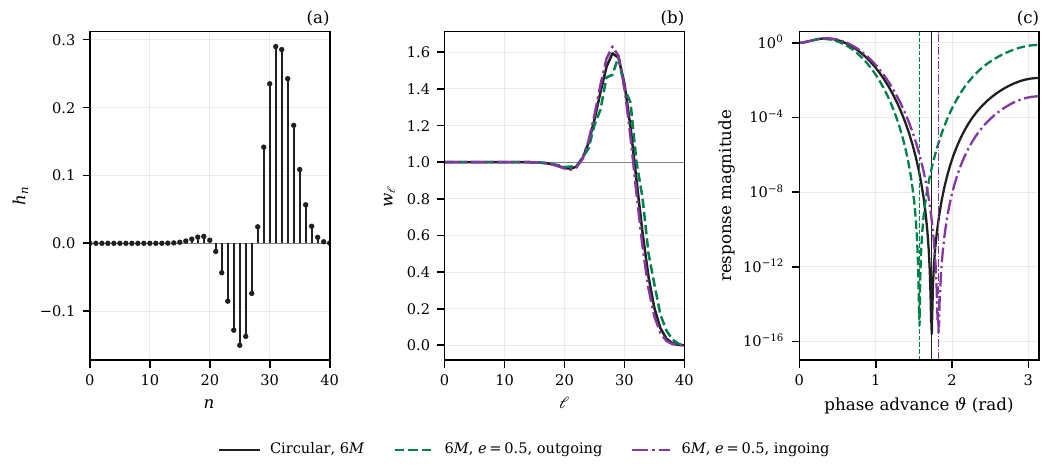}
\caption{The phase-advance filter for $\lmax=40$ and width $\rho=0.65$.
(a)~Weights $h_n$ on the partial sums for the circular orbit at $r=6M$.
(b)~Corresponding weights $w_\ell$ on the modes for three events at
$r=6M$. The weights equal one for the lowest modes, remain close to one
up to $\ell\approx20$, and fall to zero at $\lmax$. (c)~Response to
an oscillation in the partial sums as a function of its phase advance
per multipole $\vartheta$. Each curve equals one at $\vartheta=0$ and
has a deep, wide minimum at the predicted $\vartheta_{\rm edge}$ for
that event (thin vertical line).}
\label{fig:phase-filter-weights}
\end{figure*}

\subsubsection{Asymptotic form of the partial sums}

For each observable $k$, let $S_{k,n}=\sum_{\ell=0}^n F^{(\ell)}_k$
be the ordinary partial sum through multipole $n$. At large $\ell$,
two endpoints determine how the integrated modes depend on $\ell$ and
hence how the partial sums depend on $n$. The first caustic gives the
oscillation of Eq.~\eqref{eq:modal-asymptotic-model}
with $\vartheta=\vartheta_{\rm edge}$. Coincidence gives a weaker,
smooth contribution even though the integrand vanishes there. Later
wavefronts cross the history at interior points of the integral, where
the retarded modes are smooth, and do not contribute. We sum the two
contributions in turn and combine them in
Eq.~\eqref{eq:partial-sum-model}.

Consider first the edge. Summing the leading force oscillation
through $\ell=n$ gives a constant and a sine that oscillates with
$n$ [Eq.~\eqref{eq:edge-geometric-sum}]. The constant contributes
to $F_a$. In complex form the oscillating part is
\begin{equation}
\operatorname{Re}\!\Big[C_{a,0}\,e^{i(n+\frac12)\vartheta_{\rm edge}}\Big],
\qquad
C_{a,0}=\frac{\mathcal B_a e^{i\delta_a}}{1-e^{-i\vartheta_{\rm edge}}}.
\label{eq:edge-leading-coefficient}
\end{equation}
If the amplitude of an oscillating multipole falls as $L^{-q}$, the
oscillating part of the partial sum has the same phase advance per
multipole, with an amplitude given by a series in inverse powers of
$n+\tfrac12$ starting at $(n+\tfrac12)^{-q}$. For the self-field
multipoles the amplitude falls as $1/L$, so the series begins at
$(n+\tfrac12)^{-1}$ with
leading coefficient
$C_{\Phi,1}=A_\Phi e^{i\delta_\Phi}/(1-e^{-i\vartheta_{\rm edge}})$. The
corrections to Eqs.~\eqref{eq:scalar-edge-asymptotic}
and~\eqref{eq:modal-phase-derivative} carry further inverse powers of
$L$ and contribute to the same series. We denote by $C_{k,q}$ the complex
coefficient of $(n+\tfrac12)^{-q}$.

Next consider coincidence. In the retarded modes this endpoint
supplies the terms of Eq.~\eqref{eq:mode-sum-parameters} that grow with
$\ell$ or are constant. Barack and Ori first obtained these parameters
in this way, by integrating each mode of the Green function over a
lookback of order $1/L$~\cite{Barack:1999wf,Barack:2000eh}. Subtracting the direct
modes makes the integrand vanish at coincidence and removes those
terms, but a weaker contribution survives. The integrand rises from zero as a power of the
lookback, and within a lookback of order $1/L$ both phases
$L(\eta\pm\chi)$ remain small, so the integral over that interval is not
cancelled by oscillation. It gives each multipole a smooth part that
falls as an inverse power of $\ell$,
\begin{equation}
F^{(\ell)}_{k,\mathrm{smooth}}
=\sum_{j}\frac{a_{k,j}}{\prod_{i=1}^{j}\big(L^2-i^2\big)}.
\label{eq:smooth-modal-part}
\end{equation}
These are the functions of $\ell$ that appear as higher-order terms in
mode-sum regularization (Sec.~\ref{sec:mode-sum}); the $j=1$ function,
for example, is $4/[(2\ell-1)(2\ell+3)]$. Each sums to zero over all
$\ell$, so its partial sum is minus the remainder of the series beyond
$n$,
\begin{equation}
\sum_{\ell=0}^{n}\frac{1}{\prod_{i=1}^{j}\big(L^2-i^2\big)}=-T_j(n),
\end{equation}
with the closed form
\begin{equation}
T_j(n)=\frac{n+1}{(2j-1)\prod_{i=-j}^{j-1}\big(n+\tfrac32+i\big)}
\sim\frac{n^{-(2j-1)}}{2j-1}.
\label{eq:smooth-remainder}
\end{equation}

We determine which terms of Eq.~\eqref{eq:smooth-modal-part} are present
by measurement. The weights constructed below cancel the oscillation and
the smooth remainder separately. Applying only the part that cancels the
oscillation, a weighted average of neighboring partial sums
[Eq.~\eqref{eq:notch}], and subtracting the value of the complete filter
isolates the smooth remainder. At $r=6M$ the remainder of the self-field
falls approximately as $n^{-5}$, the rate of $T_3$. A fit to $T_3$ alone
reproduces it to one percent, and a fit to $T_3$ and $T_4$ to two parts
in $10^4$. The dissipative components show no smooth remainder above
$10^{-11}$ in units $M=q=1$. With the sharp window the smooth part
therefore begins at $j=3$.

Combining the two contributions gives the asymptotic model
\begin{equation}
\begin{split}
S_{k,n}={}&F_k-\sum_{j\ge3}a_{k,j}\,T_j(n)\\
&+\operatorname{Re}\!\Big[e^{i(n+\frac12)\vartheta_{\rm edge}}
\sum_{q\ge q_0}\frac{C_{k,q}}{(n+\frac12)^{q}}\Big],
\end{split}
\label{eq:partial-sum-model}
\end{equation}
where $q_0=0$ for the force components and $q_0=1$ for the self-field.
The filter estimates $F_k$ without fitting the coefficients $a_{k,j}$ and
$C_{k,q}$, using only the phase advance per multipole $\vartheta_{\rm edge}$,
the powers of $n+\tfrac12$, and the shapes $T_j(n)$, all of which are
known in advance.

\subsubsection{Construction of the filter weights}

For a given angular cutoff $\lmax$, we apply weights $h_n$ to the
partial sums $S_{k,n}$ with $n_0\le n\le\lmax$. Interchanging the sums
gives the corresponding weights $w_\ell$ on the integrated multipoles,
\begin{equation}
\begin{split}
F_k&\simeq\sum_{n=n_0}^{\lmax}h_n\,S_{k,n}
=\sum_{\ell=0}^{\lmax}w_\ell\,F^{(\ell)}_k,\\
w_\ell&=\sum_{n=\max(\ell,n_0)}^{\lmax}h_n.
\end{split}
\label{eq:phase-filter-average}
\end{equation}
Applied to Eq.~\eqref{eq:partial-sum-model}, the average returns $F_k$
if the weights satisfy
\begin{align}
\sum_n h_n&=1,\label{eq:filter-normalization}\\
\sum_n h_n\,T_j(n)&=0,\qquad j=3,4,\label{eq:filter-tails}\\
\sum_n h_n\,(n+\tfrac12)^{-q}e^{in\vartheta_{\rm edge}}&=0
\label{eq:filter-notch}
\end{align}
for every power $q$ present. The normalization preserves a constant
sequence of partial sums. A summation method is called regular if it
preserves the limit of every convergent sequence of partial
sums~\cite{Hardy1949}.
For this to hold as $\lmax$ increases, it suffices that the normalized
weights tend to zero at each fixed $n$ and that $\sum_n|h_n|$ remain
bounded. This sum also bounds the amplification of numerical errors
in the partial sums.

The simplest average that annihilates a pure oscillation uses three
consecutive partial sums,
\begin{equation}
(\mathcal K S_k)_n=
\frac{S_{k,n}-2\cos\vartheta_{\rm edge}\,S_{k,n+1}+S_{k,n+2}}
{2\,(1-\cos\vartheta_{\rm edge})}.
\label{eq:notch}
\end{equation}
For $S_{k,n}=F_k+C\cos(n\vartheta_{\rm edge}+\beta)$ the outer two terms
add to $2F_k+2C\cos\vartheta_{\rm edge}\cos[(n+1)\vartheta_{\rm
  edge}+\beta]$, the middle term cancels the oscillating part, and the
average returns $F_k$. By analogy with a filter that rejects a single
frequency, we call $\mathcal K$ a notch.

\begin{figure*}[t]
\includegraphics[width=\textwidth]{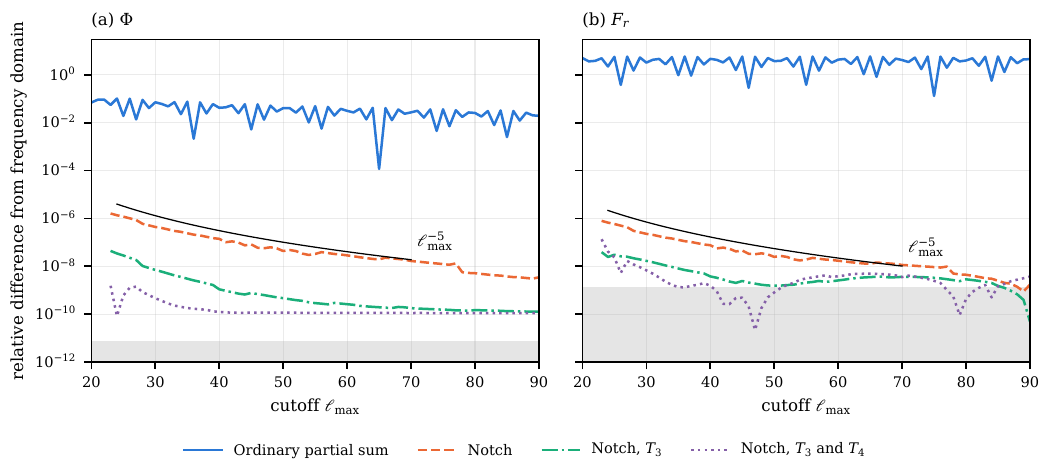}
\caption{Relative difference from the frequency-domain value on the
circular orbit at $r=6M$ as we add the ingredients of the phase-advance filter
one at a time, for (a)~the self-field and (b)~the radial force. At each
cutoff $\lmax$, we use a single set of weights per curve with $\rho=0.65$.
The shaded band shows the convergence spread of the frequency-domain
reference, and the thin line is proportional to $\lmax^{-5}$. The dotted
curve is the complete filter.}
\label{fig:phase-filter-ablation}
\end{figure*}

Four modifications turn the notch into a usable filter. First, the
amplitude in Eq.~\eqref{eq:partial-sum-model} varies slowly with $n$.
Applying the notch $R$ times removes every oscillation whose amplitude
is a polynomial in $n$ of degree below $R$, and a smooth amplitude is
well approximated by such a polynomial across the span of the weights.
We take $R\simeq\rho\lmax/2$ with $\rho=0.5$ or $0.65$, so that the
repeated notch spans a fixed fraction of the available range. Second,
multiplying the weights by $(n+\tfrac12)^b$ shifts every power, so that
the repeated notch removes the amplitudes $(n+\tfrac12)^{-q}$ exactly
for $q=0,1,\ldots,b$. Third, because the repeated notch occupies only
part of the range $n_0\le n\le \lmax$, we slide it across the rest and
average the copies with smooth outer weights. These outer weights are
fixed by three linear conditions, the
normalization~\eqref{eq:filter-normalization} and the two conditions on
the smooth remainder~\eqref{eq:filter-tails}, so the unknown coefficients $a_{k,3}$
and $a_{k,4}$ never enter. Finally, to limit the amplification of
numerical errors, we discard any exponent $b$ with $\sum_n|h_n|>4$
and keep the one with the smallest
response to a set of test oscillations with amplitudes
$(n+\tfrac12)^{-q}$. For $R=b+1$ and without the outer average, the
weighted repeated notch is the $\mathcal H$ transformation that Homeier
introduced to accelerate the convergence of Fourier
series~\cite{Homeier1992,Homeier2000}, a sequence transformation of
Levin type~\cite{Sidi2003}.

When $\vartheta_{\rm edge}<\pi/2$, the three points of the notch are
instead spaced by a stride of about $\pi/(2\vartheta_{\rm edge})$
partial sums, a quarter period apart, which keeps the three weights from
changing sign. All orbits in this paper have
$\vartheta_{\rm edge}\ge\pi/2$ and use consecutive sums.

Figure~\ref{fig:phase-filter-weights} shows the filter for $\lmax=40$. On
the circular orbit at $r=6M$, the notch is repeated $13$ times, the
weights have $\sum_n|h_n|=2.26$, and the response at
$\vartheta_{\rm edge}$ is at roundoff level. The minimum is wide enough
that even an error of $0.05$~rad in the phase advance per multipole
would leave the oscillation suppressed by ten orders of magnitude.
We know $\vartheta_{\rm edge}$ much more accurately from the angular
separation at the first caustic. The weights
depend only on $\vartheta_{\rm edge}$, the cutoff $\lmax$, and
the width $\rho$, and not on any computed mode or reference value. Since
the lowest modes carry weight one, the filter leaves them untouched and
acts only on how the series is truncated.

\subsubsection{Choice of angular cutoff}

We choose $\lmax$ by checking how much the estimate of $F_k$ changes
with the angular cutoff $\lmax$ and the filter width $\rho$. For each candidate $\lmax$, we
compare the estimates at both widths over a range of neighboring cutoffs
that extends at least one oscillation period $2\pi/\vartheta_{\rm edge}$
to either side. A residual oscillation would change the estimate across
a period, while a residual smooth remainder would change it between the
widths. For each observable we select the cutoff at which the estimates
agree best and average over both widths and a few nearby cutoffs.
The resulting weights on the modes are independent of the reference value.

We need enough modes above $\ell=12$ to cover two oscillation periods
and the additional range of neighboring cutoffs. For the orbits considered
here, this requires modes through at least $\ell=31$. The tables below
report the highest multipole used in the full range of cutoffs tested.

\subsection{Comparison of the regularizations}
\label{sec:phase-filter-results}

In Fig.~\ref{fig:phase-filter-ablation} we assemble the filter step by
step on the circular orbit at $r=6M$. At every cutoff, the ordinary
partial sum is wrong by a few percent in the self-field and by a
factor of order one in the forces. The repeated notch alone brings the
conservative pair $\Phi$ and $F_r$ to $10^{-7}$ at $\lmax=40$,
and the remaining error falls as $\lmax^{-5}$, the rate of the smooth
remainder $T_3$. Constraining $T_3$ gains one to two further orders of
magnitude, and constraining $T_4$ as well reaches the floor set by the
accuracy of the modes. Because the dissipative pair has no smooth
remainder, the notch alone already brings it to $10^{-9}$.

\begin{table*}[t]
\caption{Gaussian extrapolation and the phase-advance filter applied to the
same regularized modes at three events at $r=6M$ and compared with the
same frequency-domain (FD) references. The $\lcut$ range gives the
smallest and largest Gaussian widths in the selected fit. The circular rows
use the fits in Fig.~\ref{fig:gaussian-cutoff-dependence}.
For the phase-advance filter, $\lmax$ includes the additional modes used to
check neighboring cutoffs.
We report the absolute difference $|D|$ from each FD value
relative to $|F_{\rm FD}|$. The last column gives the relative
spread of the FD value as we vary its numerical controls.}
\label{tab:gaussian-phase}
\setlength{\tabcolsep}{6pt}
\begin{tabular}{@{}l l r r r r r r@{}}
\toprule
 & & \multicolumn{3}{c}{Gaussian extrapolation} & \multicolumn{2}{c}{Phase-advance filter} & \\
\cmidrule(lr){3-5}\cmidrule(lr){6-7}
Event & & $\lcut$ range & $\lmax$ & $|D|/|F_{\rm FD}|$ & $\lmax$ & $|D|/|F_{\rm FD}|$ & FD spread \\
\midrule
Circular, $6M$ & $\Phi$ & 29--49 & 220 & $3.4\times10^{-9}$ & 63 & $1.1\times10^{-10}$ & $7.4\times10^{-12}$ \\
 & $F_t$ & 9--37 & 170 & $1.1\times10^{-9}$ & 42 & $6.2\times10^{-10}$ & $6.8\times10^{-12}$ \\
 & $F_r$ & 13--31 & 140 & $3.5\times10^{-8}$ & 48 & $6.0\times10^{-10}$ & $1.4\times10^{-9}$ \\
 & $F_\phi$ & 9--37 & 170 & $1.3\times10^{-9}$ & 61 & $4.2\times10^{-11}$ & $6.8\times10^{-12}$ \\
\addlinespace
$6M$, $e=0.5$, outgoing & $\Phi$ & 13--31 & 140 & $6.2\times10^{-8}$ & 63 & $3.3\times10^{-9}$ & $9.1\times10^{-9}$ \\
 & $F_t$ & 13--31 & 140 & $5.4\times10^{-8}$ & 50 & $6.2\times10^{-8}$ & $8.5\times10^{-8}$ \\
 & $F_r$ & 13--31 & 140 & $1.1\times10^{-7}$ & 49 & $4.1\times10^{-8}$ & $9.1\times10^{-7}$ \\
 & $F_\phi$ & 13--31 & 140 & $3.0\times10^{-8}$ & 59 & $7.0\times10^{-8}$ & $7.6\times10^{-8}$ \\
\addlinespace
$6M$, $e=0.5$, ingoing & $\Phi$ & 13--31 & 140 & $1.5\times10^{-7}$ & 58 & $7.8\times10^{-9}$ & $2.2\times10^{-8}$ \\
 & $F_t$ & 13--31 & 140 & $3.4\times10^{-7}$ & 54 & $3.9\times10^{-7}$ & $5.2\times10^{-7}$ \\
 & $F_r$ & 13--31 & 140 & $1.3\times10^{-7}$ & 57 & $3.0\times10^{-8}$ & $8.2\times10^{-7}$ \\
 & $F_\phi$ & 13--31 & 140 & $5.6\times10^{-8}$ & 61 & $1.3\times10^{-7}$ & $1.4\times10^{-7}$ \\
\bottomrule
\end{tabular}

\end{table*}

In Table~\ref{tab:gaussian-phase} we compare the two summation methods
on the circular orbit and at the two crossings of $r=6M$ by the
eccentric geodesic with $(p,e)=(7.2,0.5)$. Both methods act on the
same completed modes. For the force components the ordinary partial
sums fail to converge, so regularity alone does not imply that the two
methods agree. We find that they agree for all four observables within
the accuracy of the Gaussian extrapolation. The phase-advance filter
uses modes only through $\ell=42$ to $63$, whereas the Gaussian
extrapolation needs $140$ to $220$. On the circular orbit the
phase-advance filter is closer to the frequency-domain value in every component, by
a factor of nearly sixty in $F_r$. At each eccentric crossing it
places all four components inside the spread of the reference.
Supplying only the modes through $\ell=40$ leaves the eccentric values
unchanged at the level of that spread, and the circular values stay
within $3\times10^{-9}$.

Needing far fewer $\ell$ modes reduces both compute and storage costs.
Building the three fields of the $r=6M$ catalog through $\ell=64$
takes five to six times less processor time and storage than through
$\ell=140$, and stopping at $\ell=40$ roughly halves both again
(Fig.~\ref{fig:retarded-catalog-cost}). On the circular orbit,
evaluating the self-force at one event takes fifteen times as long
with modes through $\ell=220$ as with modes through $\ell=64$
(Sec.~\ref{sec:cost}). The filter itself adds little to this cost,
since computing its weights takes only tens of milliseconds.

With the phase-advance filter, regularizing the Green function before
integration needs about as many multipoles as a frequency-domain
calculation with mode-sum regularization at similar accuracy, and it
needs no regularization parameters specific to the worldline. We
summarize the four prescriptions in
Table~\ref{tab:regularization-choices}. Of the three that regularize
before integration, the phase-advance filter is the most accurate and needs
the fewest modes. We therefore use it, applied to completed modes
through $\ell=64$, for the validation in Sec.~\ref{sec:validation}.

\begin{table*}[t]
\caption{Routes from a single catalog of retarded Green-function modes
to the regularized self-field and self-force. The first three
prescriptions regularize the Green function before worldline
integration and differ in how they evaluate the resulting angular sum.
The last integrates the retarded modes first and then subtracts their
singular contributions. The last column gives the highest multipole
used on the circular orbit at $r=6M$. For the mode sum, this is the
lowest multipole from which the frequency-domain partial sums of
$\Phi$ and $F_r$ stay within $10^{-8}$ and $10^{-7}$ of their
final values.}
\label{tab:regularization-choices}
\begin{ruledtabular}
\begin{tabular}{p{0.27\textwidth}p{0.52\textwidth}p{0.13\textwidth}}
Prescription & Construction of the angular sum & Modes used \\
\colrule
Sharp window, Gaussian filter &
Integrate $g^{\rm ret}_\ell-g^{\rm d}_\ell$ and its field-point derivatives.
Apply Gaussian weights to the oscillatory modes~\cite{Casals:2019heg,OToole:2020ejc}
and extrapolate to zero filter bias (Sec.~\ref{sec:gaussian-summation}). &
$140$--$220$ \\[3pt]
Smooth window, ordinary sum &
Integrate $g^{\rm ret}_\ell-Wg^{\rm d}_\ell$ and its field-point derivatives,
including derivatives of $W$. Sum the resulting modes with unit
weights [Eq.~\eqref{eq:windowed-partial-sums}]. & $\gtrsim100$ \\[3pt]
Sharp window, phase-advance filter &
Integrate $g^{\rm ret}_\ell-g^{\rm d}_\ell$ and its field-point derivatives.
Apply weights built from the phase advance per multipole $\vartheta_{\rm edge}$
(Sec.~\ref{sec:phase-filter}). & $40$--$64$ \\[3pt]
Mode-sum regularization &
Integrate each retarded mode. For the force, average the two radial
limits. Subtract the analytic regularization parameters of the
worldline and sum the remainders with unit
weights~\cite{Barack:2002mha,Heffernan:2012su}
(Sec.~\ref{sec:mode-sum}). & $27$--$32$ \\
\end{tabular}
\end{ruledtabular}
\end{table*}

\section{Accuracy and cost on circular and eccentric orbits}
\label{sec:validation}

The methods described above evaluate the self-force on general
particle histories, including circular and eccentric geodesics and
nongeodesic motion. The preceding sections checked the numerical
convergence of each step of the calculation, and
Sec.~\ref{sec:retarded-validation} tested the retarded multipoles
against the circular identity and a frequency-domain calculation before
any regularization (Fig.~\ref{fig:retarded-mode-comparison}). In this
section we compare the regularized, summed observables with independent
calculations and published results, before applying the method to more
general orbits.

\subsection{Comparison of self-field and self-force values}
\label{sec:frequency-benchmarks}

We evaluate the self-field $\Phi$ and the covariant self-force
components $F_t$, $F_r$, and $F_\phi$ on the circular geodesic at
$r=6M$ and on the eccentric geodesic with
$(p,e)=(7.2,0.5)$~\cite{Haas:2007kz} at its
outgoing and ingoing crossings of the same radius. For all three
events we subtract the direct modes over the full first branch and
apply the phase-advance filter of Sec.~\ref{sec:phase-filter} to the
completed self-field and force multipoles through $\ell=64$.

\begin{figure}[t]
\includegraphics[width=\columnwidth]{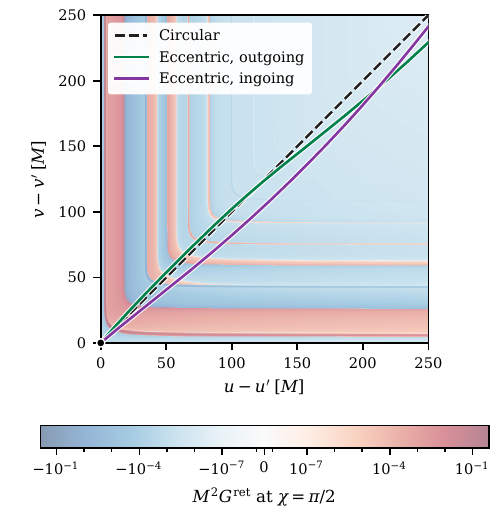}
\caption{Past histories used for validation, projected onto the
null-coordinate plane of the solved domain (the angular motion is
projected out). The black dot marks the common field event at $r=6M$.
The circular history follows the diagonal, and the two eccentric
histories end at the outgoing and ingoing crossings of the
$(p,e)=(7.2,0.5)$ orbit. Lookback increases away from the origin.
For illustration, the background shows the filtered retarded Green
function at fixed $\chi=\pi/2$, as in Fig.~\ref{fig:green}(b), with
$\lmax=130$ and $\lcut=25$.}
\label{fig:benchmark-histories}
\end{figure}

Figure~\ref{fig:benchmark-histories} shows these three past histories
projected onto the null-coordinate domain that supplies our convolution
data. On the scale of this domain, both eccentric histories stay close
to the circular diagonal. The stored Green-function data cover a much
larger part of the past light cone, so they can be reused for a wider
range of eccentric orbits through the same field radius.

Frequency-domain methods provide the most accurate benchmarks for these
periodic orbits. We compare our results with independent mode sums
computed with \texttt{pybhpt}~\cite{NasipakPybhpt,Nasipak:2022xjh} and, where
available, with published mode-sum
results~\cite{Warburton:2013lea,Haas:2006ne}.

We also compare with the earlier Green-function results in Table~I
of Wardell \textit{et al.}~\cite{Wardell:2014kea} and Table~I of O'Toole,
Ottewill, and Wardell~\cite{OToole:2020ejc}. The former evolves Gaussian
initial data, and the latter uses a characteristic formulation, as we
do here, but discretized with finite differences. Both report all four
observables on the circular orbit and at the outgoing eccentric
crossing, and we compare their published values and the present results
with the same frequency-domain benchmarks.

\subsubsection{Circular orbit}

\begin{figure*}[t]
\includegraphics[width=\textwidth]{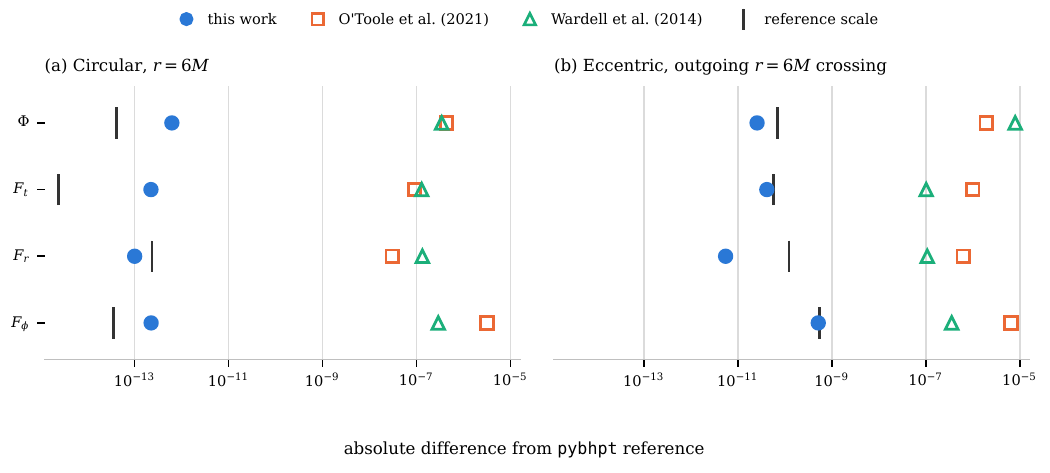}
\caption{Absolute differences between three Green-function
calculations at $r=6M$ and the \texttt{pybhpt} frequency-domain
references.
(a) Circular geodesic, with the reference summed through
$\ell=90$.
(b) Outgoing crossing of the $(p,e)=(7.2,0.5)$ eccentric
geodesic.
Vertical ticks mark the largest absolute change in each reference under
the convergence checks described for Tables~\ref{tab:benchmark}
and~\ref{tab:eccentric-benchmark}. Differences are scaled by $M/q$ for
the field, $M^2/q^2$ for $F_t$ and $F_r$, and $M/q^2$ for $F_\phi$.}
\label{fig:literature}
\end{figure*}

\begin{table*}[t]
\caption{Self-field and covariant self-force on the circular geodesic
at $r=6M$, in units $M=q=1$, summed with the phase-advance filter of
Sec.~\ref{sec:phase-filter}. The column ``$\ell$ used'' gives the
highest multipole used for each component, including the modes needed to
check neighboring cutoffs. All four references come from the same independent
\texttt{pybhpt} frequency-domain sum through $\ell=90$, and the last
column gives the relative spread of that reference under changes to its
own numerical controls. The last row tests the exact circular identity,
with the relative residual measured against $|F_t|$.}
\label{tab:benchmark}
\begin{ruledtabular}
\begin{tabular}{lrrrrr}
 & this work & $\ell$ used & frequency domain & rel.\ diff./residual & reference spread \\
\colrule
$\Phi$ & $-5.4548280520\times10^{-3}$ & 63 & $-5.4548280514\times10^{-3}$ & $1.1\times10^{-10}$ & $7.4\times10^{-12}$ \\
$F_t$ & $+3.6090725486\times10^{-4}$ & 42 & $+3.6090725463\times10^{-4}$ & $6.2\times10^{-10}$ & $6.8\times10^{-12}$ \\
$F_r$ & $+1.6772834004\times10^{-4}$ & 48 & $+1.6772834014\times10^{-4}$ & $6.0\times10^{-10}$ & $1.4\times10^{-9}$ \\
$F_\phi$ & $-5.3042317101\times10^{-3}$ & 61 & $-5.3042317099\times10^{-3}$ & $4.2\times10^{-11}$ & $6.8\times10^{-12}$ \\
\colrule
$|F_t+\Omega F_\phi|$ & $2.07\times10^{-13}$ & 61 & $0$ (exact) & $5.7\times10^{-10}$ & \textemdash \\
\end{tabular}
\end{ruledtabular}

\end{table*}

In Table~\ref{tab:benchmark}, the four observables agree with the
frequency-domain values to relative differences between
$4\times10^{-11}$ and $6\times10^{-10}$. The filter uses modes through
$\ell=42$ for $F_t$ and through $\ell=63$ for $\Phi$. The last column
of the table gives the spread of each reference, which is the largest
change in its value when the radial solver is switched or the mode
ceiling is moved from $90$ to $72$ or $100$. For $F_r$, our difference
lies within that spread. As Fig.~\ref{fig:literature}(a) shows, the
present values are closer to the reference than both earlier
Green-function calculations by more than five orders of magnitude in
every component. For comparison, Table~\ref{tab:gaussian-phase} gives
the Gaussian extrapolation of the same modes.

The last row of Table~\ref{tab:benchmark} is an internal test. The
helical symmetry used mode by mode in Sec.~\ref{sec:retarded-validation}
[Eq.~\eqref{eq:modal-circular-balance}] also holds for the regular
field, so the summed forces satisfy $F_t+\Omega F_\phi=0$. Our values
leave a residual of $6\times10^{-10}$ of $|F_t|$, comparable to the
difference between our $F_t$ and its frequency-domain value. The values
tabulated in the two earlier Green-function
calculations~\cite{Wardell:2014kea,OToole:2020ejc} leave residuals of a few
parts in $10^{4}$. The frequency-domain code builds both components
from the same mode amplitude, so its values satisfy the identity by
construction.

On the circular orbit, we compute the benchmark values with
\texttt{pybhpt} by averaging the two one-sided radial derivatives and
applying Schwarzschild mode-sum regularization through order six to
$\Phi$ and $F_r$
\cite{Heffernan:2012su,BHPTRegularizationParameters}. The
dissipative components $F_t$ and $F_\phi$ converge without
regularization.

Published values of the same quantities are available from Warburton
and Wardell~\cite{Warburton:2013lea} for the field magnitude and
radial force, and from Haas and Poisson~\cite{Haas:2006ne} for the
dissipative components. Their mode truncation and reported precision
limit the accuracy of these comparisons, so we use the more tightly
converged \texttt{pybhpt} sums as benchmarks. Within their accuracy,
the published values are consistent with these benchmarks. Truncating
the frequency-domain sum to the 30 modes used by Warburton and Wardell
gives close agreement with their values, and the dissipative components
agree with Haas and Poisson to within one unit in their last printed
digit.

\begin{table*}[t]
\caption{Self-field and covariant self-force for the $(p,e)=(7.2,0.5)$
geodesic at its two crossings of $r=6M$ (Fig.~\ref{fig:benchmark-histories}), in units $M=q=1$.
The columns are as in Table~\ref{tab:benchmark}, with frequency-domain
sums through $\ell=28$.
The last column lists the values from Table~I of
Ref.~\cite{OToole:2020ejc}, which reports the outgoing crossing.}
\label{tab:eccentric-benchmark}
\begin{ruledtabular}
\begin{tabular}{llrrrrrr}
Crossing & Observable & this work & $\ell$ used & frequency domain & rel.\ diff. & reference spread & Ref.~\cite{OToole:2020ejc} \\
\colrule
Outgoing & $\Phi$ & $-7.7172960\times10^{-3}$ & 63 & $-7.7172961\times10^{-3}$ & $3.3\times10^{-9}$ & $9.1\times10^{-9}$ & $-7.71922\times10^{-3}$ \\
 & $F_t$ & $+6.6534215\times10^{-4}$ & 50 & $+6.6534219\times10^{-4}$ & $6.2\times10^{-8}$ & $8.5\times10^{-8}$ & $+6.6633\times10^{-4}$ \\
 & $F_r$ & $+1.3462364\times10^{-4}$ & 49 & $+1.3462364\times10^{-4}$ & $4.1\times10^{-8}$ & $9.1\times10^{-7}$ & $+1.34\times10^{-4}$ \\
 & $F_\phi$ & $-7.2805270\times10^{-3}$ & 59 & $-7.2805275\times10^{-3}$ & $7.0\times10^{-8}$ & $7.6\times10^{-8}$ & $-7.28699\times10^{-3}$ \\
\colrule
Ingoing & $\Phi$ & $-3.2357222\times10^{-3}$ & 58 & $-3.2357223\times10^{-3}$ & $7.8\times10^{-9}$ & $2.2\times10^{-8}$ & \textemdash \\
 & $F_t$ & $+1.0761115\times10^{-4}$ & 54 & $+1.0761110\times10^{-4}$ & $3.9\times10^{-7}$ & $5.2\times10^{-7}$ & \textemdash \\
 & $F_r$ & $+1.4942409\times10^{-4}$ & 57 & $+1.4942408\times10^{-4}$ & $3.0\times10^{-8}$ & $8.2\times10^{-7}$ & \textemdash \\
 & $F_\phi$ & $-3.9914969\times10^{-3}$ & 61 & $-3.9914964\times10^{-3}$ & $1.3\times10^{-7}$ & $1.4\times10^{-7}$ & \textemdash \\
\end{tabular}
\end{ruledtabular}

\end{table*}

\subsubsection{Eccentric orbit}

At the eccentric crossings, all eight values lie within the spread of
their frequency-domain references
(Table~\ref{tab:eccentric-benchmark}). The relative differences range
from $3\times10^{-9}$ for the self-field at the outgoing crossing to
$4\times10^{-7}$ for $F_t$ at the ingoing crossing, where the reference
itself is uncertain at the level of $5\times10^{-7}$. The accuracy of
the references therefore limits this comparison. At the outgoing
crossing, where published Green-function results are available, the
present values are closer to the reference than both earlier
calculations by more than two orders of magnitude in all four
observables (Fig.~\ref{fig:literature}(b)).

The eccentric \texttt{pybhpt} calculation evaluates extended
homogeneous solutions~\cite{Barack:2008ms} at each crossing and applies the regularization
parameters through order six to the inner radial limit. At each angular
degree $\ell$ and azimuthal number $m$, the index $n$ labels Fourier
harmonics of the radial motion. We include multipoles through $\ell=28$
and radial harmonics through $|n|=180$. We check convergence by varying
both limits, the source resolution,
and the radial solver, and we take the largest resulting change in each
value as its spread in Table~\ref{tab:eccentric-benchmark}.

\subsection{Cost of evaluating the self-force at one event}
\label{sec:cost}

For the circular orbit at $r=6M$, we timed the Green-function and
frequency-domain calculations of the four observables in
Table~\ref{tab:benchmark} on the same Intel Core i7-11800H processor.
All wall times are medians of three runs.

With modes through $\ell=64$ and the phase-advance filter, evaluating the four
observables at one event from the stored Green function takes under two
seconds in a single process (Table~\ref{tab:extraction-cost}). For each
$\ell$, we integrate all four components on a common set of worldline
nodes using the adaptive quadrature of Sec.~\ref{sec:retarded-modes},
which raises the order on only a handful of the roughly ten thousand
subintervals. The timing includes loading the endpoint map, the van Vleck
amplitude and its logarithmic derivatives, adding the late-time tails,
and evaluating the filter weights. Each
$r=6M$ crossing of the eccentric orbit takes slightly longer.
Truncating the sums at $\ell=40$, which keeps the circular values
within $3\times10^{-9}$ of their references
(Sec.~\ref{sec:phase-filter-results}), roughly halves both times.

\begin{table}[t]
\caption{Wall time to compute the four observables at $r=6M$ on the
circular orbit and at either crossing of the eccentric orbit with
$(p,e)=(7.2,0.5)$. The Green-function calculations read the stored modes
in a single process, and the frequency-domain calculation runs on four
workers. Times are medians of three runs.}
\label{tab:extraction-cost}
\begin{ruledtabular}
\begin{tabular}{lcrr}
Calculation & Modes &
\multicolumn{2}{c}{Wall time (s)} \\
 & through & Circular & Eccentric \\
\colrule
Phase-advance filter & $64$ & $1.6$ & $2.2$ \\
Phase-advance filter & $40$ & $0.8$ & $1.2$ \\
Gaussian extrapolation & $220$ & $24.2$ & \\
Frequency domain & $90$ & $0.60$ & \\
\end{tabular}
\end{ruledtabular}
\end{table}

Through $\ell=90$, the frequency-domain calculation takes a little over
half a second on four workers, including the orbit-specific radial
solves, regularization, and summation. For this orbit it is therefore
about three times faster in wall time than the single-process
Green-function calculation, while the two use about the same total
processor time. We extend this comparison to eccentric orbits in
Sec.~\ref{sec:eccentricity}. Warburton and
Barack~\cite{Warburton:2010eq,Warburton:2011hp} likewise report a cost of seconds per
circular radius in their implementation.

\begin{table}[t]
\caption{Cost of the unweighted mode sums for $F_t$ and $F_\phi$ on
the $r=6M$ circular orbit. For each relative tolerance, $\lmax$ is
the first cutoff at which both sums agree with their $\lmax=90$
frequency-domain references to that tolerance. Times are medians of
three four-worker runs that compute both forces together at the given
cutoff, including worker startup and summation. The Green-function
calculation reads the stored modes, integrates the two force components,
and adds the low-mode tails and the temporal coincidence term
$(2\ell+1)/(72\sqrt{2})$ in units $M=q=1$. The frequency-domain time
includes the orbit-specific radial solves.}
\label{tab:circular-dissipative-cost}
\begin{ruledtabular}
\begin{tabular}{crrr}
Tolerance & $\lmax$ &
\multicolumn{2}{c}{Wall time (ms)} \\
 & & Green function & Frequency domain \\
\colrule
$10^{-4}$ & 9 & 121 & 12.8 \\
$10^{-6}$ & 13 & 148 & 12.3 \\
$10^{-8}$ & 17 & 164 & 11.9 \\
$10^{-9}$ & 19 & 171 & 13.5 \\
\end{tabular}
\end{ruledtabular}
\end{table}

On circular orbits, the retarded modes of the dissipative components
can be summed directly. Table~\ref{tab:circular-dissipative-cost} gives
the cost of these sums at four relative tolerances.
The Gaussian extrapolation of Sec.~\ref{sec:gaussian-summation} is
more expensive at every stage. On the same orbit, its sums require
modes through $\ell=220$ and about ten times as many quadrature nodes.
In a single process, integrating these modes takes fifteen times as long
as integrating the modes needed for the phase-advance filter and about $40$ times
as long as the frequency-domain calculation. Once the mode integrals are stored,
however, summing them requires only scalar arithmetic and takes
milliseconds. We discuss reuse of the stored Green function across
worldlines in Sec.~\ref{sec:reuse}.

\section{Extending the Green function to a range of field radii}
\label{sec:reuse}

All results so far are for a single field radius. A catalog solved at
a fixed $r$ applies to every worldline that passes through that radius,
at any eccentricity and on either radial branch, as the three histories
of Fig.~\ref{fig:benchmark-histories} illustrate. Computing the force
along an orbit, or along an evolving trajectory, requires the Green
function at a continuum of field radii. We first interpolate the
stored Green function and its field-point derivatives in the field
radius (Sec.~\ref{sec:field-radius}). We use the interpolated Green
function to evaluate the self-force along an eccentric orbit
(Sec.~\ref{sec:kernel-events}) and compare the cost with that of a
frequency-domain calculation as the eccentricity grows
(Sec.~\ref{sec:eccentricity}). We then interpolate the self-force over
orbital elements and phase (Sec.~\ref{sec:torus}) and use this
interpolant to drive an adiabatic inspiral (Sec.~\ref{sec:adiabatic}).
Finally, we integrate the Green function along a prescribed accelerated
worldline (Sec.~\ref{sec:accelerated}).

\subsection{Interpolation at fixed Green-function phase}
\label{sec:field-radius}

Because an eccentric orbit continually changes its radius, computing
its self-force requires the Green function at field radii where no
solve was made. We therefore interpolate among fixed-radius solutions
placed at the 33 Chebyshev--Lobatto nodes of $\log(r/M)$ between $3M$
and $20M$. At each radial node we solve for every multipole through
$\ell=64$, the highest multipole used by the phase-advance filter.
Each multipole has its own adaptive mesh in the source null coordinates.
Given a field radius and the null separations $\Delta u=u-u'$ and
$\Delta v=v-v'$ of a source event, the interpolant
returns $g_\ell$ and its two field-point derivatives.

\begin{figure*}[t]
\centering
\includegraphics[width=\textwidth]{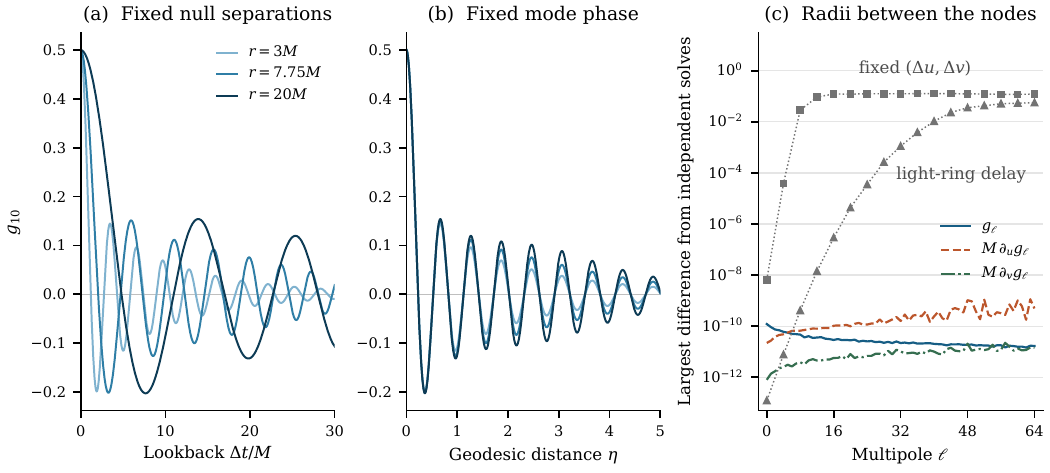}
\caption{Interpolation in the field radius over $3M\le r\le20M$.
(a) The mode $g_{10}$ at three of the 33 radial nodes, for a
source at the field radius, plotted against lookback. (b) The
same three curves plotted against the distance $\eta$. (c)
Largest difference between the interpolated fields and independent
solves at seven radii between the nodes. For comparison, the gray
curves show $g_\ell$ interpolated through the same nodes at fixed
$(\Delta u,\Delta v)$, and at fixed coordinates that remove only the travel
time to the light ring, both for lookbacks below $100M$.}
\label{fig:field-radius-kernel}
\end{figure*}

Interpolating in radius at fixed $(\Delta u,\Delta v)$ fails as $\ell$
grows. The leading phase of a mode is $L\eta$~\cite{Casals:2016qyj},
where $L=\ell+\tfrac12$ and $\eta$ is the geodesic distance on $\Mtwo$
between the field point and the source event
(Sec.~\ref{sec:direct-conformal}). At fixed null separations this
distance depends on the field radius, so the oscillations of a mode
sit at different lookbacks at different radii
(Fig.~\ref{fig:field-radius-kernel}(a)), and a given step in radius
shifts the phase by an amount proportional to $L$.

For a given $\ell$, one cycle of the leading oscillation spans
$2\pi/L$ in $\eta$. To hold the mode phase $L\eta$ fixed as we vary the
field radius, we compare source events at the same $\eta$. We also
hold $\Delta v/\Delta u$ fixed to preserve the direction from the
field point in the $(t,\rstar)$ plane. We interpolate in $\log r$
through the radial nodes at these fixed values,
\begin{equation}
 g_\ell(r;\eta,\Delta v/\Delta u)
 =\sum_{k=0}^{32}w_k(r)\,g_\ell(r_k;\eta,\Delta v/\Delta u),
 \label{eq:field-radius-rule}
\end{equation}
where $w_k(r)$ is the Lagrange weight of the radial node $r_k$.
The two field-point derivatives
are interpolated in the same way. In these coordinates the wavefronts
of every multipole lie on the same curves at every radius
(Fig.~\ref{fig:field-radius-kernel}(b)). A mode then varies with
radius only through its amplitude, so a single set of nodes and a
single interpolation rule suffice for all multipoles.

The distance $\eta$ depends only on the two endpoints and is the same
for every multipole, so we tabulate it once. At late times it has a
closed form. A long geodesic of $\Mtwo$ runs along the light ring,
where the conformal factor $f/r^2$ is largest. Denoting the travel
time correction at radius $r$ by $W(r)$, we have
\begin{align}
 \sqrt{27}\,M\eta&=\Delta t-W(r)-W(r'),\nonumber\\
 W(r)&=\left|\int_{3M}^{r}\!\sqrt{1-27M^2f/r^2}\;\dd\rstar\right| ,
 \label{eq:field-radius-late}
\end{align}
up to a correction that decays as $e^{-\Delta t/(\sqrt{27}M)}$. The
phase $L\eta$ is then that of the ringing at the light
ring~\cite{Dolan:2011fh}, delayed by
the travel time to and from each endpoint. Thus the same coordinates
align both the early oscillations and the ringdown at all radii.

The solver ends each mode at its own depth
(Sec.~\ref{sec:domain-size}), and that depth varies with the field
radius. Equation~\eqref{eq:field-radius-rule}, however, requires a
multipole to end at the same $\eta$ at every radial node. We therefore
take $\eta_\ell$ to be the largest $\eta$ reached for that multipole
at any sampled radius. We repeat the solves at all radii to a common
depth that contains $\eta_\ell$. The interpolated mode then extends at
least as far as a solve at that radius would. Multipoles with
$\ell\ge4$ end near $\eta=55$, a lookback of about $300M$. The lower
multipoles reach their late-time tails and run deeper. The monopole
runs deepest, to $\eta_0\approx700$, or a lookback of about $3600M$.
Beyond that, the tail model of Sec.~\ref{sec:tail} completes the
history as it does at fixed radius.

We test the interpolation against independent solves at seven radii
between the nodes, spanning the full range
(Fig.~\ref{fig:field-radius-kernel}(c)). The largest differences are
$10^{-9}$ or smaller in all three fields. By contrast, interpolating
through the same radial nodes at fixed $(\Delta u,\Delta v)$ gives errors as large
as the mode itself for $\ell\ge12$.

Evaluating a history directly from Eq.~\eqref{eq:field-radius-rule}
would require locating each of its points on the separate mesh of
every radial node. We avoid this by resampling the solutions on a
common mesh before choosing an orbit. The mesh consists of patches in
$\eta$ and $\Delta v/\Delta u$ that cover every source event
between $3M$ and $20M$ whose mean radial velocity
$|\Delta\rstar|/\Delta t$ relative to the field point is below about
one half, which includes the past of any bound geodesic. On each patch
we convert the values at Chebyshev points to polynomial coefficients
for each radial node and discard the coefficients that no node
needs. Because the patches are used only to integrate along histories,
we decide which coefficients to keep by their contribution to such an
integral. The radial interpolation then acts on coefficients. If
$c^{(k)}_{ab}$ is a stored coefficient of a patch at node $k$, its
counterpart at the field radius is
\begin{equation}
 c_{ab}(r)=\sum_k w_k(r)\,c^{(k)}_{ab}.
 \label{eq:patch-radial-sum}
\end{equation}
The weights are the same everywhere on the patch, so all quadrature
points of a history that fall in it are evaluated from a single
polynomial. Resampling the Green function and its derivatives on this
common mesh takes a little over an hour on eight cores. The resulting
coefficients occupy $5$~GB and suffice to evaluate the retarded modes
and their field-point derivatives along the worldline.

\subsection{Following an eccentric orbit}
\label{sec:kernel-events}

\begin{figure*}[t]
\centering
\includegraphics[width=.93\textwidth]{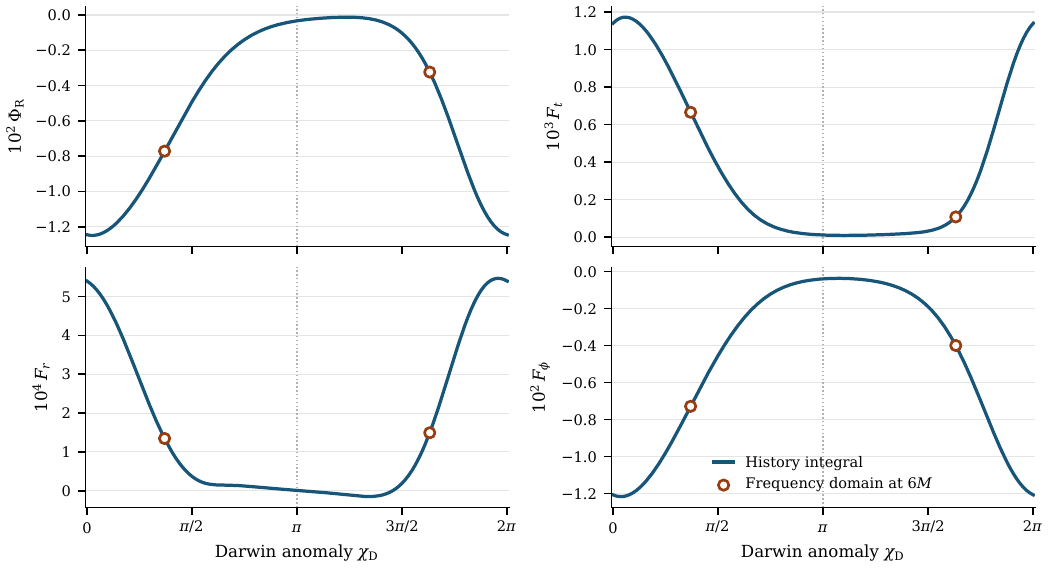}
\caption{Regular field and covariant self-force over one radial
period of the geodesic $(p,e)=(7.2,0.5)$, in units $M=q=1$. The curves
connect $130$ evaluations using the interpolated Green function, running from
periapsis at $\chi_{\rm D}=0$ through apoapsis at $\chi_{\rm D}=\pi$
and back. Open circles are the frequency-domain values at the orbit's
two crossings of $6M$.}
\label{fig:eccentric-cycle}
\end{figure*}

We label a bound geodesic by its dimensionless semilatus rectum $p$
and eccentricity $e$. The Darwin
anomaly~\cite{Darwin1959,Cutler:1994pb} $\chi_{\rm D}$ specifies
the radial phase of an event on the orbit, with
$r=pM/(1+e\cos\chi_{\rm D})$. It advances by $2\pi$ from one periapsis
to the next. For each event we interpolate the retarded modes through
$\ell=40$ to the field radius.
At that radius we construct the endpoint map and the interpolants for
the van Vleck amplitude and its logarithmic derivatives
(Sec.~\ref{sec:direct-spectral-construction}). We then integrate along
the past geodesic, complete the late-time tails of the lowest modes
(Sec.~\ref{sec:tail}), and apply the phase-advance filter. Its phase
advance per multipole $\vartheta_{\rm edge}=\pi-\chi_\pi$ depends on
the angular separation $\chi_\pi$ between the field event and the
source event at $\eta=\pi$.
These steps use only the ingredients of
Secs.~\ref{sec:history}--\ref{sec:summation}, and none of them
requires solving the wave equation again.

As an example, we take the orbit $(p,e)=(7.2,0.5)$, whose radius
varies by a factor of three. Starting from periapsis at $4.8M$, the
charge passes outward through $6M$, turns at $14.4M$, and crosses $6M$
again on its return, completing about three revolutions in azimuth
over one radial period. Figure~\ref{fig:eccentric-cycle} shows the
regular field and the three force components at 128 equally spaced
anomalies and at the two crossings of $6M$.
Reference~\cite{Vega:2013wxa} shows the force around the same orbit
from a time-domain evolution. The two crossings are at
the same radius but are distinct events: on the outgoing leg the
temporal component is about six times its value on the return. The
radial component changes sign shortly after apoapsis and again on the
way back to periapsis.

\begin{table*}[t]
\caption{Self-force at geodesic events computed with the interpolated
Green function through $\ell=40$, given as relative differences
from frequency-domain references. The last column gives the CPU time
for one evaluation on one core once the endpoint map and van Vleck
interpolants are available. At
the two eccentric crossings of $10M$ every difference lies within the
convergence spread of its reference. The radial force is close to zero
at these events, and its references have relative uncertainties of
$4\times10^{-5}$ and $2\times10^{-3}$.}
\label{tab:kernel-events}
\begin{ruledtabular}
\begin{tabular}{lrrrrr}
Event & $\PhiR$ & $F_t$ & $F_r$ & $F_\phi$ & CPU (s) \\
\colrule
Circular, $6M$ & $1.2\times10^{-10}$ & $3.7\times10^{-9}$ & $4.9\times10^{-9}$ & $9.5\times10^{-11}$ & 1.1 \\
$6M$, $e=0.5$, outgoing & $3.2\times10^{-9}$ & $6.5\times10^{-8}$ & $3.3\times10^{-8}$ & $7.2\times10^{-8}$ & 1.2 \\
$6M$, $e=0.5$, ingoing & $7.9\times10^{-9}$ & $3.9\times10^{-7}$ & $2.4\times10^{-8}$ & $1.3\times10^{-7}$ & 1.2 \\
$6M$, $e=0.2$, outgoing & $5.7\times10^{-9}$ & $1.7\times10^{-8}$ & $2.6\times10^{-7}$ & $1.6\times10^{-8}$ & 1.2 \\
$6M$, $e=0.2$, ingoing & $7.3\times10^{-9}$ & $3.4\times10^{-8}$ & $2.4\times10^{-7}$ & $1.9\times10^{-8}$ & 1.2 \\
Circular, $10M$ & $2.9\times10^{-10}$ & $1.1\times10^{-8}$ & $7.9\times10^{-8}$ & $1.1\times10^{-9}$ & 1.0 \\
$10M$, $e=0.25$, outgoing & $9.4\times10^{-8}$ & $1.1\times10^{-7}$ & $2.5\times10^{-5}$ & $1.9\times10^{-8}$ & 1.2 \\
$10M$, $e=0.25$, ingoing & $2.8\times10^{-7}$ & $6.6\times10^{-7}$ & $8.9\times10^{-4}$ & $1.0\times10^{-7}$ & 1.2 \\
\end{tabular}
\end{ruledtabular}
\end{table*}

We first compare single events with the frequency-domain references of
Sec.~\ref{sec:frequency-benchmarks} and with additional references
computed in the same way (Table~\ref{tab:kernel-events}). Because
neither $6M$ nor $10M$ is among the radial interpolation nodes, these events
test the radial interpolation, which the fixed-radius catalogs of
Sec.~\ref{sec:validation} do not. On the two circular
orbits, where the references are converged far below our accuracy, our
values differ from them by $10^{-10}$ to $10^{-9}$ in $\PhiR$
and $F_\phi$, and by at most about $10^{-8}$ in $F_t$ and $10^{-7}$ in
$F_r$. At $6M$ each difference is within a factor of ten of the one
obtained with the catalog solved at that radius
(Table~\ref{tab:benchmark}), so the interpolation adds little error.
At the eccentric crossings the differences are within about one spread
of the references and no larger than $7\times10^{-7}$, except for the
radial force at $10M$ discussed in the caption. The second and third
rows are the two crossings shown in Fig.~\ref{fig:eccentric-cycle}.

The absolute errors in the force computed with the interpolated Green
function are nearly independent of radius. For circular orbits at four
radii from $6M$ to $20M$, we compared the retarded multipoles with
their frequency-domain values and applied the weights of the
phase-advance filter to the differences. No mode differs by more
than about $10^{-12}$, and the resulting error in each component at
each of these radii is of the same size. Because the radial force
falls by more than two orders of magnitude between $6M$ and $20M$,
its relative error grows from $4\times10^{-9}$ at $6M$ to
$4\times10^{-7}$ at $20M$.

A second check, which needs no reference, tests the curve between the
crossings. For unit charge the force is the gradient of the regular
field, so integrating the three computed force components along the
orbit must reproduce the change in the separately computed field,
\begin{equation}
 \begin{aligned}
 &\PhiR(\chi_{\rm D})-\PhiR(0)\\
 &\quad=\int_0^{\chi_{\rm D}}
 \left(F_t\frac{\dd t}{\dd\chi'_{\rm D}}+F_r\frac{\dd r}{\dd\chi'_{\rm D}}
       +F_\phi\frac{\dd\phi}{\dd\chi'_{\rm D}}\right)\dd\chi'_{\rm D}.
 \end{aligned}
 \label{eq:orbit-field-change}
\end{equation}
Here $\chi'_{\rm D}$ runs along the orbit from periapsis to the event
of interest. We integrate the Fourier interpolant of the sampled integrand. Over
the orbit of Fig.~\ref{fig:eccentric-cycle} the two sides agree to
within $10^{-7}$ of the peak-to-peak variation of the field, and
repeating the check with only every other sample gives a similar
value.

Constructing the endpoint map and van Vleck interpolants takes a few
seconds for the range of launch directions sampled by the past of this
orbit. Once they are available, evaluating the self-force at one event
takes about one second on one core. We can evaluate distinct events
concurrently. A frequency-domain calculation gives the force over a
whole periodic orbit at once. We compare the two approaches in
Sec.~\ref{sec:eccentricity}. Since the wave equation is solved
independently of the orbit, we can use the same interpolated Green
function for any event on either radial branch of a bound geodesic
within the sampled range of radii.

\subsection{Cost and accuracy against eccentricity}
\label{sec:eccentricity}

\begin{figure*}[t]
\centering
\includegraphics[width=\textwidth]{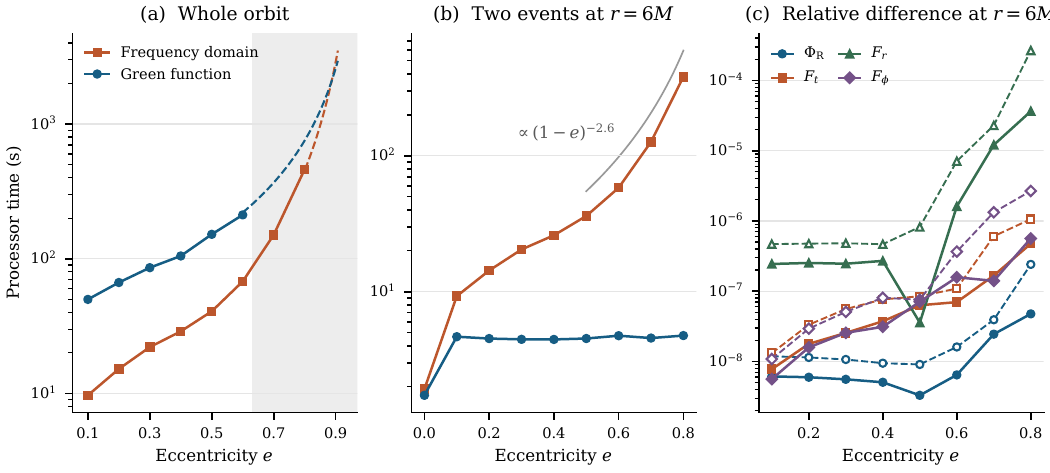}
\caption{Green-function and frequency-domain calculations on the
geodesics $p=6.2+2e$. (a) Processor time for the force around
a whole orbit. The Green-function points count the events that resolve
the radial phase to $10^{-6}$, each evaluated using the interpolated
Green function. The frequency-domain points are one run. Dashed curves
continue the fitted trends. In the shaded region the apoapsis exceeds
the largest field radius in the interpolation, $20M$. (b)
Processor time for the two events at which each orbit crosses $r=6M$,
with the circular orbit at $e=0$. The Green-function values use the
catalog solved at that radius. (c) Difference between the two
calculations at those events (filled symbols) and convergence spread of
the frequency-domain value (open symbols), relative to the larger
magnitude of each component at the two crossings.}
\label{fig:eccentricity-scaling}
\end{figure*}

The circular orbit of Sec.~\ref{sec:cost} is the most favorable case
for a frequency-domain calculation, since its source contains a single
frequency for each azimuthal number. The source of an eccentric orbit
also contains the harmonics of the radial motion, and the number of
harmonics required for a given accuracy grows with
eccentricity~\cite{Barack:2008ms,Warburton:2011hp,Hopper:2015jxa}. The
cost of a history integral, by contrast, is set by the stored modes and
the length of the history, independent of the shape of the orbit.

We compare the two methods on the family of geodesics $p=6.2+2e$ with
$0.1\le e\le0.8$. All members of this family lie at the same distance
from the separatrix as the benchmark orbit $(p,e)=(7.2,0.5)$, and all
of them cross $r=6M$. The frequency-domain calculation is that of
Sec.~\ref{sec:frequency-benchmarks}, summed through $\ell=28$. For each
orbit, a reference run with generous truncation limits fixes the values
and their spread under changes of the mode ceiling, the limit on the
radial harmonics, and the source resolution. We then time the cheapest
settings that change no value by more than the larger of this spread and
$10^{-8}$ of the corresponding component. All times are processor time
summed over processes and are quoted in core-seconds.

We first compare the cost of the force around a whole orbit. A single
frequency-domain run provides it at once, because the mode amplitudes
serve every phase, and we count one run with its radial functions
evaluated at every radius the orbit visits. With the interpolated
Green function we evaluate the force one event at a time.
To determine how many events are needed,
we sampled each orbit through $e=0.6$ at 128 phases, as in
Sec.~\ref{sec:kernel-events}, and used the harmonics of the samples to
find the smallest uniform grid in $\chi_{\rm D}$ whose interpolant is
accurate to $10^{-6}$ of the largest value of each component. This grid
has 16 events at $e=0.1$ and 70 at $e=0.6$. Each event costs about three
core-seconds independent of eccentricity and phase. We spend roughly
half that time constructing the endpoint map and van Vleck interpolants.
For $e>0.63$ the apoapsis of these orbits exceeds the largest
interpolation radius, $20M$.

Figure~\ref{fig:eccentricity-scaling}(a) shows that the frequency-domain
run is the cheaper of the two wherever both were measured, by a factor
of five at $e=0.1$ and of three at $e=0.6$. Its cost, however, rises
more steeply. From $e=0.5$ onward it grows as $(1-e)^{-2.7}$, because
both the number of radial harmonics and the resolution of the source
integral must increase. The number of events needed for the
Green-function calculation grows as $(1-e)^{-1.8}$ at a fixed cost per
event. If both trends continue, the two costs meet near $e=0.9$,
although this estimate extrapolates the Green-function timings from
$e=0.6$ and the frequency-domain timings from $e=0.8$. Locating the
crossing directly requires extending the radial interpolation beyond
$20M$, which we leave to future work. Such eccentricities are of
physical interest, since inspirals formed by capture enter the LISA
band on highly eccentric orbits~\cite{Amaro-Seoane:2007osp,Amaro-Seoane:2012lgq}.

We also compare the cost of evaluating the self-force at the two
crossings of $r=6M$ (Fig.~\ref{fig:eccentricity-scaling}(b)). As in
Sec.~\ref{sec:validation}, we use the catalog computed at that radius,
which covers eccentricities up to $e=0.8$. Evaluating the self-force
at both crossings takes under five core-seconds at every eccentricity,
whereas the frequency-domain run takes twice as long at $e=0.1$ and
eighty times as long at $e=0.8$. On the circular orbit the two take the
same time. The difference matters for calculations that need only a
few events on each of many orbits, and for worldlines that do not
repeat, such as scattering
orbits~\cite{Barack:2022pde,Whittall:2023xjp}, where the amplitudes
of a periodic orbit cannot be reused.

The accuracy of the two methods also diverges as the eccentricity grows
(Fig.~\ref{fig:eccentricity-scaling}(c)). At every eccentricity the two
calculations agree to within the spread of the frequency-domain value.
This spread grows with eccentricity as the cancellation in the sum over
radial harmonics becomes more severe~\cite{Whittall:2025dqn}. In the radial force it rises from
$5\times10^{-7}$ for $e\le0.4$ to $3\times10^{-4}$ at $e=0.8$.
Over the range of neighboring cutoffs (Sec.~\ref{sec:phase-filter}),
the estimates from the phase-advance filter have a spread of at most
$2\times10^{-8}$ throughout. The comparison so far is limited by the
spread of the frequency-domain value, but for $e\le0.5$ a more precise
test is possible. The singular field enters the two crossings of an
orbit with definite
parity~\cite{Hinderer:2008dm,Barack:2010tm}, so one combination of the two values of
each component requires no regularization. The frequency-domain value
of this combination is converged to a few parts in $10^{9}$, and our
result agrees with it at that level.

Two caveats apply to these comparisons. First, the timings are marginal
costs. Constructing the interpolant for the Green function and its
derivatives takes about nine core-hours
(Sec.~\ref{sec:field-radius}), equivalent to several hundred
frequency-domain orbits at $e=0.5$, so this investment is recovered only
by calculations that visit many orbits or events. Second, the
frequency-domain timings are those of a single double-precision
implementation~\cite{NasipakPybhpt}, on a family close to the
separatrix where both methods need their finest resolution in the
radial phase.

\begin{figure*}[t]
\includegraphics[width=0.85\textwidth]{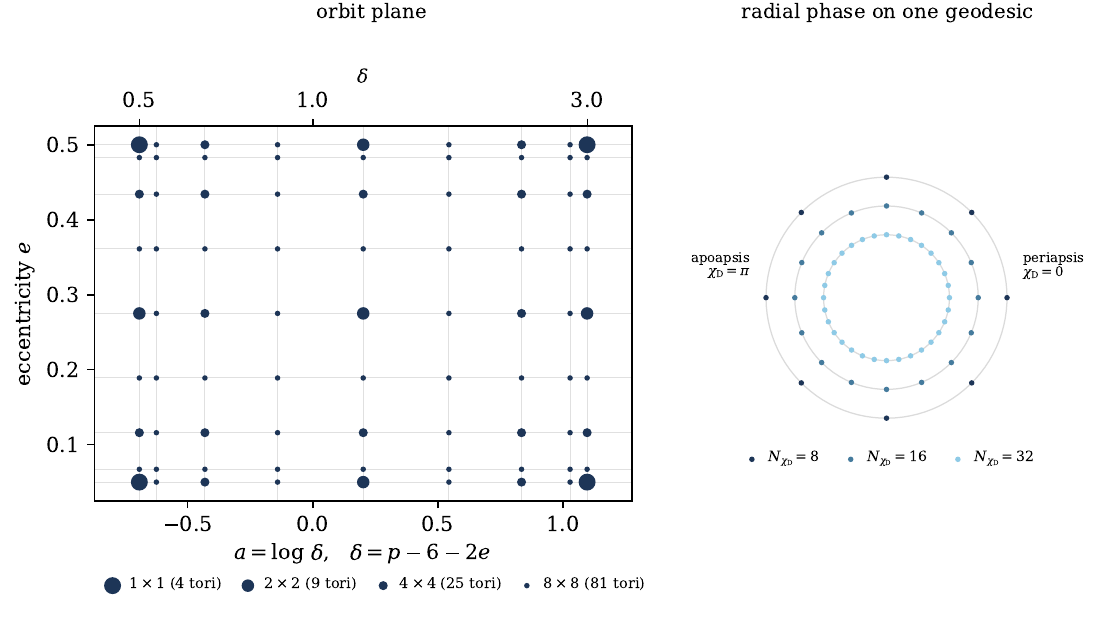}
\caption{The mesh of bound-geodesic events. Left: Chebyshev--Lobatto
nodes in $a=\log(p-6-2e)$ and $e$, each specifying a bound geodesic.
Marker size indicates the nested refinement levels, labeled by the
Chebyshev degree in each direction. Right: nested grids of
$N_{\chi_{\rm D}}$ equally spaced values of the Darwin anomaly
$\chi_{\rm D}$ on one geodesic.}
\label{fig:torus-mesh}
\end{figure*}

\subsection{A mesh of bound geodesics}
\label{sec:torus}

We tabulate the regular field and the three covariant components
of the self-force as functions of $p$, $e$, and the Darwin anomaly
$\chi_{\rm D}$. After one radial period the particle returns to the
same radius with the same radial velocity, displaced in $t$ and
$\phi$. By stationarity and axial symmetry, all four observables
therefore repeat. At fixed $p$ and $e$ we expand each
$F_k(p,e,\chi_{\rm D})$ in Fourier harmonics of $\chi_{\rm D}$.
The $j$th harmonic completes $j$ cycles per radial period. We
interpolate each Fourier coefficient over the orbital elements.
Self-force models interpolated over the orbital elements have driven
osculating-geodesic
inspirals~\cite{Warburton:2011fk,Osburn:2015duj,Lynch:2021ogr}.

We sample the geodesics on a tensor mesh
(Fig.~\ref{fig:torus-mesh}), with Chebyshev--Lobatto nodes in $e$
and $a=\log\delta$, where $\delta=p-6-2e$ measures the distance
from the separatrix. On each geodesic we sample $\chi_{\rm D}$
uniformly over one radial period, including periapsis and apoapsis.

The mesh covers $0.05\le e\le0.5$ and $0.5\le\delta\le3$, which spans
semilatus recta $6.6\le p\le10$ and field radii from $5M$ at the
innermost periapsis to $20M$ at the outermost apoapsis, the largest
radius at which we interpolate the Green function. The finest mesh
has $9\times9$ geodesics with $64$ phases
each, for $5{,}184$ events in all. Because Chebyshev--Lobatto grids
nest under doubling of the degree and uniform phase grids nest under
doubling of their size, the coarser levels with $2\times2$, $3\times3$,
and $5\times5$ geodesics, or with $8$, $16$, and $32$ phases, are
subsets of the same evaluations. We score each level out of sample
against $168$ events on $24$ withheld geodesics, at phases that belong
to no level.

We evaluate the self-force at each event as in Sec.~\ref{sec:kernel-events},
using the interpolated Green function and the phase-advance filter
with modes through $\ell=40$. Evaluating
the mesh and the withheld events together took under three core-hours,
about two seconds per event with eight events running at once on one
laptop, plus a few seconds per event to construct the endpoint map and
van Vleck interpolants. We store these interpolants and the map along
with the four observables, so we can rebuild any mesh level without
further evaluations.

\begin{figure*}[t]
\centering
\includegraphics[width=0.9\textwidth]{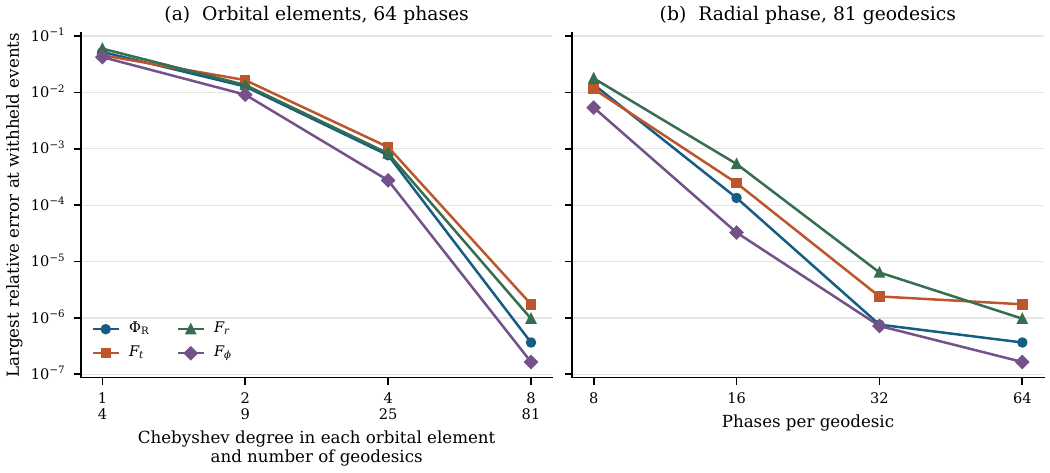}
\caption{Largest error of the interpolant at the $168$ withheld events,
relative to the largest value of each component among those events.
(a) Refinement in the two orbital elements with $64$ phases
per geodesic. (b) Refinement in the radial phase on the
$9\times9$ geodesics.}
\label{fig:torus-convergence}
\end{figure*}

Figure~\ref{fig:torus-convergence} shows the result. In the orbital
elements, the first doubling of the Chebyshev degree gains a factor of four and
the second a factor of sixteen, while the third, from degree four to
degree eight, gains three orders of magnitude, which marks the onset of
spectral convergence. In $\chi_{\rm D}$, each doubling from $8$ to $32$
samples gains between one and a half and two orders of magnitude. The
last doubling gains less than one, because the error has reached the
level set by the orbital elements. At the finest level the largest
errors range from $2\times10^{-7}$ in $F_\phi$ to $2\times10^{-6}$ in
$F_t$.

Resolving the radial phase requires more samples at high eccentricity. At
$e=0.5$ the eighth harmonic of the radial force is still $10^{-3}$ of
the largest, which limits a mesh with $16$ phases to errors of a few
parts in $10^{4}$. By the thirty-second harmonic every component has
fallen below $10^{-7}$.

Applying Eq.~\eqref{eq:orbit-field-change} to each of the $81$
geodesics tests the events. The integrated force reproduces
the change of the field to a median of a few parts in $10^{8}$ of its
range on a geodesic, with the largest mismatch, $2\times10^{-7}$,
occurring at the lowest eccentricity, where the range is smallest.

These errors measure only the interpolation over orbital elements
and phase. The individual values on the mesh also carry the errors
of the Green-function calculation described in Sec.~\ref{sec:kernel-events}.

\subsection{An adiabatic inspiral}
\label{sec:adiabatic}

The osculating geodesic passes through the particle's position
with its four-velocity. We can use its orbital elements to describe
the motion under a given force without making any
approximation~\cite{Pound:2007th}. For the adiabatic
inspiral~\cite{Mino:2003yg,Drasco:2005is,Hinderer:2008dm}
we evaluate the self-force on this geodesic using the interpolant
of Sec.~\ref{sec:torus} and average the rates of change of the
specific energy $E=-u_t$ and angular momentum $L=u_\phi$.

Restoring the factor $q^2$ in the tabulated force, we contract it
with the Killing vectors $\partial_t$ and $\partial_\phi$ to obtain
\begin{equation}
\frac{\dd(mE)}{\dd\tau}=-F_t,\qquad
\frac{\dd(mL)}{\dd\tau}=F_\phi,
\label{eq:inspiral-killing-rates}
\end{equation}
where $m$ is the particle's mass and $\tau$ is its proper time. The radial force enters through
$\dd m/\dd\tau=-u^a F_a=-q\,\dd\PhiR/\dd\tau$. Since the regular
field is periodic on each bound geodesic, the net mass change over
a radial period vanishes~\cite{Warburton:2011hp}.

We form $\dd E/\dd t$, $\dd L/\dd t$, and $\dd m/\dd t$ at each
Darwin anomaly $\chi_{\rm D}$ and average them over one radial period in coordinate time.
A Gauss rule in $\chi_{\rm D}$ with weight $\dd t/\dd\chi_{\rm D}$
evaluates all three averages in about a millisecond. We use $E(p,e)$
and $L(p,e)$~\cite{Cutler:1994pb} to convert the first two averages to $\dd p/\dd t$
and $\dd e/\dd t$. Integrating the radial and azimuthal frequencies
along the inspiral gives the accumulated phases. A change of $2\pi$
corresponds to one radial cycle or one azimuthal revolution, respectively.

\begin{figure*}[t]
\centering
\includegraphics[width=0.92\textwidth]{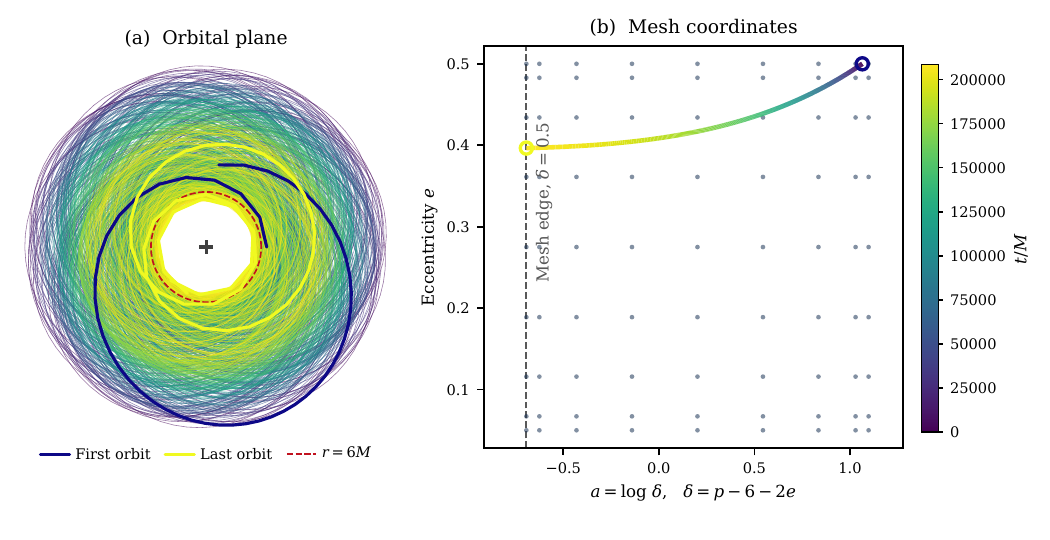}
\caption{An adiabatic inspiral driven by the interpolant of
Sec.~\ref{sec:torus}, for a charge $q$ and initial mass $\mu$ with
$q^2/(\mu M)=10^{-3}$.
(a) The orbit in the equatorial plane, colored by time, which
completes $554$ radial cycles and $1{,}023$ revolutions.
(b) The same inspiral in the coordinates of the mesh, plotted
over its nodes. The inspiral ends at the inner edge of the mesh.}
\label{fig:adiabatic-inspiral}
\end{figure*}

Figure~\ref{fig:adiabatic-inspiral} shows an inspiral for a charge $q$
and initial mass $\mu$ with $q^2/(\mu M)=10^{-3}$, starting at
$(p,e)=(9.9,0.5)$, near the outer edge of the mesh and at the
eccentricity of the benchmark orbit. As its semilatus rectum shrinks
and its eccentricity slowly falls, the orbit reaches the inner edge of
the mesh near $(p,e)=(7.3,0.4)$ after $554$ radial cycles and a time of
$2\times10^{5}M$. The whole evolution takes a fraction of a second to
compute.

The accumulated phase provides a measure of the accuracy of the
interpolant. Driving the same inspiral with the $16$-phase level of the
mesh, whose force errors are a few parts in $10^{4}$, changes the final
radial and azimuthal phases by a few milliradians out of several
thousand radians. Halving the number of quadrature nodes in the orbit
average changes them by a similar amount.

These checks test the interpolation and quadrature. The adiabatic
approximation introduces a separate error, for example by omitting
the conservative shifts in the orbital
frequencies~\cite{Hinderer:2008dm}.
The approximation becomes less accurate near the separatrix. Over
one radial period $p$ changes by $10^{-3}$ of the distance $\delta$
to the separatrix at the start and by $3\times10^{-2}$ at the end.

\subsection{A prescribed accelerated history}
\label{sec:accelerated}

For a charge $q$, the history contribution to the self-force is
$q^2$ times the force integral in Eq.~\eqref{eq:observables}.
For accelerated motion, Quinn's formula~\cite{Quinn:2000wa} adds a local
term. In Ricci-flat Schwarzschild spacetime with no incident field,
this term is
\begin{equation}
F^{\rm local}_a=\frac{q^2}{3}\bigl(\dot a_a-a^2u_a\bigr),
\label{eq:quinn}
\end{equation}
where $u^a$ is the four-velocity, $a^a={\rm D}u^a/\dd\tau$, and
$\dot a^a={\rm D}a^a/\dd\tau$. This term vanishes on a geodesic.

The stored Green function is independent of the worldline, so we
can use it to evaluate the history integral on an accelerated
trajectory~\cite{Wardell:2014kea}. To test this part of the force, we prescribe
\begin{equation}
r(t)=r_{0}\bigl[1+A\sin(\omega_{r}t)\bigr],\qquad
\phi(t)=\Omega t,
\label{eq:prescribed-accelerated}
\end{equation}
where $r_{0}=6M$, $\Omega=(M/r_{0}^{3})^{1/2}$, and
$\omega_{r}=1.3\Omega$. This curve is timelike and, for $A\ne0$, not a
geodesic, since its radial frequency differs from the epicyclic
frequency while its azimuthal rate stays at the circular value. At
$A=0$ it reduces to the circular geodesic. We place the field event at
$t=0$, where every member of the family has $r=r_{0}$.

\begin{table}[t]
\caption{Prescribed accelerated-worldline test. The entries
$|\Delta F_\alpha|$ are absolute differences from the $A=0$ circular history
and include only the history integral in Eq.~\eqref{eq:observables}. Here
$\max|a|$ is the peak proper acceleration along the history.}
\label{tab:accelerated}
\begin{ruledtabular}
\begin{tabular}{@{}ccccc@{}}
$A$ & $\max |a|$ & $|\Delta F_t|$ & $|\Delta F_r|$ & $|\Delta F_\phi|$ \\
\colrule
$0.0025$ & $6.285{\times}10^{-4}$ & $8.680{\times}10^{-7}$ & $2.059{\times}10^{-7}$ & $1.292{\times}10^{-5}$ \\
$0.0050$ & $1.259{\times}10^{-3}$ & $1.735{\times}10^{-6}$ & $4.064{\times}10^{-7}$ & $2.586{\times}10^{-5}$ \\
$0.0100$ & $2.524{\times}10^{-3}$ & $3.469{\times}10^{-6}$ & $7.908{\times}10^{-7}$ & $5.181{\times}10^{-5}$ \\
\end{tabular}
\end{ruledtabular}
\end{table}

Table~\ref{tab:accelerated} lists the change in the three components
of the history integral in Eq.~\eqref{eq:observables} relative to the
$A=0$ history. Since the acceleration of the worldline is proportional
to $A$, the change in the force should be linear in $A$ for small
amplitudes, and indeed each doubling of $A$ in the table doubles all
three shifts. Over the factor of four in amplitude, the temporal and
azimuthal components are linear in the acceleration to within a few
parts in a thousand, and the radial component to within $3\%$. The
entries are converged in the quadrature to about $10^{-11}$.

This test evaluates the history integral on an accelerated past, with
unequal null separations and a direct-support boundary that moves with
each source event. We interpolate the retarded modes through $\ell=120$
between fixed-radius catalogs and integrate over lookback times
$0.1M\le s\le70M$. The lower limit excludes the interval nearest
coincidence. We also omit the local term and the history beyond $70M$.
Since we prescribe the trajectory, the force does not affect the motion.

\section{Discussion and outlook}
\label{sec:discussion}

A Green-function calculation of the scalar self-force requires both
accurate retarded modes and a prescription for recovering the force
from their worldline integrals. We have developed a faster spectral
solver for the modes and shown how regularizing the Green function
changes the angular sum that gives the self-force.

For the retarded modes, the narrowest oscillations lie next to the
light cone. Adaptive spectral elements resolve them while keeping the
full solution small enough to store for later worldline integrations
(Fig.~\ref{fig:boundary-resolution}). The two field-point derivatives
satisfy the same characteristic equation with different boundary
data, so we can solve for them directly and efficiently by adding only two right-hand-side evaluations to the existing solver. At $r=6M$, constructing all
three fields through $\ell=140$ takes minutes on a laptop. Integrating
them along the circular geodesic gives individual retarded multipoles
that agree with an independent frequency-domain calculation to near
the double-precision limit (Fig.~\ref{fig:retarded-mode-comparison}).

On bound geodesics, orbital symmetry gives the dissipative force
directly from these multipoles. For the conservative force, mode-sum
regularization subtracts the singular contribution from each multipole
after worldline integration~\cite{Barack:1999wf}. We can also remove
the light-cone singularity from the Green function before choosing a
worldline, following Ref.~\cite{Casals:2019heg}. Our regularization
bidistribution is supported on the first branch of the light cone,
so its integral along the timelike history vanishes once coincidence
is excluded. Its individual
angular modes, however, extend inside the cone and have nonzero
history integrals. Subtracting them therefore preserves the physical
force while changing how it must be recovered from a finite set of
multipoles.

We traced the large-$\ell$ behavior of the integrated modes to
coincidence and the first caustic. At coincidence, subtracting the
direct modes removes the terms that enter the usual mode-sum
regularization parameters.
The smooth terms that remain have the same form as higher-order
mode-sum terms and sum to zero. The direct modes vanish at the first
caustic, $\eta=\pi$. The angular separation $\chi_\pi$ of the source
and field points there fixes the phase advance per multipole,
$\vartheta_{\rm edge}=\pi-\chi_\pi$. The expansion at the support edge also gives
the leading amplitude of the self-field oscillation
[Eq.~\eqref{eq:edge-amplitude}].
The amplitude falls as $1/L$, where $L=\ell+1/2$. Taking a field-point
derivative of the phase supplies a factor of $L$, so the force modes
oscillate with an amplitude that persists at large $\ell$. This
explains why the ordinary partial sums of the force fail to converge
even when the coincidence singularity has been removed
(Fig.~\ref{fig:windowed-mode-integrals}).

The analysis of the support edge gives a prescription for summing those modes.
The phase-advance filter cancels the leading oscillation and its
corrections in the partial sums
(Sec.~\ref{sec:phase-filter}). As an independent check, we multiply
the direct modes by a smooth window that vanishes before the caustic.
The ordinary sums then converge, and on the circular orbit they agree
with the field and force obtained by Gaussian extrapolation of the
full-branch modes. The phase-advance filter gives the same observables with far
fewer multipoles, about as many as conventional frequency-domain
mode-sum regularization requires at
comparable accuracy (Table~\ref{tab:regularization-choices}).

On the circular orbit at $r=6M$, the self-field and all three force
components obtained with the phase-advance filter agree with independent
frequency-domain values to better than one part in a billion. On the eccentric orbit
$(p,e)=(7.2,0.5)$, all four quantities agree with the frequency-domain
values within their estimated errors at both crossings of $r=6M$. The remaining differences  are smaller than in earlier Green-function
calculations by more than five orders of magnitude on the circular
orbit and more than two at the outgoing eccentric crossing
(Fig.~\ref{fig:literature}).

To follow the charge around an eccentric orbit, we need the Green
function at every field radius the orbit visits. Interpolating at
fixed phase aligns the oscillations at neighboring radii, so the same
33 radial nodes suffice for all multipoles over $3M\le r\le20M$.
Once the endpoint map and van Vleck interpolants are available at the
field radius, evaluating the regular field and force takes about one
core-second per event (Table~\ref{tab:kernel-events}). Including the
time to construct the map and interpolants brings the cost to about
three core-seconds per event, with little dependence on eccentricity
in our tests.

A frequency-domain calculation, by comparison, requires more radial
harmonics as eccentricity increases, but the same mode amplitudes
give the force at every phase of the orbit. For the two crossings of
$r=6M$ on the family $p=6.2+2e$, for single events the frequency-domain calculation
takes twice as long as integrating the stored modes at $e=0.1$ and
eighty times as long at $e=0.8$. Computing the force over a full orbit
requires a separate history integral at each phase we sample. The
frequency-domain calculation is faster for all the full orbits we
tested, though its advantage narrows as eccentricity increases
(Fig.~\ref{fig:eccentricity-scaling}). Extrapolating the timings
suggests that the two methods would cost about the same near $e=0.9$.
To test this directly, we would need to extend the radial interpolation
of the Green function beyond $20M$ to cover the orbit out to apoapsis.

\subsection{Limitations}

These timings assume that the Green function has already been
computed. For $3M\le r\le20M$, construction takes about nine
core-hours. The fixed-radius solutions occupy about $18$~GB, and the
coefficients used to interpolate the Green function and its derivatives
along worldlines occupy $5$~GB.
This initial cost makes the method best suited to calculations that
sample many events or many orbits. The common mesh covers source
events with mean radial velocity $|\Delta\rstar|/\Delta t$ below
about one half, which suffices for bound geodesics within the $20M$ radial
range.

On the circular orbits we tested, the absolute error in each force
component stays nearly constant with radius. The radial force itself
falls rapidly, so the same error accounts for a larger fraction of
the force farther from the black hole.

Interpolating the force between bound geodesics introduces a separate
error. On our finest mesh, the spacing between the sampled orbits
limits the accuracy. Sampling each orbit more densely in radial phase
then gives little further improvement (Fig.~\ref{fig:torus-convergence}).

The phase-advance filter requires enough multipoles to resolve the
oscillation from the direct-support boundary. If the angular
separation there approaches $\pi$, the phase advance per multipole
$\vartheta_{\rm edge}=\pi-\chi_\pi$ tends to zero, and more modes are
needed to resolve a period. All orbits tested here have
$\vartheta_{\rm edge}\ge\pi/2$.

\subsection{Future extensions}

A self-consistent first-order
inspiral~\cite{Diener:2011cc,Wittek:2024gxn} requires the full self-force
along the evolving trajectory. In the absence of other forces, the
self-force determines the rate of change of the particle's
four-momentum,
\begin{equation}
F^a_{\rm self}=\frac{{\rm D}(mu^a)}{\dd \tau}=ma^a+\dot m\,u^a.
\end{equation}
Here $m$ is the particle's mass and $\dot m=\dd m/\dd\tau$.
Projecting parallel and orthogonal to the four-velocity gives
\begin{equation}
\dot m=-u_a F^a_{\rm self},
\qquad
ma^a=(\delta^a{}_b+u^a u_b)F^b_{\rm self}.
\end{equation}
The parallel component changes the mass, while the orthogonal component
produces acceleration.

In Sec.~\ref{sec:adiabatic} we averaged the rates of change of
the specific energy and angular momentum over the instantaneous
geodesic. To evolve the mass and trajectory self-consistently,
we would integrate the stored Green function along the past trajectory
of the inspiraling charge. In Sec.~\ref{sec:accelerated} we tested
this integral over a finite portion of a prescribed worldline.
We would need to complete the history integral, update it as the
field point moves, and add the local term in Eq.~\eqref{eq:quinn}.
We could then test the effect of replacing the past trajectory by
the osculating geodesic~\cite{Warburton:2011fk,Osburn:2015duj} and, separately, the effect of averaging
the rates over a radial period.

One simplification of the scalar calculation follows from
stationarity. The sum of the two field-point derivatives satisfies
$\partial_u g_\ell+\partial_v g_\ell=-\partial_{t'}g_\ell$, which
we can evaluate by differentiating the stored mode. Only the
difference $\partial_v g_\ell-\partial_u g_\ell$, which enters
$F_r$, then needs a separate solve. It satisfies the same
characteristic equation with known boundary data. At $r=6M$ this
would reduce the number of stored fields from three to two and save
about a tenth of the construction time. The time saving is small
because the two derivative solves already share a factorization on
each element. In Kerr spacetime, stationarity and axisymmetry would
similarly supply the $t$ and $\phi$ derivatives from the stored
field, leaving the $r$ and $\theta$ derivatives to compute.

For gravitational perturbations of Schwarzschild spacetime, replacing
the scalar potential in Eq.~\eqref{eq:null} by the Regge--Wheeler or
Zerilli potential gives the corresponding characteristic
problem~\cite{OToole:2020ejc}. The Regge--Wheeler and Teukolsky Green
functions have been computed along a circular geodesic and a static
worldline~\cite{Aruquipa:2026tga}, and mode-by-mode subtraction of the
direct term has been derived for the Teukolsky equation in
Schwarzschild spacetime~\cite{Aruquipa:2026kqk}.
Computing a gravitational self-force would additionally require metric
reconstruction, a choice of gauge, and regularization of the tensor
field~\cite{Barack:2018yvs,Casals:2024ynr}.

In Kerr spacetime the modes couple, and the conformal product geometry
used here to compute the direct term relies on spherical symmetry.
Double-null coordinates are
available~\cite{Pretorius:1998sf,Arganaraz:2021fpm,Arganaraz:2022mks}, and
several features of the Kerr Green function are known. A WKB
reconstruction gives the fourfold pattern of singularities at
successive caustics~\cite{Yang:2013shb}. A contour
deformation separates the prompt response, quasinormal modes, and
late-time tail of the Teukolsky Green function~\cite{Su:2026gmp},
for which a Hadamard parametrix~\cite{Iuliano:2023bqp} and high-order
late-time asymptotics~\cite{Casals:2026cko} are also available. The
subtraction used here requires the angular modes of $U\delta(\sigma)$
and their field-point derivatives. One could compute the world function
$\sigma$, the amplitude $U$, and their field-point derivatives from a
covariant expansion near coincidence and by integrating the geodesic and
transport equations at larger separations. One could then project the
direct term and its derivatives onto angular modes. The transport equations
of Ref.~\cite{Ottewill:2009uj} and the local Kerr singular-field
expansions of Ref.~\cite{Heffernan:2012vj} provide
starting points for this calculation.

At second perturbative order~\cite{Pound:2019lzj,Wardell:2021fyy,Spiers:2023cip},
the source contains products of the
first-order field and extends off the worldline. Using a stored Green
function would then require integrating over the spacetime volume
occupied by the source and regularizing its singular behavior near
the particle. A nonlinear scalar model~\cite{Blanco:2026wwi}
in Schwarzschild spacetime would provide a first test of this extension.

\subsection{Conclusions}

We have shown how to compute the first-order scalar self-force in
Schwarzschild spacetime from a Green function regularized before
worldline integration at cost comparable to frequency-domain
methods. Subtracting the Hadamard direct term removes the singularity
at coincidence. With the sharp window, the cusp at the first caustic
determines the large-$\ell$ behavior of the integrated modes.
The self-field modes decay, while the force modes retain an
oscillation of finite amplitude. The angular separation at the first
caustic fixes the phase advance per multipole, which lets us recover
the force from a few dozen multipoles without computing regularization
parameters for each orbit. Independent
frequency-domain calculations confirm the resulting field and force on
circular and eccentric geodesics.

Our spectral solver makes this prescription practical across worldlines
by storing each retarded mode and its field-point derivatives in full.
All trajectories within the radial interpolation range share the cost
of computing the Green function. This is particularly useful when only a few
events are needed on each of many eccentric orbits, since the cost
per event depends little on eccentricity.
The same Green function also covers plunging and scattering orbits~\cite{Barack:2022pde,Whittall:2023xjp} at similar costs. This is particularly interesting for application to LISA EMRI source modeling which will require many such calculations.  

\begin{acknowledgments} Computations were performed on the \texttt{mbot} cluster
  at Cornell. This material is based upon work supported by the National Science
  Foundation under Grants No.~PHY-2409350; No.~PHY-2407742; No.~PHY-2607486;
  No.~OAC-2513338; and NASA award No.~80NSSC26K0340 at Cornell. Any opinions,
  findings, and conclusions or recommendations expressed in this material are
  those of the author(s) and do not necessarily reflect the views of the
  National Science Foundation or NASA. This work was supported by the Sherman
  Fairchild Foundation at Cornell.
\end{acknowledgments}

\appendix

\section{Jacobi transport and vertex derivatives at fixed source}
\label{app:direct-transport}

We derive the scalar Jacobi equations for the two factors of
$\Mtwo\times\mathbb S^2$ and the fixed-source derivatives used in
Sec.~\ref{sec:direct-transport}. This is a two-dimensional reduction of
the transport construction of Ref.~\cite{Ottewill:2009uj}.
For the $\Mtwo$ part, the reference geodesic runs from the projected
field event $X=(t,\rstar)$ to the projected source event $X'$.
We denote its coordinate path by $\gamma^a(\eta)$, with affine
distance $\eta$ and unit tangent $T^a=\partial_\eta\gamma^a$. As in
Secs.~\ref{sec:direct-geodesic-map} and~\ref{sec:direct-transport}, we
mark coordinates along the geodesic with a superscript $\mathrm{geo}$:
\begin{equation}
\begin{aligned}
\gamma^a(\eta)&=\bigl(t^{\rm geo}(\eta),\rstar^{\rm geo}(\eta)\bigr),\\
r^{\rm geo}(\eta)&=r\bigl(\rstar^{\rm geo}(\eta)\bigr).
\end{aligned}
\end{equation}
At launch, $\gamma^a(0)=X^a$, where $X^a$ denotes the components
of the projected field event $X$. Here $r(\rstar)$ is the Schwarzschild
tortoise-coordinate relation.
Derivatives of the coordinates along the geodesic are written explicitly
as $\partial_\eta$, while primes on the Jacobi scalars denote
differentiation with respect to $\eta$. Derivatives with respect to
$X^a$ vary the vertex while holding the source event $X'$ fixed.
The vertex derivatives are the physical fixed-source derivatives. Only the
conversion from the field radius $\rstar$ to $r$ is needed afterward.

\subsection{Geodesic deviation in the two product factors}

Consider a family of affinely parametrized geodesics
$\gamma^a(\eta,\varepsilon)$, with vertices
$X^a(\varepsilon)=\gamma^a(0,\varepsilon)$ and separation vector
$Z^a=\left.\partial_\varepsilon \gamma^a\right|_{\varepsilon=0}$.
Here $\varepsilon$ labels neighboring geodesics, and its derivative
is taken at fixed $\eta$. Quantities without a family argument refer
to the reference geodesic $\varepsilon=0$.
Differentiating the geodesic equation gives
\begin{equation}
\begin{aligned}
0={}&\partial_\eta^2 Z^a+2\Gamma^a_{bc}T^b\partial_\eta Z^c\\
&+(\partial_d\Gamma^a_{bc})Z^d T^b T^c.
\end{aligned}
\label{eq:app-linearized-geodesic}
\end{equation}
To express this covariantly, use the curvature convention
$R(A,B)C=\nabla_A\nabla_B C-\nabla_B\nabla_A C-\nabla_{[A,B]}C$.
The family parameters commute, so $[T,Z]=0$ and the torsion-free
connection gives $\nabla_{T}Z=\nabla_ZT$. Since $\nabla_{T}T=0$,
\begin{equation}
\nabla_{T}\nabla_{T}Z
=\nabla_{T}\nabla_ZT
=R(T,Z)T.
\label{eq:app-geodesic-deviation}
\end{equation}

Along the timelike geodesic, choose the orthonormal frame
\begin{equation}
  \label{eq:app-frame}
  \begin{aligned}
  T\cdot T &= -1, & N\cdot N &= 1,\\
  T\cdot N &= 0, & \nabla_{T}N &= 0.
  \end{aligned}
\end{equation}
In two dimensions, the unit orthogonal vector $N^a$ supplies the
only transverse direction and it is parallel transported along the
geodesic.
Expanding $Z=a T+j N$ therefore gives,
\begin{equation}
  \label{eq:app-geodesic-deviation-frame}
  \nabla_{T}\nabla_{T}Z=a''T+j''N.
\end{equation}
Using this together with Eq.~\eqref{eq:app-geodesic-deviation} provides transport equations for the scalars $a$ and $j$.

In two-dimensions the curvature tensor is determined by the Gaussian
curvature $K$,
\begin{equation}
R(A,B)C=K\bigl[(B\cdot C)A-(A\cdot C)B\bigr].
\end{equation}
This gives $R(T,Z)T=Kj N$.
Thus the geodesic deviation equation, Eq.~\eqref{eq:app-geodesic-deviation-frame}, reduces to the two scalar equations
\begin{equation}
a''=0,\qquad j''=Kj.
\label{eq:app-scalar-jacobi}
\end{equation}

For the conformally flat metric in Eq.~\eqref{eq:direct-m2-metric},
the Gaussian curvature follows from
\begin{equation}
K=-\frac{1}{2A}\frac{\dd^2\ln A}{\dd\rstar^2}.
\label{eq:app-m2-curvature}
\end{equation}
Using $\partial_{\rstar}=f(r)\partial_r$ and
$\partial_{\rstar}\ln A=2(3M-r)/r^2$ gives the explicit expression
in Eq.~\eqref{eq:direct-m2-curvature}.

The spherical factor illustrates the same construction with a
spacelike tangent. Center geodesic polar coordinates on the source
point and consider the great circles emanating from it. Let $j(\chi)$
be their transverse separation per unit change in launch angle at
geodesic distance $\chi$. Since the unit tangent on the sphere has
positive norm, the curvature expression above gives
$R(T,jN)T=-K_{\mathbb S^2}jN$, so its Jacobi equation is
\begin{equation}
\frac{\dd^2j}{\dd\chi^2}+K_{\mathbb S^2}(\chi)j=0,\qquad
j(0)=0,\qquad \frac{\dd j}{\dd\chi}(0)=1.
\label{eq:sphere-jacobi}
\end{equation}
The initial data describe zero separation at the pole and unit
initial spreading per unit launch angle. For the unit sphere,
$K_{\mathbb S^2}=1$, giving $j(\chi)=\sin\chi$, as also follows
from $\dd\Omega^2=\dd\chi^2+\sin^2\chi\,\dd\varphi^2$.
In flat space the same initial data give $j_{\rm flat}(\chi)=\chi$.

The van Vleck determinant is the inverse normalized volume expansion
of the geodesic map. With one transverse direction, this is the ratio
of flat to curved transverse spreading, giving
$\hat\Delta_{\mathbb S^2}=\chi/j(\chi)=\chi/\sin\chi$.
It tends to one at coincidence and diverges at the antipode
$\chi=\pi$, where the great circles focus. The opposite sign in the
$\Mtwo$ equation $j''=Kj$ follows from the timelike normalization.
The volume-expansion interpretation is the same.

For the timelike $\Mtwo$ family, unit normalization also constrains
the longitudinal separation.
Every geodesic in the family has $T\cdot T=-1$ giving
\begin{equation}
0=\left.\partial_\varepsilon(T\cdot T)\right|_{\varepsilon=0}
=2T\cdot\nabla_ZT =-2a'.
\label{eq:app-normalization-variation}
\end{equation}
Thus the longitudinal separation is constant along the geodesic although
its value need not vanish: a nonzero $a$ represents a longitudinal
displacement of the launch point.

\subsection{Jacobi systems for variations in rapidity and vertex position}
\label{sec:app-jacobi-systems}

The scalar Jacobi equation, Eq.~\eqref{eq:app-scalar-jacobi}, determines how a transverse separation
evolves along a geodesic. To specify a solution, we must choose how the
neighboring geodesics are launched, which fixes the initial separation
and its initial rate of change. We now specialize the family
$\gamma^a(\eta,\varepsilon)$ in two ways. Varying the initial
rapidity at a fixed vertex defines $J$. Displacing the vertex
transversely and parallel transporting the initial tangent defines
$J_c$.

In the first family we hold the vertex fixed,
$X^a(\varepsilon)=X^a(0)$, and vary the rapidity as
$\psi+\varepsilon$. Because the initial position does not depend on
$\varepsilon$, the separation vector vanishes at launch,
\begin{equation}
Z^a(0)=\left.\frac{\partial \gamma^a(0,\varepsilon)}
{\partial\varepsilon}\right|_{\varepsilon=0}=0.
\end{equation}
The initial tangents, however, differ. From the launch data in
Eq.~\eqref{eq:direct-ray-data},
\begin{equation}
T^a(0,\varepsilon)
=\frac{1}{\sqrt{A(r)}}
\bigl(-\cosh(\psi+\varepsilon),\sinh(\psi+\varepsilon)\bigr),
\end{equation}
where $r$ is the common vertex radius. Differentiating with respect
to the rapidity gives
\begin{equation}
\left.\frac{\partial T^a(0,\varepsilon)}{\partial\varepsilon}
\right|_{\varepsilon=0}
=\frac{1}{\sqrt{A(r)}}(-\sinh\psi,\cosh\psi)=N^a(0).
\end{equation}
At the common vertex, this ordinary derivative also equals the
covariant derivative along the family: the connection term is
proportional to $Z^a(0)$ and therefore vanishes. Using
$\nabla_T Z=\nabla_Z T$, we obtain $\nabla_T Z(0)=N(0)$.
Thus neighboring geodesics have zero initial separation and a unit initial
rate of transverse separation per unit change in rapidity.

In the decomposition $Z=aT+jN$, the condition $Z(0)=0$ gives
$a(0)=j(0)=0$. Since $a$ is constant along the geodesic, it vanishes
everywhere, so the separation is purely transverse. Denoting its
scalar coefficient by $J$, we have $Z=JN$ and $J(0)=0$.
Finally, $N$ is parallel transported, so $\nabla_T Z=J'N$.
The initial condition $\nabla_T Z(0)=N(0)$ therefore gives $J'(0)=1$.

For the transverse vertex family, take
\begin{equation}
\left.\frac{\dd X^a(\varepsilon)}{\dd\varepsilon}\right|_{\varepsilon=0}
=N^a(0)
\label{eq:app-transverse-family}
\end{equation}
and parallel transport the initial tangent along $X(\varepsilon)$.
This gives $Z(0)=N(0)$ and $\nabla_T Z(0)=0$, so the separation
field is $J_c N$, with $J_c(0)=1$ and $J_c'(0)=0$.
Thus the two scalars obey
\begin{equation}
\begin{aligned}
J''&=KJ, & J(0)&=0, & J'(0)&=1,\\
J_c''&=KJ_c, & J_c(0)&=1, & J_c'(0)&=0,
\end{aligned}
\label{eq:direct-jacobi}
\end{equation}
with $K=K(r^{\rm geo}(\eta))$ evaluated along the geodesic.

To relate $J$ to the van Vleck determinant, compare neighboring geodesics
at the same affine distance $\eta$, with initial rapidities differing by
$\dd\psi$. Their separation vector is $J N^a\dd\psi$.
Because $N$ is unit spacelike, their transverse separation before a
conjugate point, where $J>0$, is
\begin{equation}
\dd\ell_\perp=J(\eta)\,\dd\psi.
\end{equation}
In flat space, the same initial conditions and $J''=0$ give
$J_{\rm flat}=\eta$, so the corresponding separation is
$\dd\ell_{\perp,\rm flat}=\eta\,\dd\psi$. Thus $J/\eta$
measures transverse spreading relative to flat space.

This is also the ratio of volume elements. In the coordinates
$(\eta,\psi)$, the coordinate vectors are $T$ and $JN$. The
orthonormality of $T$ and $N$ gives
\begin{equation}
\dd s_{\Mtwo}^2=-\dd\eta^2+J^2\dd\psi^2,
\qquad \dd V=J\,\dd\eta\,\dd\psi.
\end{equation}
The flat-space volume element is $\eta\,\dd\eta\,\dd\psi$.
As for the sphere, the van Vleck determinant is the inverse normalized
volume expansion, giving $\hat\Delta_{\Mtwo}=\eta/J$ and hence the amplitude
relation in Eq.~\eqref{eq:direct-jacobi-amplitude}. The van Vleck
determinant of the product geometry is the product of the two factors,
so the conformal Hadamard amplitude is
\begin{equation}
\hat U=\dvv\left(\frac{\chi}{\sin\chi}\right)^{1/2}.
\label{eq:direct-product-geometry}
\end{equation}
The direct distribution enforces $\chi=\eta$. On the first angular
branch, $0<\chi<\pi$, its modes therefore require the van Vleck
amplitude on $\Mtwo$ only for $0<\eta<\pi$.

The remaining task is to vary the amplitude while holding the source
event fixed. This requires the companion $J_c$ and the parameter
derivatives of $J$ derived below.

\begin{figure*}[t]
\includegraphics[width=\textwidth]{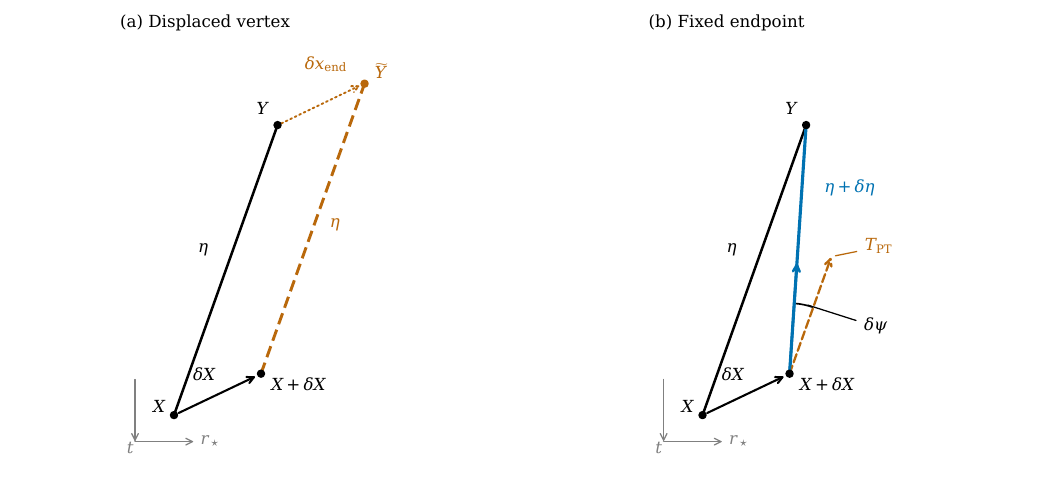}
\caption{Adjustment of a past-directed geodesic at fixed source endpoint. The black geodesic connects the field point $X$ to the source point $Y=X'$
with affine length $\eta$.
(a) Moving the vertex to $X+\delta X$, parallel transporting the
initial tangent, and retaining the same length gives the dashed
orange geodesic, whose endpoint $\widetilde Y$ generally differs
from $Y$.
(b) The blue geodesic reconnects the displaced vertex to $Y$.
Its initial tangent has rapidity $\delta\psi$ relative to the
parallel-transported reference tangent $T_{\rm PT}$ (dashed orange
arrow), and its length is $\eta+\delta\eta$.
The first-order adjustments obey
Eq.~\eqref{eq:app-fixed-endpoint-constraints}.
}
\label{fig:fixed-endpoint-geometry}
\end{figure*}

\subsection{Parameter derivatives of the Jacobi scalar}

We next need the change in $J$ as we move between neighboring geodesics.
For each of the two families defined in
Sec.~\ref{sec:app-jacobi-systems}, write this scalar as
$J(\eta,\varepsilon)$, with $J(\eta,0)=J(\eta)$ on the reference
geodesic. Differentiating on the reference geodesic defines
\begin{equation}
\left.\frac{\partial J(\eta,\varepsilon)}{\partial\varepsilon}
\right|_{\varepsilon=0}
=\begin{cases}
w(\eta), & \text{varying $\psi$ at fixed $X$},\\
w_c(\eta), & \text{shifting $X$ transversely}.
\end{cases}
\end{equation}
Here $J(\eta,\varepsilon)$ belongs to the chosen family, so these
are generally different derivatives. At fixed vertex the rapidity is
$\psi+\varepsilon$, so $w=\partial J/\partial\psi$ at the
reference rapidity $\psi$. For $w_c$, the vertex moves according to
Eq.~\eqref{eq:app-transverse-family} and the initial tangent is
parallel transported.
The quantity $w_c$ measures the change in the point-source Jacobi scalar $J$
between geodesics. The quantity $J_c$ measures their separation.

We now obtain transport equations for $w$ and $w_c$. First, differentiate $J''=K(r^{\rm geo})J$
with respect to the family parameter at fixed $\eta$,
\begin{equation}
\partial_\eta^2\!\left(\frac{\partial J}{\partial\varepsilon}\right)
=K\frac{\partial J}{\partial\varepsilon}
+K_{,r}\frac{\partial r^{\rm geo}}{\partial\varepsilon}J.
\label{eq:app-differentiated-jacobi}
\end{equation}
All quantities here are evaluated at $\varepsilon=0$, and
$K_{,r}=\left.\dd K/\dd r\right|_{r=r^{\rm geo}}=-6M/(r^{\rm geo})^2$.
The radial derivatives follow from the separation fields already
found, $JN$ and $J_cN$. Using
$\dd r/\dd\rstar=f(r)$ and $N^1=-\partial_\eta t^{\rm geo}$ gives
\begin{equation}
\begin{aligned}
&\left.\frac{\partial r^{\rm geo}}{\partial\varepsilon}\right|_{\varepsilon=0}\\
&\quad=-f(r^{\rm geo})(\partial_\eta t^{\rm geo})
\begin{cases}
J, & \text{varying $\psi$ at fixed $X$},\\
J_c, & \text{shifting $X$ transversely}.
\end{cases}
\end{aligned}
\end{equation}
Substituting these into Eq.~\eqref{eq:app-differentiated-jacobi}
gives the two additional transport equations,
\begin{align}
w''&=Kw-K_{,r}f(r^{\rm geo})(\partial_\eta t^{\rm geo})J^2,
\nonumber\\
w_c''&=Kw_c-K_{,r}f(r^{\rm geo})(\partial_\eta t^{\rm geo})JJ_c.
\label{eq:direct-jacobi-sensitivities}
\end{align}
Every member of either family has the same point-source initial
data, $J(0,\varepsilon)=0$ and
$\partial_\eta J(0,\varepsilon)=1$. Differentiating these data
therefore supplies
\begin{equation}
w(0)=w'(0)=w_c(0)=w_c'(0)=0.
\end{equation}
Together with $J$ and $J_c$, these equations determine $w$ and $w_c$
along each geodesic. Both derivatives compare geodesics at fixed affine
distance, so their far endpoints generally move. The next subsection
combines them with changes in geodesic length and initial rapidity to obtain
the required derivatives at fixed source event.

\subsection{Holding the source event fixed}

The derivatives $w$ and $w_c$ compare neighboring geodesics at the same
affine distance. A field-point derivative moves the vertex
while keeping the source event $X'$ fixed. To impose this condition, we
combine the two families above with a longitudinal displacement of
the vertex and a change in the total geodesic length.

Write the infinitesimal vertex displacement as
\begin{equation}
\delta X^a=\delta X_\parallel T^a(0)+\delta X_\perp N^a(0).
\end{equation}
Here $\delta X_\parallel$ and $\delta X_\perp$ are longitudinal and
transverse components of the prescribed vertex displacement,
\begin{equation}
  \label{eq:6}
  \delta X_\parallel=-T_a(0)\delta X^a,\qquad
  \delta X_\perp=N_a(0)\delta X^a.
\end{equation}

The geodesic from the displaced vertex must still reach the original
source event. Its initial direction and total length must therefore be
allowed to change. To compare initial directions at the two vertices,
we parallel transport the original tangent to the displaced vertex as in the transverse
vertex family.
This supplies a reference direction at the new vertex. Let
$\delta\psi$ be the rapidity of the new initial tangent relative to
this direction and $\delta\eta$ the change in total length. Requiring
the new geodesic to reach $X'$ determines both quantities from $\delta X^a$.
Figure~\ref{fig:fixed-endpoint-geometry} illustrates this construction.

A longitudinal shift contributes $\delta X_\parallel T(\eta)$ to the endpoint
displacement, while a change in length contributes
$\delta\eta\,T(\eta)$. The transverse vertex shift and the change in rapidity
contribute $\delta X_\perp J_cN(\eta)$ and $\delta\psi\,JN(\eta)$, respectively.
Adding these contributions gives
\begin{equation}
\begin{aligned}
\delta\gamma_{\rm end}
={}&(\delta X_\parallel+\delta\eta)T(\eta)\\
&+(\delta X_\perp J_c+\delta\psi J)N(\eta).
\end{aligned}
\end{equation}
Since $T(\eta)$ and $N(\eta)$
are independent, keeping the source event fixed requires both coefficients to
vanish,
\begin{equation}
\delta\eta=-\delta X_\parallel,\qquad
\delta\psi=- \frac{J_c}{J} \delta X_\perp,
\label{eq:app-fixed-endpoint-constraints}
\end{equation}
with $J$ and $J_c$ evaluated at the source event. The first relation gives
$\delta\eta=T_a(0)\delta X^a$, hence
$\partial_{a}\eta=T_a(0)$ at fixed $X'$, recovering
Eq.~\eqref{eq:direct-distance-gradient} in the main text.

A longitudinal vertex displacement also changes where the initial
conditions for $J$ are imposed. This contribution is not included in
$w$ or $w_c$. To compute it, introduce a longitudinal family whose
vertex lies at affine position $\alpha$ along the reference geodesic.
Write its point-source Jacobi scalar as $J(\eta,\alpha)$, where
$\eta$ is measured from the shifted vertex.

The reference solutions $J$ and $J_c$ form a basis for the linear
Jacobi equation. To construct the solution launched at the shifted
vertex, let $s$ denote affine position measured from the original
vertex and write
\begin{equation}
q(s)=c_1J(s)+c_2J_c(s).
\end{equation}
The new point-source initial conditions are $q(\alpha)=0$ and
$q'(\alpha)=1$, so the coefficients must satisfy
\begin{equation}
\begin{aligned}
c_1J(\alpha)+c_2J_c(\alpha)&=0,\\
c_1J'(\alpha)+c_2J_c'(\alpha)&=1.
\end{aligned}
\end{equation}
The Wronskian $J_cJ'-J_c'J$ of the two Jacobi solutions is constant because
$(J_cJ'-J_c'J)'=J_cJ''-J_c''J=0$. Its value at launch is one.
Consequently,
\begin{equation}
J_c(\alpha)J'(\alpha)-J_c'(\alpha)J(\alpha)=1,
\end{equation}
and solving the two initial-condition equations gives
$c_1=J_c(\alpha)$ and $c_2=-J(\alpha)$.
Distance $\eta$ from the shifted vertex corresponds to
$s=\eta+\alpha$, hence $J(\eta,\alpha)=q(\eta+\alpha)$ and
\begin{equation}
J(\eta,\alpha)
=J(\eta+\alpha)J_c(\alpha)-J_c(\eta+\alpha)J(\alpha).
\end{equation}
At $\eta=0$ the two terms
cancel, while their $\eta$ derivative equals the Wronskian. Thus
$J(0,\alpha)=0$ and $\partial_\eta J(0,\alpha)=1$, as required.
Its derivative at fixed distance from the shifted vertex is
\begin{equation}
\left.\frac{\partial J(\eta,\alpha)}{\partial\alpha}\right|_{\alpha=0}
=J'(\eta)-J_c(\eta).
\label{eq:app-jacobi-reanchoring}
\end{equation}

To combine these results, make the independent inputs to the
endpoint value explicit. Write this value temporarily as
$\mathcal J(\lambda,\alpha,\beta,\vartheta)$, where $\lambda$ is
the total geodesic length, $\alpha$ and $\beta$ parametrize
longitudinal and transverse vertex shifts, and $\vartheta$ is the
rapidity of the new initial tangent relative to the parallel-transported tangent.
The reference configuration is $(\lambda,\alpha,\beta,\vartheta)
=(\eta,0,0,0)$, with $\mathcal J(\eta,0,0,0)=J(\eta)$.

Changing only $\lambda$ leaves the vertex and launch direction
fixed and moves the evaluation point along the same geodesic.
Consequently, $\mathcal J(\lambda,0,0,0)=J(\lambda)$ and
\begin{equation}
\left.\partial_\lambda\mathcal J\right|_{(\eta,0,0,0)}
=\left.\frac{\dd J(\lambda)}{\dd\lambda}\right|_{\lambda=\eta}
=J'(\eta).
\end{equation}
Together with the preceding results for the vertex shifts and initial
rapidity, this gives the four partial derivatives at the reference
configuration,
\begin{equation}
\begin{aligned}
\partial_\lambda\mathcal J&=J',
&\partial_\alpha\mathcal J&=J'-J_c,\\
\partial_\beta\mathcal J&=w_c,
&\partial_\vartheta\mathcal J&=w.
\end{aligned}
\end{equation}
The second is the longitudinal derivative obtained
in Eq.~\eqref{eq:app-jacobi-reanchoring}. The last two describe a transverse
vertex shift and a change in rapidity, respectively. %

For the displaced connecting geodesic, these inputs change by
$\delta\lambda=\delta\eta$, $\delta\alpha=\delta X_\parallel$,
$\delta\beta=\delta X_\perp$, and
$\delta\vartheta=\delta\psi$. The total differential, or equivalently
the first-order Taylor expansion of $\mathcal J$, therefore gives
\begin{equation}
\begin{aligned}
\delta J={}&(\partial_\lambda\mathcal J)\delta\eta
 +(\partial_\alpha\mathcal J)\delta X_\parallel\\
&+(\partial_\beta\mathcal J)\delta X_\perp
 +(\partial_\vartheta\mathcal J)\delta\psi.
\end{aligned}
\end{equation}
Substituting the four derivatives and then imposing the
fixed-source constraints in Eq.~\eqref{eq:app-fixed-endpoint-constraints} yields
\begin{equation}
\begin{aligned}
\delta J
&=J'\delta\eta+w\delta\psi
  +\delta X_\parallel(J'-J_c)+\delta X_\perp w_c\\
&=-\delta X_\parallel J_c+\delta X_\perp\left(w_c-\frac{wJ_c}{J}\right).
\end{aligned}
\label{eq:app-total-jacobi-variation}
\end{equation}

The amplitude relation gives
$\delta\ln\dvv=\tfrac12(\delta\eta/\eta-\delta J/J)$.
Substituting the changes at fixed source gives
\begin{equation}
\begin{aligned}
\delta\ln\dvv={}&
\delta X_\parallel\left(-\frac{1}{2\eta}+\frac{J_c}{2J}\right)\\
&+\frac{\delta X_\perp}{2J}\left(\frac{wJ_c}{J}-w_c\right).
\end{aligned}
\end{equation}
Finally, using $\delta X_\parallel=-T_a(0)\delta X^a$ and
$\delta X_\perp=N_a(0)\delta X^a$
and reading off the coefficient of $\delta X^a$ recovers
Eq.~\eqref{eq:direct-vertex-gradients}. This is the derivative with
respect to the physical field event at fixed source event. Converting
the radial component as in Sec.~\ref{sec:direct-transport} gives
the derivative with respect to $r$.

\section{Geodesic distance and van Vleck amplitude near coincidence}
\label{app:coincidence}

Near coincidence the retarded and direct modes both approach $1/2$.
Computing their small difference and its field-point derivatives
requires accurate values of the geodesic distance $\eta$, the van Vleck
amplitude $\dvv$, and their field-point derivatives. Inverting the
endpoint map of Sec.~\ref{sec:direct-spectral-construction} loses
accuracy at short lookback because all initial rapidities map to the
field point at $\eta=0$. We therefore compute these six quantities from
a local expansion. We also use the expansion to check how rapidly the
regularized mode vanishes at coincidence
(Sec.~\ref{sec:direct-coincidence-handoff}).

\subsection{Recurrences for the local expansion}

The direct mode in Eq.~\eqref{eq:gdirect} depends on the geodesic
distance $\eta$ and the van Vleck factor $\dvv$ on $\Mtwo$. We obtain
both by solving the equations for the world function and the van Vleck
determinant order by order in the separation between the two
points~\cite{Poisson:2011nh,Ottewill:2009uj}. In the coordinates
$(t,\rstar)$ the metric on $\Mtwo$ is
\begin{equation}
\dd s^2_{\Mtwo}=A\left(-\dd t^2+\dd\rstar^2\right),
\qquad A=\frac{f}{r^2}.
\label{eq:m2-conformally-flat}
\end{equation}
We hold the field point $X=(t,\rstar)$ fixed and write the source
point as $X'=(t-s,\rstar+y)$. Thus $s=t-t'$ is the lookback and
$y=\rstar'-\rstar$ is the radial offset in tortoise coordinates. We
treat these offsets as independent, so the coefficients can be used
for any worldline through $X$. The world function
$\varsigma=-\eta^2/2$ satisfies
$g^{a'b'}\partial_{a'}\varsigma\,\partial_{b'}\varsigma=2\varsigma$.
Using the metric in Eq.~\eqref{eq:m2-conformally-flat} gives
\begin{equation}
\langle\varsigma,\varsigma\rangle=2A(y)\,\varsigma,
\qquad
\langle a,b\rangle=\partial_ya\,\partial_yb-\partial_sa\,\partial_sb,
\label{eq:local-world-function-equation}
\end{equation}
where $A(y)$ is the conformal factor at the source radius. We expand
\begin{equation}
\varsigma=\sum_{n\ge2}\varsigma_n(s,y),\qquad
A(y)=\sum_{k\ge0}A_ky^k,
\end{equation}
where $\varsigma_n$ collects all terms of total degree $n$ in $(s,y)$.
We compute the coefficients $A_k$ using $\dd r/\dd\rstar=f$. To
quadratic order the metric enters only through its value at the field
point, so $\varsigma_2=A_0(y^2-s^2)/2$. It follows that
$\langle\varsigma_2,\varsigma_n\rangle
=A_0(s\partial_s+y\partial_y)\varsigma_n=nA_0\varsigma_n$.
Collecting terms of degree $n$ in
Eq.~\eqref{eq:local-world-function-equation}, we can therefore solve
for $\varsigma_n$ using only lower orders,
\begin{equation}
\varsigma_n=\frac{\displaystyle
2\sum_{k=1}^{n-2}A_ky^k\varsigma_{n-k}
-\sum_{i=3}^{n-1}\langle\varsigma_i,\varsigma_{n+2-i}\rangle}
{2(n-1)A_0},\qquad n\ge3.
\label{eq:local-world-function-recurrence}
\end{equation}

Once we have the world function, we use it to compute $\dvv$. On
$\Mtwo$ the transport equation for $\dvv$, multiplied by the
conformal factor $A$, reads
\begin{equation}
2\langle\varsigma,\dvv\rangle
+\bigl[(\partial_y^2-\partial_s^2)\varsigma-2A(y)\bigr]\dvv=0,
\label{eq:local-van-vleck-equation}
\end{equation}
with $\dvv=1$ at coincidence. We again collect terms by total degree,
writing $\dvv=\sum_{n\ge0}D_n(s,y)$ with $D_0=1$. Let
$b_n=(\partial_y^2-\partial_s^2)\varsigma_{n+2}-2A_ny^n$ be the
degree-$n$ term in the square brackets. Equating terms of degree $n$
in Eq.~\eqref{eq:local-van-vleck-equation} then gives
\begin{equation}
D_n=-\frac{\displaystyle
2\sum_{i=3}^{n+1}\langle\varsigma_i,D_{n+2-i}\rangle
+\sum_{i=1}^{n}b_iD_{n-i}}{2nA_0},\qquad n\ge1.
\label{eq:local-van-vleck-recurrence}
\end{equation}
Because $b_n$ contains second derivatives of $\varsigma_{n+2}$, we
need the world function to two orders beyond the van Vleck expansion. We compute $\varsigma_n$ through degree 58 and $D_n$
through degree 56 in extended precision.

For the force we differentiate with respect to the field point while
holding the source event fixed. Varying $t$ changes only the lookback,
so $\partial_t=\partial_s$. Varying $r$ changes both the expansion
coefficients and the offset $y=\rstar'-\rstar$, with
$\partial_r y=-1/f$. Writing $\partial_R$ for differentiation of the
coefficients at fixed $(s,y)$, we obtain
\begin{align}
\partial_t\eta&=-\frac{\partial_s\varsigma}{\eta},\nonumber\\
\partial_r\eta&=\frac{f^{-1}\partial_y\varsigma-\partial_R\varsigma}{\eta},
\nonumber\\
\partial_t\ln\dvv&=\frac{\partial_s\dvv}{\dvv},\nonumber\\
\partial_r\ln\dvv&=\frac{\partial_R\dvv-f^{-1}\partial_y\dvv}{\dvv}.
\label{eq:local-ingredient-derivatives}
\end{align}
We compute $\partial_R$ by evaluating each coefficient at $r+ih$
for small real $h$ and dividing its imaginary part by $h$~\cite{SquireTrapp1998}. At coincidence $\eta$ vanishes and its derivatives
depend on the direction from which the source approaches the field
point. For a history with $v=\dd y/\dd s$ at $s=0$, the quadratic
term $\varsigma_2$ gives the limits
$\partial_t\eta=r^{-1}[f/(1-v^2)]^{1/2}$ and
$\partial_r\eta=v\,\partial_t\eta/f$.

\subsection{Matching the local expansion to the geodesic and Jacobi solutions}

To determine how far along a given history we can use the local
expansion, we evaluate $\eta$, $\dvv$, and the four derivatives in
Eq.~\eqref{eq:local-ingredient-derivatives} at two truncation orders.
We shorten the interval until the two evaluations agree to
$5\times10^{-14}$ for all six quantities at the test points,
including those where we join the two representations. At $r=6M$ we
can use the local expansion alone out to $s_{\rm loc}=9M$ on all
three histories of
Sec.~\ref{sec:frequency-benchmarks}.

We join the local expansions of these quantities to the values obtained
from the geodesic and Jacobi equations over
$s_{\rm loc}\le s\le s_{\rm loc}+w$, with $w=0.5M$ at $r=6M$.
For each of the six quantities $q$ we use
\begin{equation}
\begin{split}
q&=(1-S)\,q_{\rm local}+S\,q_{\rm transported},\\
S&=z^3(10-15z+6z^2),
\end{split}
\label{eq:local-blend}
\end{equation}
where $z=(s-s_{\rm loc})/w$. The weight increases from zero to one
with vanishing first and second derivatives at both ends, so $q$
joins smoothly to the local expansion at one end and to the
transported solution at the other. On the three benchmark histories
the two agree throughout the overlap to the accuracy reported in
Sec.~\ref{sec:direct-coincidence-handoff}.

All multipoles on a given history use the same six functions. We
store them as piecewise Chebyshev series in lookback so that each
multipole can evaluate them at its own quadrature nodes. Near the
end of direct support we integrate in $u=\sqrt{\pi-\eta}$
(Sec.~\ref{sec:direct-support-quadrature}). On this last interval we
use $\eta$ as the argument of the series and obtain the lookback
$s_\pi$ by evaluating $s(\eta)$ at $\eta=\pi$.

\subsection{Leading term of the regularized mode}

We can check the numerical subtraction near coincidence by finding
the first term at which the retarded and direct modes differ. For the
retarded mode we expand the potential and the solution of the
characteristic equation in the null separations $a=u-u'=s+y$ and
$b=v-v'=s-y$. The characteristic data fix the coefficients on both
axes,
\begin{gather}
\widehat V_\ell\bigl(\rstar+(a-b)/2\bigr)
=\sum_{p,q}v_{pq}a^pb^q,
\\
g_\ell^{\rm ret}=\sum_{m,n}c_{mn}a^mb^n,
\\
c_{00}=\frac{1}{2},\qquad c_{m0}=c_{0n}=0\quad(m,n>0),
\end{gather}
where $\widehat V_\ell=f[\ell(\ell+1)/r^2+2M/r^3]/4$. The
characteristic equation gives the recurrence
\begin{equation}
c_{m+1,n+1}=-\frac{\displaystyle
\sum_{p=0}^{m}\sum_{q=0}^{n}v_{pq}c_{m-p,n-q}}
{(m+1)(n+1)}.
\label{eq:local-retarded-recurrence}
\end{equation}
For the direct mode, Eq.~\eqref{eq:gdirect} gives
$g_\ell^{\rm d}=\tfrac12\dvv B_\ell(\eta)$ near coincidence, where
$B_\ell(\eta)=P_\ell(\cos\eta)\sqrt{\sin\eta/\eta}$. Its expansion begins
\begin{equation}
B_\ell=1-\frac{3\lambda+1}{12}\eta^2
+\frac{45\lambda^2+30\lambda+2}{2880}\eta^4+O(\eta^6),
\end{equation}
where $\lambda=\ell(\ell+1)$. Substituting $\eta^2=-2\varsigma$ and
the series for $\dvv$ gives the direct mode in the same offsets
$(s,y)$ as the retarded mode. All terms through degree five cancel in
the difference. At degree six we obtain Eq.~\eqref{eq:leading-residual},
which is independent of $\ell$. On the circular orbit at $r=6M$,
$y=0$ and this term reduces to $(\Delta t/M)^6/1693052928$, in
agreement with Ref.~\cite{Casals:2019heg}.

\section{Tail model coefficients and integrals to infinity}
\label{app:tail-integration}

This appendix gives what is needed to evaluate the tail model of
Sec.~\ref{sec:tail},
\begin{subequations}\label{eq:tail-model-explicit}
\begin{align}
 g_\ell^{\rm tail}&=g_\ell^{\rm P}+g_\ell^{\rm QNM},\\
 g_\ell^{\rm P}&=\frac{A_{\ell,0}}{\mathcal T^p}
 +\frac{A_{\ell,1}}{\mathcal T^{p+1}}
 +\frac{A_{\ell,2}+B_{\ell,2}\log\mathcal T}{\mathcal T^{p+2}},
 \label{eq:tail-price-explicit}\\
 g_\ell^{\rm QNM}&=\operatorname{Re}\!\left[
 C_\ell\,q_\ell(r')\,q_\ell(r)\,e^{-i\omega_\ell s}\right],
 \label{eq:tail-qnm-explicit}
\end{align}
\end{subequations}
with $\mathcal T=s/(2M)$ and $p=2\ell+3$.
Section~\ref{app:tail-frequency} states the frequency-domain
representation from which both terms come.
Section~\ref{app:tail-price} gives the coefficients $A_{\ell,0}$,
$A_{\ell,1}$, $A_{\ell,2}$, and $B_{\ell,2}$, which depend on the two
radii. Section~\ref{app:tail-qnm} gives the frequency $\omega_\ell$,
the radial profile $q_\ell$, and the excitation factor $C_\ell$.
Section~\ref{app:tail-integrals} gives the integrals of each term to
infinite lookback on a bound geodesic, and
Sec.~\ref{app:tail-summary} summarizes and gives their cost.

\subsection{Frequency-domain representation}
\label{app:tail-frequency}

Both parts of the tail model come from the transform of the mode in the
lookback $s$ at fixed radii,
\begin{equation}
 \hat g_\ell(\omega)=\int_0^\infty g_\ell\,e^{i\omega s}\,\dd s,
 \qquad
 g_\ell=\frac1{2\pi}\int\hat g_\ell(\omega)\,e^{-i\omega s}\,\dd\omega,
 \label{eq:tail-transform}
\end{equation}
with the inverse taken along a line above the real axis.
Equation~\eqref{eq:null} with the data of Eq.~\eqref{eq:chardata}
becomes a radial equation with a unit source,
\begin{equation}
 \left[\frac{\dd^2}{\dd \rstar'^2}+\omega^2-4V_\ell(r')\right]
 \hat g_\ell=-\delta(\rstar'-\rstar).
 \label{eq:tail-radial-equation}
\end{equation}
Let $q^{\rm in}_\ell$ and $q^{\rm up}_\ell$ be the homogeneous solutions
with $q^{\rm in}_\ell\to e^{-i\omega\rstar}$ at the horizon and
$q^{\rm up}_\ell\to e^{+i\omega\rstar}$ at infinity.
Their radial Wronskian is
$W(\omega)=q^{\rm in}_\ell\,\partial_{\rstar}q^{\rm up}_\ell
-q^{\rm up}_\ell\,\partial_{\rstar}q^{\rm in}_\ell$.
Then
\begin{equation}
 \hat g_\ell(\omega)=-\frac{q^{\rm in}_\ell(r_<)\,q^{\rm up}_\ell(r_>)}
 {W(\omega)},
 \label{eq:tail-frequency-green}
\end{equation}
with $r_<$ and $r_>$ the smaller and larger of $r$ and $r'$. For $s>0$
the contour closes in the lower half plane, where $\hat g_\ell$ has two
kinds of singularity~\cite{Leaver:1986gd}. The zeros of $W$ are the
quasinormal frequencies, and their residues give the ringing of
Sec.~\ref{app:tail-qnm}. The solution $q^{\rm up}_\ell$ has a branch cut
along the negative imaginary axis, $\omega=-i\kappa$ with $\kappa>0$.
The discontinuity of $\hat g_\ell$ across the cut is proportional to
$q^{\rm in}_\ell(r')\,q^{\rm in}_\ell(r)$~\cite{Casals:2012ng}, so with $z=2M\kappa$ and
$\mathcal T=s/(2M)$ the cut contributes
\begin{equation}
 g^{\rm cut}_\ell=\int_0^\infty w_\ell(z)\,
 q^{\rm in}_\ell(r',z)\,q^{\rm in}_\ell(r,z)\,e^{-z\mathcal T}\,\dd z,
 \label{eq:tail-cut}
\end{equation}
with a density $w_\ell(z)$ that depends on neither radius. At late
times only small $z$ contributes, and the Price series is the expansion
of Eq.~\eqref{eq:tail-cut} about $z=0$~\cite{Casals:2015nja}.

\subsection{Price coefficients}
\label{app:tail-price}

Casals and
Ottewill~\cite{Casals:2012tb,Casals:2015nja} expanded
Eq.~\eqref{eq:tail-cut} about $z=0$ for arbitrary radii. We keep the
first four terms of their expansion, one of which is logarithmic. At
large radii the leading term is the familiar Price
tail~\cite{Price:1971fb,Price:1972pw,Leaver:1986gd,Andersson:1996cm}. Here we
list the formulas needed to evaluate the coefficients of
Eq.~\eqref{eq:tail-price-explicit}, in our normalization.

\paragraph*{Coefficients.}
With decay exponent $p=2\ell+3$, $x=r/(2M)$ and $x'=r'/(2M)$,
the coefficients are (Sec.~VII of Ref.~\cite{Casals:2015nja})
\begin{align}
 A_{\ell,0}&=\Gamma(p)\,d_{\ell,0,0}R_{\ell,0},\nonumber\\
 A_{\ell,1}&=\Gamma(p+1)\left[d_{\ell,0,0}R_{\ell,1}
 +d_{\ell,1,0}R_{\ell,0}\right],\nonumber\\
 A_{\ell,2}&=\Gamma(p+2)\bigl[d_{\ell,0,0}R_{\ell,2}
 +d_{\ell,1,0}R_{\ell,1}\nonumber\\
 &\qquad+\left(d_{\ell,2,0}+\psi(p+2)\,d_{\ell,2,1}\right)
 R_{\ell,0}\bigr],\nonumber\\
 B_{\ell,2}&=-\Gamma(p+2)\,d_{\ell,2,1}R_{\ell,0},
 \label{eq:tail-coefficients}
\end{align}
with $\psi$ the digamma function. The $d_{\ell,n,b}$ are constants and
the radial dependence is in the products
\begin{equation}
 R_{\ell,j}(r',r)=\sum_{a=0}^{j}a_{\ell,a}(x')\,a_{\ell,j-a}(x)
 \label{eq:tail-radial-products}
\end{equation}
of radial functions $a_{\ell,j}$. Both are given below. The
first line of Eq.~\eqref{eq:tail-coefficients} is
Eq.~\eqref{eq:tail-leading}, with
$\alpha_\ell=\Gamma(2\ell+3)\,d_{\ell,0,0}$.

\paragraph*{Density coefficients.}
The $d_{\ell,n,b}$ are the coefficients of $z^{2\ell+2+n}(\log z)^b$ in
the expansion of the density $w_\ell(z)$ of Eq.~\eqref{eq:tail-cut}
about $z=0$.

For $\ell\ge1$, in our normalization (Sec.~V of
Ref.~\cite{Casals:2015nja}),
\begin{align}
 d_{\ell,0,0}&=(-1)^{\ell+1}\,2^{1-2\ell}
 \left[\frac{\ell!}{(2\ell-1)!!\,(2\ell+1)!!}\right]^2,\nonumber\\
 \frac{d_{\ell,1,0}}{d_{\ell,0,0}}&=
 \frac{32\ell^3+63\ell^2+7\ell-23}{2\Delta_\ell}-4H_\ell,\nonumber\\
 \frac{d_{\ell,2,1}}{d_{\ell,0,0}}&=
 \frac{15\ell^2+15\ell-11}{\Delta_\ell}\equiv\lambda_\ell,
 \label{eq:tail-density}\\
 \frac{d_{\ell,2,0}}{d_{\ell,0,0}}&=
 \lambda_\ell\left(\log2+\gamma_E+H_\ell-4H_{2\ell}\right)
 +8H_\ell^2-8H_\ell\nonumber\\
 &\quad-3H^{(2)}_\ell-\frac{\pi^2}{3}
 +\frac{\Pi_\ell}{4\Delta_\ell^2},\nonumber
\end{align}
where $\Delta_\ell=(2\ell-1)(2\ell+1)(2\ell+3)$,
$H_\ell=\sum_{j=1}^{\ell}1/j$, $H^{(2)}_\ell=\sum_{j=1}^{\ell}1/j^2$,
$\gamma_E$ is Euler's constant, and
\begin{equation}
\begin{split}
 \Pi_\ell={}&512\ell^6+2016\ell^5+1616\ell^4-1472\ell^3\\
 &-1128\ell^2+722\ell-59.
\end{split}
\end{equation}

For $\ell=0$,
\begin{gather}
 d_{0,0,0}=-2,\qquad d_{0,1,0}=-\frac{23}{3},\qquad
 d_{0,2,1}=-\frac{22}{3},\nonumber\\
 \begin{split}
 d_{0,2,0}&=\frac{2\pi^2}{3}
 -\frac{22}{3}(\log2+\gamma_E)-\frac{85}{18}.
 \end{split}
 \label{eq:tail-monopole-density}
\end{gather}
Table~\ref{tab:tail-density} lists the density coefficient ratios needed to evaluate the tail coefficients in Eq.~\eqref{eq:tail-coefficients} through  $\ell\le 5$.

\begin{table}[t]
\caption{Density coefficients of the Price series,
Eqs.~\eqref{eq:tail-density} and~\eqref{eq:tail-monopole-density},
relative to the leading one, $d_{\ell,0,0}=\alpha_\ell/\Gamma(2\ell+3)$.}
\label{tab:tail-density}
\begin{ruledtabular}
\begin{tabular}{crrr}
$\ell$ & $d_{\ell,1,0}/d_{\ell,0,0}$ & $d_{\ell,2,0}/d_{\ell,0,0}$ & $d_{\ell,2,1}/d_{\ell,0,0}$ \\
\colrule
0 & $3.833333$ & $3.729240$ & $3.666667$ \\
1 & $-1.366667$ & $-8.561853$ & $1.266667$ \\
2 & $-3.623810$ & $-2.771078$ & $0.752381$ \\
3 & $-5.065079$ & $3.640485$ & $0.536508$ \\
4 & $-6.124820$ & $9.684488$ & $0.417027$ \\
5 & $-6.962782$ & $15.256660$ & $0.341103$ \\
\end{tabular}
\end{ruledtabular}

\end{table}

\paragraph*{Radial functions.}
The $a_{\ell,j}(x)$ are the coefficients of $z^j$ in the ingoing
solution on the cut, normalized to $e^{-zx_*}$ at the horizon with
$x_*=x+\log(x-1)$. Reference~\cite{Casals:2015nja} obtains them
from a series representation of the
solution~\cite{Mano:1996mf} (Sec.~VI there). They
also follow from solving the homogeneous form of
Eq.~\eqref{eq:tail-radial-equation} order by order in $z$,
\begin{gather}
 \mathcal D_\ell a_{\ell,j}=a_{\ell,j-2},\qquad a_{\ell,j<0}=0,
 \\
 \begin{split}
 \mathcal D_\ell=(1-x^{-1})\frac{\dd}{\dd x}
       \left[(1-x^{-1})\frac{\dd}{\dd x}\right]
 \\{}-(1-x^{-1})\left[\frac{\ell(\ell+1)}{x^2}+\frac1{x^3}\right],
 \end{split}
 \label{eq:tail-radial-hierarchy}
\end{gather}
with $a_{\ell,j}-(-x_*)^j/j!\to0$ at the horizon. The first two are
static solutions,
\begin{align}
 a_{\ell,0}(x)&=x\,P_\ell(2x-1),\nonumber\\
 a_{\ell,1}(x)&=x\left[2Q_\ell(2x-1)+(2H_\ell-1)P_\ell(2x-1)\right],
 \label{eq:tail-radial-static}
\end{align}
where $Q_\ell$ is the Legendre function of the second kind, real for
argument greater than one, and $H_0=0$. For the monopole,
$a_{0,1}=xh_1$ and $a_{0,2}=xh_2$ with
\begin{align}
 h_1(x)&=-1-\log(1-x^{-1}),
 \label{eq:tail-monopole-radial-coefficients}\\
 h_2(x)&=\frac{x^2}{6}+\frac{5x}{6}-\frac12
 +\frac56\log x+\log(x-1)\nonumber\\
 &\quad+\frac12\log^2(x-1)-\log x\log(x-1)
 -\operatorname{Li}_2(1-x),
 \label{eq:tail-monopole-h2}
\end{align}
and $\operatorname{Li}_2$ the dilogarithm. For $\ell\ge1$ we obtain
$a_{\ell,2}$ by integrating Eq.~\eqref{eq:tail-radial-hierarchy}
numerically from the horizon. The same integration reproduces
Eqs.~\eqref{eq:tail-radial-static}--\eqref{eq:tail-monopole-h2} to its
tolerance. Thus $A_{\ell,0}$, $A_{\ell,1}$, and $B_{\ell,2}$ are in
closed form for every $\ell$, and so is $A_{0,2}$.

\paragraph*{Large radii.}
Since $P_\ell(2x-1)\to\binom{2\ell}{\ell}x^\ell$ at large $x$, the
leading term reduces there to
\begin{equation}
 g_\ell^{\rm P}\to(-1)^{\ell+1}\frac{(2\ell+2)!}{[(2\ell+1)!!]^2}\,
 \frac{4M\,(rr')^{\ell+1}}{s^{2\ell+3}},
 \label{eq:tail-far-zone}
\end{equation}
the far-zone tail of Refs.~\cite{Leaver:1986gd,Andersson:1996cm}. At orbital
radii the full polynomial matters. At $r=r'=6M$,
Eq.~\eqref{eq:tail-far-zone} overestimates $|A_{\ell,0}|$ by a factor
of $1.44$ for $\ell=1$ and $46$ for $\ell=10$.

\paragraph*{Monopole.}
With $R_{0,0}=xx'$, $R_{0,1}=xx'[h_1(x)+h_1(x')]$, and
$R_{0,2}=xx'[h_2(x)+h_2(x')+h_1(x)h_1(x')]$,
Eq.~\eqref{eq:tail-coefficients} gives the fully explicit series
\begin{equation}
\begin{split}
 g_0^{\rm P}={}&-\frac{4R_{0,0}}{\mathcal T^3}
 -\frac{46R_{0,0}+12R_{0,1}}{\mathcal T^4}\\
 &+\frac{\left[176\log(\mathcal T/2)+16\pi^2-480\right]R_{0,0}}
 {\mathcal T^5}\\
 &-\frac{184R_{0,1}+48R_{0,2}}{\mathcal T^5}.
\end{split}
\label{eq:tail-monopole-model}
\end{equation}

\subsection{Quasinormal profile and excitation factor}
\label{app:tail-qnm}

The ringing term of Eq.~\eqref{eq:tail-qnm-explicit},
$g_\ell^{\rm QNM}=\operatorname{Re}[C_\ell\,q_\ell(r')\,q_\ell(r)\,
e^{-i\omega_\ell s}]$, needs the frequency $\omega_\ell$, the radial
profile $q_\ell$, and the excitation factor $C_\ell$.

\paragraph*{Frequency.}
The quasinormal frequencies are those at which the homogeneous form of
the radial Eq.~\eqref{eq:tail-radial-equation} has a solution that is
ingoing at the horizon and outgoing at infinity. The fundamental
$\omega_\ell$ is the least damped of them. We compute it by Leaver's
method~\cite{Leaver:1985ax} and list it in
Table~\ref{tab:tail-constants-full}.

\paragraph*{Radial profile.}
The profile $q_\ell$ is that solution at $\omega_\ell$, normalized to
$q_\ell\to e^{-i\omega_\ell r_*}$ at the horizon. With
$\rho=-2iM\omega_\ell$ it has the convergent expansion~\cite{Leaver:1985ax}
\begin{equation}
 \begin{split}
 q_\ell(r)={}&e^{\rho}(x-1)^{\rho}x^{-2\rho}e^{-\rho(x-1)}\\
 &\times\sum_{n\ge0}c_n\left(1-\frac1x\right)^{n},
 \end{split}
 \label{eq:tail-qnm-profile}
\end{equation}
with $c_0=1$ and the recurrence
\begin{gather}
 \alpha_nc_{n+1}+\beta_nc_n+\gamma_nc_{n-1}=0,\qquad c_{-1}=0,
 \label{eq:tail-qnm-recurrence}\\
 \alpha_n=(n+1)(n+1+2\rho),\qquad \gamma_n=(n+2\rho)^2,\nonumber\\
 \beta_n=-\left[2(n+2\rho)(n+2\rho+1)+\ell(\ell+1)+1\right].\nonumber
\end{gather}
The series converges at infinity only at a quasinormal frequency, and
its coefficients must be generated by downward recurrence, because the
forward recurrence is unstable. In practice we obtain $q_\ell$ by
integrating the radial equation outward from the horizon. The two agree
to $10^{-10}$ or better for $3M\le r\le60M$.

\paragraph*{Excitation factor.}
The factor $C_\ell$ follows from
Eq.~\eqref{eq:tail-frequency-green}. At
$\omega_\ell$ the two solutions are proportional,
$q^{\rm up}_\ell=K_\ell\,q^{\rm in}_\ell$, and $W$ has a simple zero. The
residues at $\omega_\ell$ and at its mirror image $-\omega_\ell^*$ give
Eq.~\eqref{eq:tail-qnm-explicit} with~\cite{Leaver:1986gd}
\begin{equation}
 C_\ell=\frac{2iK_\ell}{\partial_\omega W(\omega_\ell)}.
 \label{eq:tail-excitation}
\end{equation}
This depends on neither radius. We evaluate $q^{\rm up}_\ell$ at complex
frequency by integrating inward along $x=x_0+i\lambda$, where it is the
growing solution~\cite{Glampedakis:2003dn}, and obtain $\partial_\omega W$ from values on a circle
around $\omega_\ell$. Table~\ref{tab:tail-constants-full} lists the
excitation factors.

\begin{table*}[t]
\caption{Constants of the tail model for the multipoles that have a
resolvable tail inside $60M$. The fundamental
scalar quasinormal frequency $\omega_\ell$ is the least-damped frequency
at which the series of Eq.~\eqref{eq:tail-qnm-profile} converges at
infinity, found as a root of Leaver's continued
fraction~\cite{Leaver:1985ax}. The excitation factor $C_\ell$ is
Eq.~\eqref{eq:tail-excitation} for the horizon normalization of
$q_\ell$, and $\alpha_\ell$ is the leading Price coefficient of
Eq.~\eqref{eq:tail-leading}.}
\label{tab:tail-constants-full}
\begin{ruledtabular}
\begin{tabular}{crrrrr}
$\ell$ & $\operatorname{Re}M\omega_\ell$ & $\operatorname{Im}M\omega_\ell$ & $\operatorname{Re}C_\ell$ & $\operatorname{Im}C_\ell$ & $\alpha_\ell$ \\
\colrule
0 & $0.1104549391$ & $-0.1048957171$ & $+0.4124138005$ & $+0.2205302158$ & $-4$ \\
1 & $0.2929361333$ & $-0.0976599889$ & $+0.2563297515$ & $-0.0381740951$ & $4/3$ \\
2 & $0.4836438722$ & $-0.0967587760$ & $+0.1473837684$ & $-0.1332745487$ & $-8/45$ \\
3 & $0.6753662325$ & $-0.0964996277$ & $+0.0405503685$ & $-0.1624493321$ & $16/875$ \\
4 & $0.8674156417$ & $-0.0963916923$ & $-0.0504191968$ & $-0.1385892064$ & $-128/77175$ \\
5 & $1.0596118208$ & $-0.0963367813$ & $-0.1079558440$ & $-0.0782119124$ & $128/916839$ \\
\end{tabular}
\end{ruledtabular}

\end{table*}

As an independent check, amplitudes fitted to the numerical modes while they ring reproduce
$C_1$ and $C_2$ to $10^{-4}$ or better at $r\le10M$. %

\subsection{Integrals to infinite lookback}
\label{app:tail-integrals}

For each observable $k$ and each mode with a resolvable tail, we
switch to the late-time model at lookback $s_k$ and integrate it to
infinity [Eq.~\eqref{eq:tail-mode-integral}],
\begin{equation}
 I^{(\ell)}_{k,\mathrm{tail}}=\int_{s_k}^\infty
 \frac{2\ell+1}{r\,r'(s)\,\dot t'(s)}\,
 f^{(\ell)}_{k,\mathrm{tail}}(s)\,\dd s.
 \label{eq:tail-integral-repeated}
\end{equation}
On a bound geodesic it can be taken to infinity without truncation,
because the radial motion is periodic. Apart from the powers of $s$ and
the decaying exponential of the model, the integrand repeats every
radial period, up to a fixed azimuthal phase. The sum over all periods
further into the past can then be done in closed form, which leaves a numerical
integral over a single period. On a circular orbit that integral is
elementary too. This subsection gives the prescription for an
equatorial bound geodesic. It relies on the periodicity. For any other
worldline, such as an evolving inspiral, the tail integral must instead
be evaluated numerically out to a finite lookback.

We first write the self-field and force kernels, then split them into
elementary terms, sum each term over the radial periods in closed form,
and integrate over one period numerically.

\paragraph*{Self-field and force kernels.}
By Eqs.~\eqref{eq:integrands} and~\eqref{eq:tail-null-derivatives}, the
four kernels for the late-time model are
\begin{align}
 f^{(\ell)}_{\Phi,\mathrm{tail}}&=P_\ell(\cos\Delta\phi)\,g_\ell^{\rm tail},
 \nonumber\\
 f^{(\ell)}_{t,\mathrm{tail}}&=P_\ell(\cos\Delta\phi)\,
 \partial_sg_\ell^{\rm tail},\nonumber\\
 f^{(\ell)}_{r,\mathrm{tail}}&=P_\ell(\cos\Delta\phi)
 \left(\partial_r-\frac1r\right)g_\ell^{\rm tail},
 \label{eq:tail-kernels}\\
 f^{(\ell)}_{\phi,\mathrm{tail}}&=\partial_\phi P_\ell(\cos\Delta\phi)\,
 g_\ell^{\rm tail},\nonumber
\end{align}
where $\Delta\phi(s)=\phi(t)-\phi(t-s)$ is the lookback azimuth. The
derivatives are taken at fixed radii, before substituting the orbital
radius $r'(s)$. On the Price series of
Eq.~\eqref{eq:tail-price-explicit} the time derivative gives
$\partial_s\mathcal T^{-q}=-q\,\mathcal T^{-q-1}/(2M)$ and
$\partial_s(\mathcal T^{-q}\log\mathcal T)
=\mathcal T^{-q-1}(1-q\log\mathcal T)/(2M)$. On the ringing of
Eq.~\eqref{eq:tail-qnm-explicit} it gives a factor $-i\omega_\ell$. The
radial operator acts on the field-point factors $a_{\ell,j}(x)$ and
$q_\ell(r)$. Since $a_{0,0}=x$, the leading monopole Price term makes
no contribution to $f^{(0)}_{r,\mathrm{tail}}$.

\paragraph*{Elementary terms.}
The angular factors are finite cosine and sine series,
\begin{equation}
\begin{gathered}
 P_\ell(\cos\Delta\phi)=\sum_{h}c_{\ell h}\cos(h\Delta\phi),\\
 \partial_\phi P_\ell(\cos\Delta\phi)
 =-\sum_{h}h\,c_{\ell h}\sin(h\Delta\phi),\\
 c_{\ell h}=\frac{2-\delta_{h0}}{4^{\ell}}
 \binom{\ell-h}{\tfrac12(\ell-h)}\binom{\ell+h}{\tfrac12(\ell+h)},
\end{gathered}
\label{eq:tail-harmonics}
\end{equation}
where the azimuthal index runs over $h=\ell,\ell-2,\ldots\ge0$ at
fixed $\ell$. Substituting these series and
Eq.~\eqref{eq:tail-model-explicit} into the self-field and force kernels
turns the integrand
of Eq.~\eqref{eq:tail-integral-repeated} into a sum of Price terms and
ringing terms,
\begin{equation}
\begin{gathered}
 a(s)\,\mathcal T^{-q}(\log\mathcal T)^b\,\cos(h\Delta\phi),\\
 \operatorname{Re}\!\left[C_\ell\,\beta(s)\,e^{-i\omega_\ell s}\right]
 \cos(h\Delta\phi),
\end{gathered}
 \label{eq:tail-terms}
\end{equation}
or the same with $\sin(h\Delta\phi)$ for $F_\phi$. Each appears once
for every azimuthal index $h$, with the weight of that $h$ in
Eq.~\eqref{eq:tail-harmonics}. Here $b\in\{0,1\}$
and $q$ is an integer with $p\le q\le p+3$. The functions $a(s)$ and
$\beta(s)$ depend on $s$ only through the orbit, and they are the same
for every $h$. The index $h$ enters only through $\cos(h\Delta\phi)$
or $\sin(h\Delta\phi)$ and its weight. With the prefactor of
Eq.~\eqref{eq:tail-integral-repeated} written as
$\nu(s)=(2\ell+1)/[r\,r'(s)\,\dot t'(s)]$, they are as follows.

For $\Phi$, the four Price terms have $a=\nu A_{\ell,0}$,
$\nu A_{\ell,1}$, $\nu A_{\ell,2}$, and $\nu B_{\ell,2}$, evaluated at
$(r'(s),r)$, with $(q,b)=(p,0)$, $(p+1,0)$, $(p+2,0)$, and $(p+2,1)$.
For $F_\phi$ the coefficients and exponents are the same as for
$\Phi$. For $F_r$ each of $A_{\ell,j}$ and $B_{\ell,2}$ is replaced by
its field-point derivative, for example $(\partial_r-1/r)A_{\ell,j}$. For $F_t$
the time-derivative rules above raise each $q$ by one and supply the
numerical factors.

The ringing has a single coefficient, the same for each azimuthal
index $h$,
\begin{equation}
 \beta(s)=\nu(s)\,q_\ell(r'(s))\times
 \begin{cases}
 q_\ell(r), & \Phi,\ F_\phi,\\
 -i\omega_\ell\,q_\ell(r), & F_t,\\
 (\partial_r-1/r)\,q_\ell(r), & F_r.
 \end{cases}
 \label{eq:tail-beta}
\end{equation}

\paragraph*{Integration.} To integrate the terms \eqref{eq:tail-terms} we write the cosines (and for $F_{\phi}$) sines as exponentials.
A Price term with $\cos(h\Delta\phi)$ is the real part of
\begin{equation}
 \int_{s_k}^\infty a(s)\,e^{ih\Delta\phi(s)}\,
 \mathcal T^{-q}(\log\mathcal T)^b\,\dd s,
 \label{eq:tail-price-integral}
\end{equation}
and one with $\sin(h\Delta\phi)$ is its imaginary part. A ringing term
needs the two integrals
\begin{equation}
 J_\pm=\int_{s_k}^\infty\beta(s)\,e^{\pm ih\Delta\phi(s)}\,
 e^{-i\omega_\ell s}\,\dd s.
 \label{eq:tail-ringing-integral}
\end{equation}
The ringing term with $\cos(h\Delta\phi)$ integrates to
$\operatorname{Re}[C_\ell(J_++J_-)/2]$, and the one with
$\sin(h\Delta\phi)$ to $\operatorname{Re}[C_\ell(J_+-J_-)/(2i)]$. Both $J_+$ and $J_-$
are needed because $\beta$ is complex.

\paragraph*{Sum over radial periods.}
Let $T_r$ be the coordinate-time radial period and $\Theta$ the
azimuthal advance per radial period. Then generically the orbit-dependent coefficients appearing in \eqref{eq:tail-terms} satisfy   $a(s+T_r)=a(s)$,
$\beta(s+T_r)=\beta(s)$, and
$\Delta\phi(s+NT_r)=\Delta\phi(s)+N\Theta$(the orbit need not close in
azimuth). Splitting the infinite interval into radial periods turns the
Price integral of Eq.~\eqref{eq:tail-price-integral} into
\begin{equation}
 \int_{s_k}^{s_k+T_r}\!a(s)\,e^{ih\Delta\phi(s)}\,
 Z^{(h)}_{q,b}(s)\,\dd s,
 \label{eq:tail-one-period}
\end{equation}
where the periods further into the past are collected in the sum
\begin{equation}
 Z^{(h)}_{q,b}(s)=\sum_{N=0}^\infty e^{ihN\Theta}\,
 \mathcal T_N^{-q}(\log\mathcal T_N)^b,
 \qquad \mathcal T_N=\frac{s+NT_r}{2M}.
 \label{eq:tail-period-sum}
\end{equation}
When $h\Theta$ is a multiple of $2\pi$, which includes $h=0$ and so the
whole monopole, the sum is a Hurwitz zeta function~\cite[Sec.~25.11]{DLMF},
\begin{equation}
 Z^{(h)}_{q,0}(s)=\left(\frac{2M}{T_r}\right)^{q}\zeta(q,s/T_r).
 \label{eq:tail-zeta}
\end{equation}
Otherwise the sum equals a single smooth integral,
\begin{equation}
 Z^{(h)}_{q,0}(s)=\frac1{\Gamma(q)}\int_0^\infty
 \frac{z^{q-1}e^{-zs/(2M)}}
 {1-e^{-zT_r/(2M)+ih\Theta}}\,\dd z,
 \label{eq:tail-phased-moment}
\end{equation}
which we evaluate by the trapezoid rule in the variable $\log z$. Every
pole of the integrand lies on the imaginary $z$ axis, a distance $\pi/2$
from the real axis in $\log z$, so the rule converges
geometrically~\cite{TrefethenWeideman2014} for any $h\Theta$. In both cases the logarithmic
sum is $Z^{(h)}_{q,1}=-\partial_qZ^{(h)}_{q,0}$. In
Eq.~\eqref{eq:tail-phased-moment} this inserts the factor
$\psi(q)-\log z$ under the integral, with $\psi$ the digamma function.
We evaluate $\zeta$ and its derivative by Euler--Maclaurin summation.
For the ringing integrals of Eq.~\eqref{eq:tail-ringing-integral} the
sum over periods is geometric,
\begin{equation}
 J_\pm=\int_{s_k}^{s_k+T_r}
 \frac{\beta(s)\,e^{-i\omega_\ell s\pm ih\Delta\phi(s)}}
 {1-e^{-i\omega_\ell T_r\pm ih\Theta}}\,\dd s.
 \label{eq:tail-qnm-sidebands}
\end{equation}

\paragraph*{Quadrature over one period.}
The remaining integrals over $[s_k,s_k+T_r]$ have smooth integrands. We
apply a Gauss--Legendre rule, evaluating $r'(s)$, $\dot t'(s)$, and
$\Delta\phi(s)$ on the geodesic at its nodes, and sum over $h$
with the weights of Eq.~\eqref{eq:tail-harmonics}. The order of this rule and the tolerance
of the period sums can be refined independently.

\paragraph*{Circular orbits.}
On a circular orbit the coefficients are constant and
$\Delta\phi=\Omega s$. The monopole Price terms and all ringing terms
integrate in closed form. With $\mathcal T_k=s_k/(2M)$,
\begin{align}
 \int_{s_k}^\infty\mathcal T^{-q}\,\dd s
 &=\frac{2M\,\mathcal T_k^{1-q}}{q-1},\nonumber\\
 \int_{s_k}^\infty\mathcal T^{-q}\log\mathcal T\,\dd s
 &=\frac{2M\,\mathcal T_k^{1-q}}{q-1}
 \left[\log\mathcal T_k+\frac1{q-1}\right],
 \label{eq:tail-circular-moment}\\
 \int_{s_k}^\infty e^{-i(\omega_\ell\mp h\Omega)s}\,\dd s
 &=\frac{e^{-i(\omega_\ell\mp h\Omega)s_k}}
 {i(\omega_\ell\mp h\Omega)}.\nonumber
\end{align}
The Price terms of $\ell\ge1$ use Eq.~\eqref{eq:tail-one-period} with
the azimuthal period $2\pi/\Omega$ in place of $T_r$. Then
$\Theta=2\pi$ and the period sum for every $h$ takes the form of
Eq.~\eqref{eq:tail-zeta}.

\subsection{Summary}
\label{app:tail-summary}

The tail model is built from known results: the late-time expansion of
the branch-cut contribution~\cite{Casals:2012tb,Casals:2015nja},
whose leading term is the Price
tail~\cite{Price:1971fb,Price:1972pw}, and the fundamental quasinormal mode
with its excitation
factor~\cite{Leaver:1985ax,Leaver:1986gd,Andersson:1996cm}. Nothing in it is
fitted to the numerical field. Its coefficients are closed-form
expressions and solutions of the radial equation, and on a bound
geodesic its contribution to each observable is integrated to infinite
lookback by a quadrature over a single radial period.

The cost is small. The radial functions $a_{\ell,j}$ of the Price
coefficients [Eq.~\eqref{eq:tail-radial-hierarchy}] and the quasinormal
profile $q_\ell$ [Eq.~\eqref{eq:tail-qnm-profile}] depend only on $\ell$
and are solved once, in tens of milliseconds per mode. For the three
modes with a resolvable tail at $r=6M$ ($\ell=0,1,2$) and all four
observables, the tail integrals then take about $5\,\mathrm{ms}$ on the
circular orbit and about $13\,\mathrm{ms}$ at the $r=6M$ event of the
$p=7.2$, $e=0.5$ geodesic. This is about a tenth of the cost of
integrating the stored fields of the same modes up to the transition
to the late-time model.

The convergence of these steps tests the numerical integration of the
late-time model. To test the completed history integral, we combine
the integral of the stored fields up to $s_k$ with that of the model
beyond $s_k$ and compare the result for each observable with independent
frequency-domain values on circular orbits
(Sec.~\ref{sec:retarded-validation}).

\section{Expansion at the edge of direct-mode support}
\label{app:endpoint-expansion}

The sharp-window estimate in Eq.~\eqref{eq:scalar-edge-asymptotic}
extends the interior Legendre expansion~\eqref{eq:legendre-large-ell}
to the support edge. That expansion takes $L\to\infty$ at fixed
$0<\eta<\pi$ and requires $L(\pi-\eta)\gg1$ as the edge is approached.
At fixed $\ell$, taking $\pi-\eta\to0^+$ instead gives the square-root
cusp $g_\ell^{\rm d}=O((\pi-\eta)^{1/2})$ of
Eq.~\eqref{eq:support-boundary-behavior}.

To resolve the last oscillations, we take $L\to\infty$ and
$\pi-\eta\to0^+$ together, holding $z=L(\pi-\eta)$ fixed. In this
limit $P_\ell(\cos\eta)\simeq(-1)^\ell J_0(z)$~\cite[Eq.~14.15.11]{DLMF} and
$\sin\eta/\eta\simeq z/(\pi L)$. Substitution into the direct mode
\eqref{eq:gdirect} gives the boundary-layer profile
\begin{equation}
g^{\rm d}_\ell\simeq
\frac{(-1)^\ell U_0}{2\sqrt{\pi L}}\sqrt z\,J_0(z).
\label{eq:direct-cusp-profile}
\end{equation}

\begin{figure}[tb]
\centering
\includegraphics[width=\columnwidth]{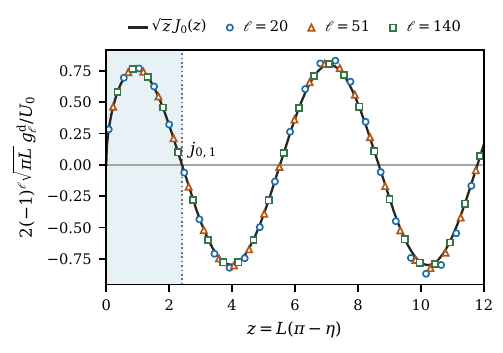}
\caption{First-branch direct modes near the support edge, $z=0$.
Symbols show the exact modes of Eq.~\eqref{eq:gdirect} with the parity
factor $(-1)^\ell$ removed and the amplitude scaled as in
Eq.~\eqref{eq:direct-cusp-profile}. The solid curve is $\sqrt{z}\,J_0(z)$.
Shading marks its first lobe, from the edge to the first interior zero
$j_{0,1}\simeq2.405$ (dotted line). This is the boundary layer not resolved by the interior expansion of Eq.~\eqref{eq:legendre-large-ell}.}
\label{fig:direct-cusp-profile}
\end{figure}

For $z\to0$, $J_0(z)\to1$ and the profile recovers the square-root
cusp. For $1\ll z\ll L$, the large-$z$ oscillation of $J_0$ matches
the interior expansion. Figure~\ref{fig:direct-cusp-profile} shows the
agreement with the direct modes over several oscillations. The width
and height of the first lobe give an $O(L^{-1})$ bound on its
contribution to the self-field mode. Integrating the full profile
with the orbital phase then determines the amplitude and phase offset
of the leading support-edge oscillation.

The first lobe illustrates the scale of the edge contribution
(shaded region in Fig.~\ref{fig:direct-cusp-profile}). The first
interior zero of Eq.~\eqref{eq:direct-cusp-profile} occurs at
$z=j_{0,1}$, the first positive zero of $J_0$. Expanding $\eta(s)$
about $s_\pi$ gives the lobe width in lookback time, 
\begin{equation}
\delta s_\ell\sim\frac{j_{0,1}}{L\eta'_\pi}\,,
\label{eq:direct-cusp-width}
\end{equation}
where $\eta'_\pi=\left.\dd\eta/\dd s\right|_{s=s_\pi}$. Its height follows
from the $L^{-1/2}$ prefactor, since $\sqrt z\,J_0(z)$ is bounded on
$0\le z\le j_{0,1}$. Thus
\begin{equation}
  \max_{\text{first lobe}}|g^{\rm d}_\ell|=O(L^{-1/2})
\end{equation}

The scalar history integral weights $g^{\rm d}_\ell$ by
$(2\ell+1)P_\ell(\cos\chi)/(rr'\dot t')$. Since $0<\chi_\pi<\pi$,
Eq.~\eqref{eq:legendre-large-ell} gives an additional $L$-scaling from  $P_\ell(\cos\chi)=O(L^{-1/2})$
throughout the first lobe. The factor $2\ell+1=2L$ then makes the
weighted integrand $O(1)$. Integrating over the $O(L^{-1})$ lobe width
gives an $O(L^{-1})$ bound on the first-lobe contribution. This establishes the $L^{-1}$ scaling of the direct mode from the more accurate endpoint expansion, rather than the extrapolation of the interior expansion from the main text. 

To determine the amplitude and phase of $F^{(\ell)}_{\Phi,\mathrm{edge}}$,
we evaluate the contribution from the upper endpoint of
$-\int_{s_\epsilon}^{s_\pi}f^{(\ell)}_{\rm d}(s)\,\dd s$. Near $s_\pi$, the
Bessel profile gives the direct mode, while the orbital Legendre factor
$P_{\ell}(\cos\chi)$ oscillates as $\cos(L\chi(s)-\pi/4)$. At fixed $z=L(\pi-\eta)$, the
lookback distance from the edge is $s_\pi-s\simeq z/(L\eta'_\pi)$.
The orbital phase therefore changes by a finite amount across the layer,
\begin{equation}
L\chi(s)=L\chi_\pi-\kappa z+O(L^{-1}),
\qquad \kappa=\frac{\chi'_\pi}{\eta'_\pi}.
\label{eq:edge-orbital-phase}
\end{equation}
The phase factor $e^{i(L\chi_\pi-\pi/4)}$ evaluated at the end of
direct-mode support factors out of the integral.
The remaining weight $e^{-i\kappa z}$ depends only on $z$ and the
fixed orbital parameter $\kappa$. Figure~\ref{fig:direct-cusp-profile}
shows why extending the profile integral to $z=\infty$ requires care.
The factor $\sqrt z$ cancels the $z^{-1/2}$ decay of $J_0(z)$, leaving
$\sqrt z\,J_0(z)=\sqrt{2/\pi}\cos(z-\pi/4)+O(z^{-1})$.
The integral  therefore continues to
oscillate as its upper limit increases. To extract the edge coefficient, we damp
these oscillations, integrate, and then remove the damping,
\begin{equation}
\mathcal J(\kappa)=\lim_{\alpha\to0^+}
\int_0^\infty e^{-\alpha z}\sqrt{z}\,J_0(z)e^{-i\kappa z}\,\dd z.
\label{eq:edge-profile-integral}
\end{equation}
The orbital weight $e^{-i\kappa z}$ shifts the two frequencies of the
large-$z$ cosine from $\pm1$ to $\pm1-\kappa$. Both are nonzero on
this orbit, so the limit gives a finite complex coefficient $\mathcal J(\kappa)$
independent of $L$.

To leading order we evaluate the smooth amplitude factors at $s_\pi$
and use $|\dd s/\dd z|\simeq 1/(L\eta'_\pi)$. With
$A(s_\pi)$ from Eq.~\eqref{eq:direct-integrand-interior}, the scalar
edge contribution is
\begin{equation}
F^{(\ell)}_{\Phi,\mathrm{edge}}
\simeq -\frac{(-1)^\ell\sqrt{2\pi}\,A(s_\pi)}{L\eta'_\pi}
\operatorname{Re}\!\left[e^{i(L\chi_\pi-\pi/4)}
\mathcal J(\kappa)\right].
\label{eq:scalar-edge-bessel}
\end{equation}
The minus sign comes from subtracting the direct mode. Using
$(-1)^\ell e^{iL\chi_\pi}=i e^{-iL(\pi-\chi_\pi)}$ and comparing
with Eq.~\eqref{eq:scalar-edge-asymptotic}, we find
\begin{equation}
\begin{aligned}
A_\Phi&=\frac{\sqrt{2\pi}\,A(s_\pi)}{\eta'_\pi}
|\mathcal J(\kappa)|,\\
\delta_\Phi&=\frac{3\pi}{4}-\arg\mathcal J(\kappa).
\end{aligned}
\label{eq:edge-amplitude}
\end{equation}
On the circular orbit at $r=6M$ this gives $A_\Phi=0.02324$ and
$\delta_\Phi=1.9622$~rad. The fit to the computed modes gives
$0.02325$ and $1.9618$~rad, respectively.

For each force component with
$\partial_a(\pi-\chi_\pi)\ne0$, differentiating the phase supplies a
factor of $L$, leaving an $O(1)$ oscillation with the same phase
advance per multipole.
The cusp at the first caustic therefore accounts for both the
decaying self-field oscillations and the persistent force oscillations
shown in gray in Fig.~\ref{fig:windowed-mode-integrals}.

\section{Gaussian summation}
\label{app:gaussian-summation}

\subsection{The history as a function of angle}

Split the history in Eq.~\eqref{eq:angular-history} smoothly into a
short segment near coincidence and the earlier history. The proper
lookback $d$ to the light cone in Fig.~\ref{fig:angular-light-cone}
is $O(\alpha)$. For each direction of approach, $d/\alpha$
is smooth down to $\alpha=0$. Indeed, setting $d=\alpha b$ in
$\sigma=0$ and dividing by $\alpha^2$ gives at $\alpha=0$ the null
cone of the tangent spacetime. Its past root is simple because the
worldline is timelike.

For the massless scalar field in vacuum, the Taylor series of $V$
starts at fourth order in the separation~\cite{Ottewill:2007mz}.
Replacing the local tail by its smooth continuation up to $\tau$
therefore changes the field by $O(\alpha^5)$ and the integral of
$\partial_a V$ by $O(\alpha^4)$. Differentiating $\theta(-\sigma)$
also gives the cone term
\begin{equation}
-\left.\frac{V\,\partial_a\sigma}{|\dd\sigma/\dd\tau'|}
\right|_{\tau'=\tau-d}=O(\alpha^4),
\end{equation}
since $\partial_a\sigma=O(\alpha)$ and the simple root gives
$|\dd\sigma/\dd\tau'|\sim c\alpha$ with $c>0$. The coefficients
of these corrections are smooth in polar coordinates about
$\Omega_0$. Imposing the upper limit in
Eq.~\eqref{eq:angular-upper-limit} changes the local history by
$O(\epsilon)$ uniformly in angle. The integrand
inside the cone is bounded, and the cone term is lost only for
$d\le\epsilon$, where it is $O(\epsilon^4)$.

For the earlier retarded history, split the source with a smooth
partition of unity into short pulses. Each pulse leaves smooth,
compactly supported Cauchy data just after it ends. To see this,
choose the pulse short enough that its causal future on that slice
lies in a normal neighborhood. The light cone crosses the timelike
source transversely, and the pulse goes smoothly to zero at both
ends. The Hadamard formula then gives smooth data, which remain
smooth as the wave propagates through caustics.

Choose the pulses in the distant past to repeat each radial period
(each orbital period for circular motion). The Cauchy data then
repeat up to a time translation and a rotation.
Price's law for smooth compact data~\cite{Hintz:2020roc} therefore
bounds the contributions from $n$ periods ago, with any fixed number
of derivatives at the field radius, by $O(n^{-3})$. Their sum is
smooth.

On the earlier segment the first branch of the light cone has
compact support in lookback time and misses $\Omega_0$. Its angular
support therefore stays a positive angle away from $\Omega_0$.
Integrating the direct term against a smooth angular function
gives the same factor $\sqrt{\sin\eta/\eta}$ as in
Eq.~\eqref{eq:gdirect}, with the Legendre polynomial replaced by a
circle average of the function. The cusp and its first derivatives
are integrable at the transverse crossing of $\eta=\pi$
[Eq.~\eqref{eq:support-boundary-behavior}]. Thus $B_{k,0}$ defines
an angular distribution, smooth near $\Omega_0$ apart from the
local corrections just described.

\subsection{The angular average and its bias}

Write $h=1/\lcut$. By the addition theorem the kernel of the
Gaussian average is
\begin{equation}
K_h(\alpha)=\sum_{\ell=0}^\infty
\frac{2\ell+1}{4\pi}e^{-h^2\ell^2}P_\ell(\cos\alpha).
\label{eq:gaussian-angular-kernel}
\end{equation}
The operators $\partial_t$, $\partial_r$ and $\partial_\phi$
commute with angular projection at fixed $\ell$. Thus pairing
$B_{k,\epsilon}$ with the truncated kernel gives precisely the
sum in Eq.~\eqref{eq:filter} with coincidence excluded by
$\epsilon$. For $h>0$ the kernel series converges with all angular
derivatives, so the distributional limit $\epsilon\to0^+$ and
the sum commute.

To see how the kernel concentrates, set $p=1-iy$ and
$z=e^{-hp}$. The Gaussian Fourier integral gives
\begin{equation}
e^{-h^2\ell^2}=\int_{\mathbb R}
\frac{e^{-(y+i)^2/4}}{\sqrt{4\pi}}\,z^\ell\,\dd y.
\label{eq:gaussian-poisson-average}
\end{equation}
The shift keeps $|z|<1$, so we can sum under the integral using
the Legendre generating function,
\begin{equation}
\sum_{\ell=0}^\infty(2\ell+1)z^\ell P_\ell(\cos\alpha)
=\frac{1-z^2}{(1-ze^{i\alpha})^{3/2}
                        (1-ze^{-i\alpha})^{3/2}}.
\end{equation}
For $0<h\le1$, $|1-z^2|\le 2h|p|$ and
\begin{equation}
|1-ze^{\pm i\alpha}|\ge c\,\frac{h+\alpha}{1+|y|}
\end{equation}
for some $c>0$. Indeed, each factor is at least $1-e^{-h}$
in modulus, and $|1-e^{\pm i\alpha}|\le |1-ze^{\pm i\alpha}|+h|p|$.
The Gaussian absorbs all powers of $y$, giving
\begin{equation}
|K_h(\alpha)|\le C\frac{h}{(h+\alpha)^3}.
\label{eq:gaussian-kernel-bound}
\end{equation}
Hence $\int |K_h|\,\dd\Omega$ stays bounded, and
$\int K_h\,\dd\Omega=1$ by the monopole. Away from $\alpha=0$
the kernel and all its angular derivatives tend uniformly to zero
by the same bounds. The part of the history supported away from
the particle therefore drops out, even at the caustic. Continuity
at the particle gives $\langle B_{k,0},K_h\rangle\to F_k$.
The same bound on the integral of $|K_h|$ makes the
$O(\epsilon)$ error from excluding coincidence uniform in $h$. Thus
\begin{equation}
\lim_{\substack{h\to0^+\\\epsilon\to0^+}}
\langle B_{k,\epsilon},K_h\rangle=B_{k,0}(\Omega_0)=F_k.
\label{eq:gaussian-joint-limit}
\end{equation}
This proves Eq.~\eqref{eq:gaussian-summation-prescription}
and allows either order of these last two limits.

To find the leading bias, average $B_{k,0}$ around each circle
centered on $\Omega_0$. This leaves the Gaussian sum unchanged. Near
the pole the circle average has the form
$b_0+b_2\alpha^2+b_4\alpha^4+O(\alpha^5)$, since the smooth part
averages to an even function and the local corrections start at
fourth order. Subtract a quadratic polynomial in $\cos\alpha$
matching these three coefficients. Its Gaussian sum involves only
$\ell\le2$. For the remainder we may differentiate the kernel under
the angular integral through order four. Indeed, each $h$ derivative
of the generating function costs at most one extra inverse power
of $h+\alpha$ and polynomial factors in $y$, so
\begin{equation}
|\partial_h^j K_h(\alpha)|\le C_j(h+\alpha)^{-2-j}.
\end{equation}
Even for $j=4$, multiplication by $\alpha^5\sin\alpha$ gives an
integrable bound. Away from the pole the same argument applies
with angular derivatives. At $h=0$ the $j$th derivative of the
generating function contains $p^j$ as its only dependence on $y$.
The odd moments of $p$ vanish, as follows by differentiating
Eq.~\eqref{eq:gaussian-poisson-average} at $h=0$ with $\ell=1$.
Taylor's theorem thus gives
\begin{equation}
F_{k,\mathrm G}(\lcut)=F_k+a_2 h^2+a_4 h^4+o(h^4).
\label{eq:gaussian-bias}
\end{equation}

\subsection{The leading oscillations}

We evaluate the limits in Eq.~\eqref{eq:gaussian-summation-prescription}
for the leading self-field and force modes in
Eq.~\eqref{eq:modal-asymptotic-model}. Write $w_\ell=e^{-(\ell/\lcut)^2}$ and
let $S_{k,n}=\sum_{\ell=0}^n F^{(\ell)}_k$ be the ordinary partial
sum. Summation by parts gives
\begin{equation}
F_{k,\mathrm{G}}(\lcut)
=\sum_{n=0}^\infty (w_n-w_{n+1})S_{k,n}.
\label{eq:gaussian-partial-sums}
\end{equation}
The weights in this average are positive, sum to one, and tend to
zero at each fixed $n$ as $\lcut\to\infty$. Thus whenever the partial
sums converge, the Gaussian average has the same limit.

The leading self-field series converges for $0<\vartheta<2\pi$.
Its sum, apart from the amplitude $A_\Phi$, is
\begin{equation}
\sum_{\ell=0}^\infty \frac{\cos(L\vartheta+\delta_\Phi)}{L}
=\cos\delta_\Phi\,\log\cot\frac{\vartheta}{4}
-\frac{\pi}{2}\sin\delta_\Phi.
\label{eq:gaussian-field-model-sum}
\end{equation}
To obtain this result, we expand $\log[(1+z)/(1-z)]$ in odd powers
of $z$, set $z=e^{i\vartheta/2}$, and take the real part after
multiplying by $e^{i\delta_\Phi}$.

For the force components the leading cosine has partial sums
\begin{equation}
\sum_{\ell=0}^n\cos(L\vartheta+\delta_a)
=\frac{\sin[(n+1)\vartheta+\delta_a]-\sin\delta_a}
{2\sin(\vartheta/2)}.
\label{eq:edge-geometric-sum}
\end{equation}
The Gaussian average preserves the constant term. To see why the
sine averages to zero, note that the weights $d_n=w_n-w_{n+1}$
rise to a maximum of order $1/\lcut$ and then fall to zero.
Since the partial sums of the sine are bounded, a second summation
by parts bounds its weighted average by a constant times
$\max_n d_n$. Hence
\begin{equation}
\lim_{\lcut\to\infty}\sum_{\ell=0}^{\infty}
 e^{-(\ell/\lcut)^2}\cos(L\vartheta+\delta_a)
=-\frac{\sin\delta_a}{2\sin(\vartheta/2)}.
\label{eq:gaussian-force-model-sum}
\end{equation}
Suppose that subtracting the leading term in
Eq.~\eqref{eq:modal-asymptotic-model} from each mode leaves a
convergent series. Its ordinary sum then adds to the Gaussian sum
of the leading term. For example, the leading oscillation contributes
$-\mathcal B_a\sin\delta_a/[2\sin(\vartheta/2)]$ to $F_a$, and the
remainder includes the corrections to the low modes where the
asymptotic model is inaccurate.

\clearpage
\onecolumngrid
\section{Summary of notation}
\label{app:notation}

\begin{table}[h!]
\caption{Notation for the history integral, direct subtraction, angular summation, and orbital motion.}
\label{tab:notation}
\begin{ruledtabular}
\begin{tabular}{llc}
Symbol & Meaning & Section \\
\colrule
$s=t-t'$ & Coordinate lookback time & \ref{sec:tail} \\[3pt]
$D$ & Side length of the numerical domain in null coordinates &
\ref{sec:domain-size} \\[3pt]
$s_k$ & Lookback time at which we switch to the late-time model for
observable $k$ & \ref{sec:retarded-modes} \\[3pt]
$\chi$ & Angular separation of the field and source events &
\ref{sec:decomposition} \\[3pt]
$\eta$ & Timelike geodesic distance in the conformal two-dimensional
spacetime & \ref{sec:direct-conformal} \\[3pt]
$s_\pi$ & Lookback time at which direct-mode support ends,
$\eta(s_\pi)=\pi$ & \ref{sec:support-boundary-summation} \\[3pt]
$\chi_\pi$ & Angular separation $\chi(s_\pi)$ at the end of direct-mode
support & \ref{sec:support-boundary-summation} \\[3pt]
$\vartheta_{\rm edge}$ & Phase advance $\pi-\chi_\pi$ per multipole &
\ref{sec:support-boundary-summation} \\[3pt]
$\lcut$ & Width of the Gaussian weight & \ref{sec:gaussian-summation} \\[3pt]
$\lmax$ & Highest angular degree included in the sum &
\ref{sec:gaussian-summation}--\ref{sec:phase-filter} \\[3pt]
$\chi_{\rm D}$ & Darwin anomaly parametrizing the radial motion &
\ref{sec:kernel-events} \\
\end{tabular}
\end{ruledtabular}
\end{table}

\twocolumngrid
\bibliography{refs2}

\end{document}